\documentclass[review]{elsarticle}

\usepackage{float}
\usepackage{verbatim}
\usepackage{apalike}
\restylefloat{figure}
\floatstyle{plaintop}
\restylefloat{table}

\usepackage{lineno}
\modulolinenumbers[5]
\usepackage{amsfonts}
\usepackage{amsmath,amssymb}
\usepackage[colorlinks = true,
            linkcolor = blue,
            urlcolor  = blue,
            citecolor = blue,
            anchorcolor = blue,
            filecolor = blue]{hyperref}

\usepackage{enumitem}
\usepackage{graphicx}
\usepackage{caption}
\usepackage{subcaption}
\usepackage{multirow}
\usepackage{makecell}
\usepackage{longtable}
\usepackage{url}
\usepackage{booktabs}
\usepackage[table,xcdraw]{xcolor}
\usepackage{mathtools}
\usepackage[left=2.5cm, right=2.5cm, top=2.5cm]{geometry}
\usepackage{tikz}
\usetikzlibrary{positioning, arrows.meta, fit, backgrounds, calc}
\usepackage{placeins}
\usepackage{flafter}
\usepackage{algorithm}
\usepackage{algpseudocode}
\newcolumntype{P}[1]{>{\centering\arraybackslash}p{#1}}

\graphicspath{{figures/}}
\newcommand{\NCausalCells}{24}

\newcommand{\BonfThresh}{0.00208}

\newcommand{\CalGluLearned}{6.81}

\newcommand{\CalLacLearned}{6.21}

\newcommand{\ReconNCells}{9}
\newcommand{\ReconBonf}{0.00556}

\newcommand{\ReconOptNCells}{21}
\newcommand{\ReconOptBonf}{0.00238}
\newcommand{\HeadErrModelGlu}{0.0496}
\newcommand{\HeadErrInterpGlu}{0.1724}

\newcommand{\SchedErrRedGlu}{74}

\newcommand{\HeadErrModelLac}{0.0400}
\newcommand{\HeadErrInterpLac}{0.0797}

\newcommand{\SchedErrRedLac}{56}

\newcommand{\HeadErrModelTit}{0.0533}
\newcommand{\HeadErrInterpTit}{0.0334}

\newcommand{\SchedErrIncTit}{79}

\newcommand{\MonGapGluNov}{+1.44}
\newcommand{\MonAbsGluNov}{1.44}

\newcommand{\MonRunPGluNov}{0.0004}
\newcommand{\MonCampWinGluNov}{99.5}

\newcommand{\MonCampLoGluNov}{+0.34}
\newcommand{\MonCampHiGluNov}{+2.11}
\newcommand{\MonCampPGluNov}{0.0104}

\newcommand{\MonRunPGluHyb}{0.0012}

\newcommand{\MonGapGluFeed}{-5.06}

\newcommand{\AUCGluNov}{4.79}

\newcommand{\AUCGluHyb}{5.05}

\newcommand{\AUCGluRef}{6.23}

\newcommand{\MonGapLacNov}{+1.32}
\newcommand{\MonAbsLacNov}{1.32}

\newcommand{\MonRunPLacNov}{0.0008}
\newcommand{\MonCampWinLacNov}{99.2}

\newcommand{\MonCampLoLacNov}{+0.21}
\newcommand{\MonCampHiLacNov}{+1.76}
\newcommand{\MonCampPLacNov}{0.0164}

\newcommand{\MonRunPLacHyb}{0.0020}

\newcommand{\MonGapLacFeed}{-6.63}

\newcommand{\AUCLacNov}{5.56}

\newcommand{\AUCLacHyb}{5.70}

\newcommand{\AUCLacRef}{6.88}

\newcommand{\MonRunPTitNov}{0.3131}

\newcommand{\MonAbsTitVel}{0.21}

\newcommand{\MonRunPTitVel}{0.2108}

\newcommand{\MonCampPTitVel}{0.3819}
\newcommand{\MonGapTitFeed}{-7.78}

\newcommand{\AUCTitNov}{5.22}

\newcommand{\AUCTitOrc}{3.55}
\newcommand{\AUCTitRef}{5.04}

\newcommand{\RAbsGluRamSched}{5.81}

\newcommand{\RAbsLacRamSched}{2.75}

\newcommand{\RAbsTitRamSched}{1.49}
\newcommand{\RRunPTitRamSched}{0.0004}

\newcommand{\RCampPTitRamSched}{0.0004}

\newcommand{\RAUCGluIntSched}{15.56}

\newcommand{\PenBothGlu}{98}

\newcommand{\PenGCommonAbsGlu}{1.47}

\newcommand{\PenBothLac}{95}

\newcommand{\PenGCommonAbsLac}{1.39}

\newcommand{\FallMeanCells}{380}

\newcommand{\ExcNovGluB}{-0.0035}
\newcommand{\ExcSchGluB}{-0.0004}

\newcommand{\ExcNovLoGluB}{-0.0164}
\newcommand{\ExcNovHiGluB}{+0.0098}
\newcommand{\ExcSchLoGluB}{-0.0148}
\newcommand{\ExcSchHiGluB}{+0.0135}

\newcommand{\SharedSchedGlu}{\textsc{arc-length-after}}
\newcommand{\SharedRamGlu}{0.054}
\newcommand{\SharedIntGlu}{0.206}
\newcommand{\SharedRedGlu}{74}

\newcommand{\SharedSchedLac}{\textsc{arc-length-before}}
\newcommand{\SharedRamLac}{0.037}
\newcommand{\SharedIntLac}{0.074}
\newcommand{\SharedRedLac}{50}
\newcommand{\FullTenGlu}{9}

\newcommand{\FullRunsGlu}{45}
\newcommand{\FullTenLac}{11}

\newcommand{\FullTenTit}{9}

\newcommand{\FullRunsTit}{35}

\newcommand{\LocoNovExceedMinGlu}{27}
\newcommand{\LocoNovExceedMaxGlu}{42}
\newcommand{\LocoSchExceedMinGlu}{33}
\newcommand{\LocoSchExceedMaxGlu}{49}

\newcommand{\LocoSavingMinTightGlu}{0.80}
\newcommand{\LocoSavingMaxTightGlu}{2.02}

\newcommand{\LocoNovCampMinGlu}{8}
\newcommand{\LocoNovCampMaxGlu}{10}

\newcommand{\LocoNCampGlu}{14}

\newcommand{\LocoSavingMinTightLac}{0.93}
\newcommand{\LocoSavingMaxTightLac}{2.16}

\newcommand{\AlignMedian}{14}

\newcommand{\FBlindSchedRedGlu}{65}

\newcommand{\FBlindSchedRedLac}{56}

\newcommand{\LocoVDelaySavingMinMidGlu}{0.71}
\newcommand{\LocoVDelaySavingMaxMidGlu}{1.33}

\newcommand{\LocoVDelaySavingMinMidLac}{0.98}
\newcommand{\LocoVDelaySavingMaxMidLac}{2.49}

\newcommand{\LocoVDelaySaveALac}{-0.02}

\newcommand{\LocoVFBlindSavingMinMidGlu}{0.80}
\newcommand{\LocoVFBlindSavingMaxMidGlu}{1.96}

\newcommand{\LocoVFBlindSavingMinMidLac}{1.11}
\newcommand{\LocoVFBlindSavingMaxMidLac}{2.13}

\newcommand{\LocoVNmaeAboveMax}{0.002}

\newcommand{\EasAbsGlu}{0.0014}

\newcommand{\EasAbsLac}{0.0014}

\newcommand{\EasNovTit}{0.1085}
\newcommand{\EasSchTit}{0.0995}

\newcommand{\EasRunPTit}{0.002}

\newcommand{\TailPNovGlu}{0.1210}
\newcommand{\TailPSchGlu}{0.1231}

\newcommand{\FBlindGapGlu}{+1.74}

\newcommand{\FBlindRunPGlu}{0.0324}
\newcommand{\FBlindCampPGlu}{0.0364}
\newcommand{\FBlindBenchGapGlu}{+1.57}

\newcommand{\FBlindGapLac}{+1.45}

\newcommand{\FBlindBenchGapLac}{+1.64}

\newcommand{\PairNofeedAllNmaeGlu}{0.087}

\newcommand{\PairOrigAllNmaeGlu}{0.063}

\newcommand{\PairNofeedAllNmaeLac}{0.048}

\newcommand{\PairOrigAllNmaeLac}{0.049}

\newcommand{\PairNofeedAbsGlu}{1.50}
\newcommand{\PairNofeedRunPGlu}{0.1112}
\newcommand{\PairNofeedCampPGlu}{0.1448}

\newcommand{\PairNofeedAbsLac}{1.32}
\newcommand{\PairNofeedRunPLac}{0.0004}
\newcommand{\PairNofeedCampPLac}{0.0084}

\newcommand{\DelayNoneAbsGlu}{1.44}

\newcommand{\DelayDayAbsGlu}{1.08}

\newcommand{\DelayDayCampPGlu}{0.0460}

\newcommand{\FeedFreeGapGlu}{+1.54}

\newcommand{\TitreRunsGapGlu}{+1.30}

\newcommand{\DelayNoneAbsLac}{1.40}

\newcommand{\DelayDayAbsLac}{1.35}

\newcommand{\DelayDayCampPLac}{0.1276}

\newcommand{\FeedFreeGapLac}{+1.55}

\newcommand{\TitreRunsGapLac}{+1.33}

\newcommand{\MechDetrGlu}{+0.20}
\newcommand{\MechBetweenGlu}{0.74}

\newcommand{\MechDetrLac}{+0.25}
\newcommand{\MechBetweenLac}{0.56}

\newcommand{\MechTimeTit}{0.73}
\newcommand{\MechDetrTit}{-0.04}
\newcommand{\MechBetweenTit}{0.20}
\newcommand{\MechHeadTit}{0.44}

\newcommand{\TitRelFiveMedian}{1.9}
\newcommand{\TitRelFiveNinety}{3.9}

\newcommand{\TitRelEightMedian}{1.0}
\newcommand{\TitRelEightNinety}{2.8}

\newcommand{\OvlExtraMax}{0.6}

\newcommand{\RecAnchorGlu}{0.079}
\newcommand{\RecInterpEndsGlu}{0.301}

\newcommand{\RecAnchorLac}{0.053}
\newcommand{\RecInterpEndsLac}{0.347}

\newcommand{\RecAnchorTit}{0.122}
\newcommand{\RecInterpEndsTit}{0.156}

\newcommand{\GreedyMonAUCDiffMax}{0.06}

\newcommand{\TitPlanPlainFive}{0.024}

\newcommand{\TitPlanFormFive}{0.024}

\newcommand{\ArcPlanPooledFive}{0.024}

\newcommand{\ArcPlanLocoFive}{0.026}

\newcommand{\FbStopSignalGlu}{0.042}
\newcommand{\FbStopFollowGlu}{0.100}

\newcommand{\FbStopSignalLac}{0.049}
\newcommand{\FbStopFollowLac}{0.080}

\newcommand{\FbStopSignalTit}{0.021}
\newcommand{\FbStopFollowTit}{0.179}

\newcommand{\nmae}{\mathrm{NMAE}}
\journal{Chemical Engineering Journal}

\biboptions{authoryear}

\begin{document}
\begin{frontmatter}

\title{Raman-Guided Assay Selection for Cell Culture Monitoring and Batch-Record Reconstruction}

\author[uts]{Johnny Peng\corref{cor1}}
\ead{johnny.peng@student.uts.edu.au}

\author[uts]{Thanh Tung Khuat}
\ead{thanhtung.khuat@uts.edu.au}

\author[csl]{Ellen Otte}
\ead{ellen.otte@csl.com.au}

\author[uts]{Katarzyna Musial}
\ead{Katarzyna.Musial-Gabrys@uts.edu.au}

\author[uts]{Bogdan Gabrys}
\ead{bogdan.gabrys@uts.edu.au}

\cortext[cor1]{Corresponding author.}
\address[uts]{Complex Adaptive Systems Laboratory, The Data Science Institute, University of Technology Sydney, NSW 2007, Australia}
\address[csl]{CSL Innovation, Melbourne, VIC 3000, Australia}

\begin{abstract}
Fed-batch mammalian cell culture requires tracking nutrients, metabolites and titre. Raman soft sensors enable continuous monitoring but rely on offline reference assays, whose frequency is usually fixed by protocol, not by each run's needs. After the run, the assays form the batch record, whose unassayed time points are reconstructed for reports, investigations, modelling or productivity analysis. We evaluated both uses by comparing five assay-selection rules with ten fixed schedules and a hindsight-greedy reference in campaign-excluded retrospective replay of 45 industrial runs. With settings selected on other campaigns, a spectral-novelty rule needed \LocoSavingMinTightGlu{} to \LocoSavingMaxTightLac{} fewer glucose and lactate assays per run than a training-selected schedule at tighter mean-error targets, with similar observed mean error. Over the accuracy range, it averaged \MonAbsGluNov{} and \MonAbsLacNov{} fewer assays than the best fixed schedule, differences supported by campaign-level resampling. Savings largely persisted with assay results delayed by 24~h or spectra paired without feed information, although statistical evidence weakened. As the rule was developed on this dataset, these internal retrospective results require confirmation on independent campaigns. They concern mean accuracy, not each batch. No rule significantly improved titre monitoring. At matched spend, an anchored Raman model reconstructed unassayed glucose and lactate with \SchedErrRedGlu\% and \SchedErrRedLac\% lower error than interpolation, and this advantage held on identical assayed draws. For titre, interpolation was preferable, and five well-placed assays, 62\% fewer than these runs received, gave a candidate operating point at 0.024 normalised mean absolute error. These findings motivate selective assay execution in automated Raman monitoring.
\end{abstract}

\begin{keyword}
biopharmaceuticals \sep bioprocess monitoring \sep soft sensors \sep Raman spectroscopy \sep adaptive sampling \sep active learning \sep just-in-time learning \sep batch-record reconstruction
\end{keyword}
\end{frontmatter}

% \clearpage
% \section*{Highlights}
% \begin{itemize}[nosep]
% \item A Raman novelty rule decides online which drawn samples to send for offline assay
% \item The rule, set on other campaigns, saves 0.8 to 2.2 glucose and lactate assays per run
% \item Raman cuts glucose and lactate reconstruction error by 74\% and 56\% vs interpolation
% \item Stopping on realised error alone is worse than a fixed schedule
% \item Five titre assays, not 13, give a candidate interpolated record at 0.024 NMAE
% \end{itemize}
% \clearpage

\section{Introduction}
\label{sec:intro}

Real-time batch process monitoring has become an important part of continuous process verification in biopharmaceutical manufacturing. It allows critical quality attributes and critical process parameters to be tracked throughout a bioreactor run and not only at its end \citep{read2010pat,gargalo2020smart,khba24,khuat2026lessons}. Raman spectroscopy is widely used for this purpose because it is non-destructive, can be deployed in-line and produces spectra continuously without consuming culture volume \citep{abuabsi2011realtime,whelan2012insitu,berry2015crossscale,esmondewhite2017raman,esmondewhite2022role}. It is already used for closed-loop control of glucose and lactate in fed-batch mammalian culture \citep{craven2014glucose,berry2016glucose,matthews2016lactate}. A soft sensor trained on historical campaigns turns this stream of spectra into predictions of analyte concentrations at almost no marginal cost \citep{kadlec2009datadriven,kadlec2011adaptation}.

However, such a soft sensor still needs reference data from each new run. Its accuracy on an unseen run depends on the offline reference assays that the run provides for local adaptation, and a model that is not maintained degrades with recipe changes, raw material variability and process drift \citep{tulsyan2020rtjitl}. These assays are the expensive part of the monitoring system. Each one consumes sample volume, operator time and instrument capacity \citep{rowlandjones2017spectroscopy}, especially when it is a separate analytical operation and not one reading of a panel that is measured anyway (Section~\ref{sec:operational}). In practice, the number of assays is set by an operating protocol, most commonly one or two samples per day \citep{barberi2024feeding,wang2026hybrid}, which is close to the \textsc{uniform} schedule among the baselines of this study. It is not set by what the run requires, so every run is charged the same analytical cost whether it behaves like the historical runs or departs from them. Autosamplers that draw a sample and deliver it to an at-line analyser without an operator \citep{derfus2010autosampler} could make it practical to decide run by run instead.

Choosing which observations to label is the subject of active learning, which has been applied to soft sensor development when labelled samples are scarce \citep{ge2014active}. Query strategies such as uncertainty sampling \citep{lewis1994sequential} are usually studied in a pool-based setting, where the learner may query any example in a pool of unlabelled data \citep{settles2009active}. Stopping criteria such as those of \citet{vlachos2008stopping} and \citet{zhu2010stopping} use the confidence of the classifier on the unlabelled data to decide when to stop labelling. Adaptive soft sensors for drifting processes also select data, but they select it for model fitting and not for labelling. Just-in-time learning, for example, refits a local model at each prediction on the stored samples that are closest to the query \citep{cheng2004jitl,kadlec2011adaptation}.

The assay decision in a bioreactor run differs from these formulations in two ways. First, the draws of a run are offered once each and in time order, so a draw that is not assayed cannot be assayed later. Second, the value of an additional assay differs between runs. In the dataset used here, assaying every draw is no more accurate than assaying only the first and last draw on some glucose and lactate runs, whereas every titre run benefits from more assays (Table~\ref{tab:mechanism}). A fixed schedule cannot respond to these differences. The conventional formulation of the sampling problem fixes a budget $B$ of assays per run and asks which schedule minimises the monitoring error \citep{lewis1994sequential,ge2014active}, so it can only decide \textit{where} to spend the assays and not \textit{whether} to spend them. An accuracy-constrained alternative has been proposed, in which the uncertainty of the model triggers a measurement only as often as needed to keep the error of a drifting regression model below a user-defined threshold \citep{bohnke2024deal}. This study applies the same idea to the assay decision and asks: for a given target on the average monitoring error, how few assays per run are needed when the number may differ between runs? Cost becomes the outcome and average accuracy the constraint. The setting of an assay-selection rule is chosen on historical campaigns so that their mean error meets the target, and we test directly whether the mean error then meets it on a new campaign.

The study was designed around one primary hypothesis, which was set before the analysis: on glucose and lactate, a rule that acts on spectral novelty needs fewer assays than the best fixed schedule. The rule decides which drawn samples to assay and works as a stream-based active learner. A sample is assayed only if its spectrum is further from the historical archive and from the samples already assayed than a set fraction of the archive spectra are from the rest of the archive. This is the same distance that the just-in-time soft sensor already uses to choose its neighbours. Distance from the labelled data is an established query criterion in active learning \citep{wu2019greedy,kurlej2012drift,cacciarelli2022stream,cacciarelli2024survey} and has been used for model recalibration in an industrial process \citep{cernuda2014incremental}. Spectral distance has also long guided the choice of calibration samples and of reference checks \citep{kennard1969cadex,shenk1991population,wise2015roadmap}. In bioprocessing, in-line Raman spectra were recently used to choose, after a fermentation and within a fixed budget, which stored samples to assay for calibrating a mechanistic model \citep{wilms2026raman}. This study evaluates a rule of this kind during the run, draw by draw and without a budget, against fixed sampling schedules.

The assays of a run have a second use after the run ends. The offline record of a batch enters the batch report, is consulted in investigations and process characterisation, and is used to train later models \citep{narayanan2020digital}. For these purposes a value is often needed at every draw. For titre, this can be the main reason for sampling during the run. Combined with viable-cell measurements, the titre time course supports the estimation of cell-specific productivity and the comparison of production across culture phases \citep{renard1988ivcd,templeton2013peak}. Reference titre measurements also commonly require a separate analytical workflow \citep{dunn2020proa}. In current practice, the gaps between assays are filled by linear interpolation \citep{wang2026hybrid}. We call this task \textbf{batch-record reconstruction}, or reconstruction for short, and use it to mean the estimation of analytical values at the draw times that were not assayed. The task is retrospective, so an estimate at draw $j$ may use assays taken after $j$, and it is scored only on the draws that were not assayed. Reconstructed values remain estimates, whether they are interpolated or model-derived, and are not intended to replace measured values in regulated batch documentation. Interpolation needs only the assays, so it can be applied to any process, with or without a spectroscopic sensor. Where a Raman probe is installed, a model adapted to the selected assays can also predict each unassayed draw from its own spectrum, whereas interpolation uses only the neighbouring assay values.

Our earlier studies examined how soft sensors use limited feedback under fixed sampling conditions and established the just-in-time learning configuration used here on this dataset \citep{peng2026learning,peng2025jitl}. In the present study, this configuration is kept fixed and we vary which samples are assayed, including whether a run is assayed beyond its first and last draw at all. The proposed rule changes when the soft sensor receives labels, but not how it learns from them. We also add the retrospective reconstruction of the batch record as a second task on the same selected assays and derive a titre sampling plan from it.

The study is organised around three questions.
\begin{enumerate}[label=\textbf{Q\arabic*.}, leftmargin=*, nosep]
\item Can the proposed rule meet a target on the average monitoring error with fewer assays than a fixed schedule, how does it compare with rules that act on other signals, and can its setting be chosen before a campaign starts?
\item Given the assays selected in a run, when does a Raman model reconstruct the unassayed record better than linear interpolation, and do the assays that serve monitoring also serve reconstruction?
\item What reduction in titre assays does the evidence support, and for what use?
\end{enumerate}
Section~\ref{sec:setting} formulates the problem and illustrates both tasks on single runs. Section~\ref{sec:methods} describes the data, the soft sensor, the proposed rule and the comparison rules, the baseline, the hindsight reference and the evaluation. Sections~\ref{sec:results}, \ref{sec:recon-results} and~\ref{sec:titre-plan} answer the three questions in turn. Section~\ref{sec:discussion} discusses the practical implications and the limitations of the results, and Section~\ref{sec:conclusion} concludes the paper. Implementation details, complete comparisons and secondary analyses are given in the Supplementary Material, whose sections, figures and tables are numbered with an S prefix.

\section{Problem formulation}
\label{sec:setting}

\subsection{Sequential monitoring and assay selection}
\label{sec:setting-monitoring}

An offline \textit{draw} is a sample taken from the bioreactor at a time set by the protocol of the plant, and an \textit{assay} is one analytical determination of one analyte on such a sample. At each draw $j$ of a run, the soft sensor first predicts the reference value from the spectrum paired with that draw and from the assays already selected in the run. The assay-selection rule then decides whether the draw is assayed. The sample itself is always taken as the protocol requires and is retained until the decision, and the rule only decides whether to assay it. This decision can be made as soon as the spectrum of the draw is available and before the next draw is taken. A selected assay costs one unit and is available to the model for every later prediction. The information available for the decision is the Raman spectra recorded so far, the historical archive and, for the assays already selected, the reference value together with the prediction that the model made before the value was known. We call a rule causal if it decides from this information alone. No rule reads the assay value of a draw to decide whether to request it. The spectrum that represents each draw is determined in data preparation (Section~\ref{sec:dataset}). There is no budget, and the only limit is the number of draws that the run offers. Accuracy is scored at every draw, whether it is assayed or not, so the error at an unassayed draw still counts.

The benchmark assumes a protocol in which the first and last draws of every run are always assayed, the first to confirm that seeding went as planned and the last to measure the outcome of the run. Every method assays these two draws and counts them in its spend, so the cheapest operating point of any method is two assays per run and a rule only chooses which interior draws to add.

\begin{figure}[H]
\centering
\includegraphics[width=0.78\textwidth]{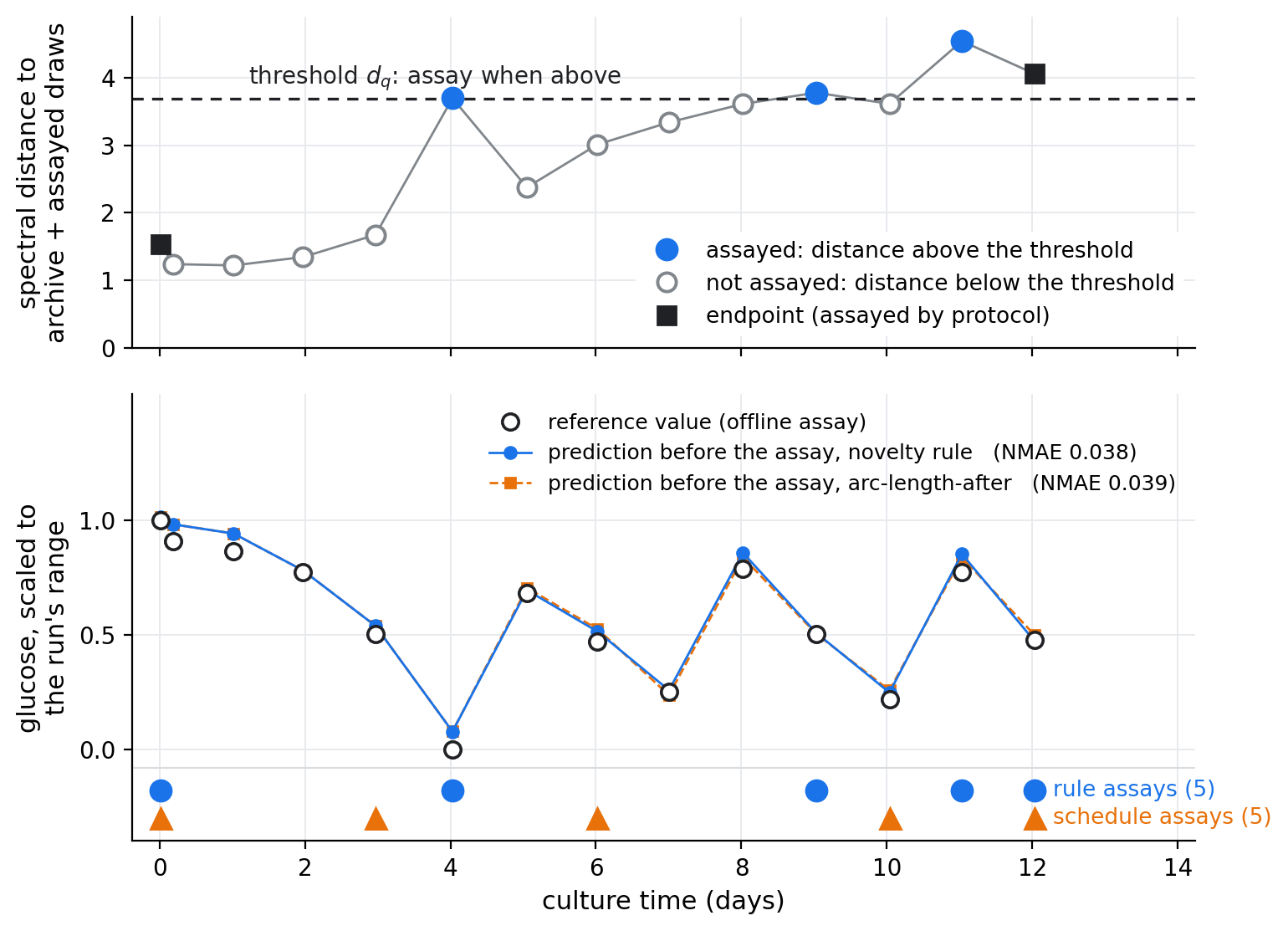}
\caption{The monitoring decision on one glucose run. Top: at every draw, the spectral distance from that draw to the archive plus the draws already assayed, against the threshold $d_q$ of the novelty rule at the setting shown ($f = 0.80$, every draw eligible). The rule selects a draw for assay when its distance exceeds the threshold. Once a draw is assayed it joins the reference set, so similar later draws fall below the threshold. Bottom: the reference values and the predictions that the model made at each draw \textit{before} the assay of that draw was known, under the rule (blue) and under the best fixed schedule at the same spend (orange). All values are scaled to the range of the reference values of the run, $(y - \min_j y_j)/(\max_j y_j - \min_j y_j)$, so no concentration is shown. On this scale, the mean absolute error of the run equals its NMAE (Eq.~\eqref{eq:nmae}).}
\label{fig:monitor-example}
\end{figure}

Fig.~\ref{fig:monitor-example} shows the decision on one glucose run. The rule used there, \textsc{novelty}, selects a draw for assay when the distance from its spectrum to everything already known exceeds a threshold calibrated on the archive. It selects three interior draws at which the culture has moved away from the archive, whereas the best fixed schedule at the same spend places its three interior draws by timing alone. On this run, the two methods reach almost the same accuracy. Section~\ref{sec:results} examines whether rules of this kind reach a given average accuracy with fewer assays across many runs, and whether this also holds for runs on which they were not tuned.

% the example figures sit between paragraphs, so that no sentence is split around them

\subsection{Retrospective batch-record reconstruction}
\label{sec:setting-recon}

\begin{figure}[H]
\centering
\includegraphics[width=0.66\textwidth]{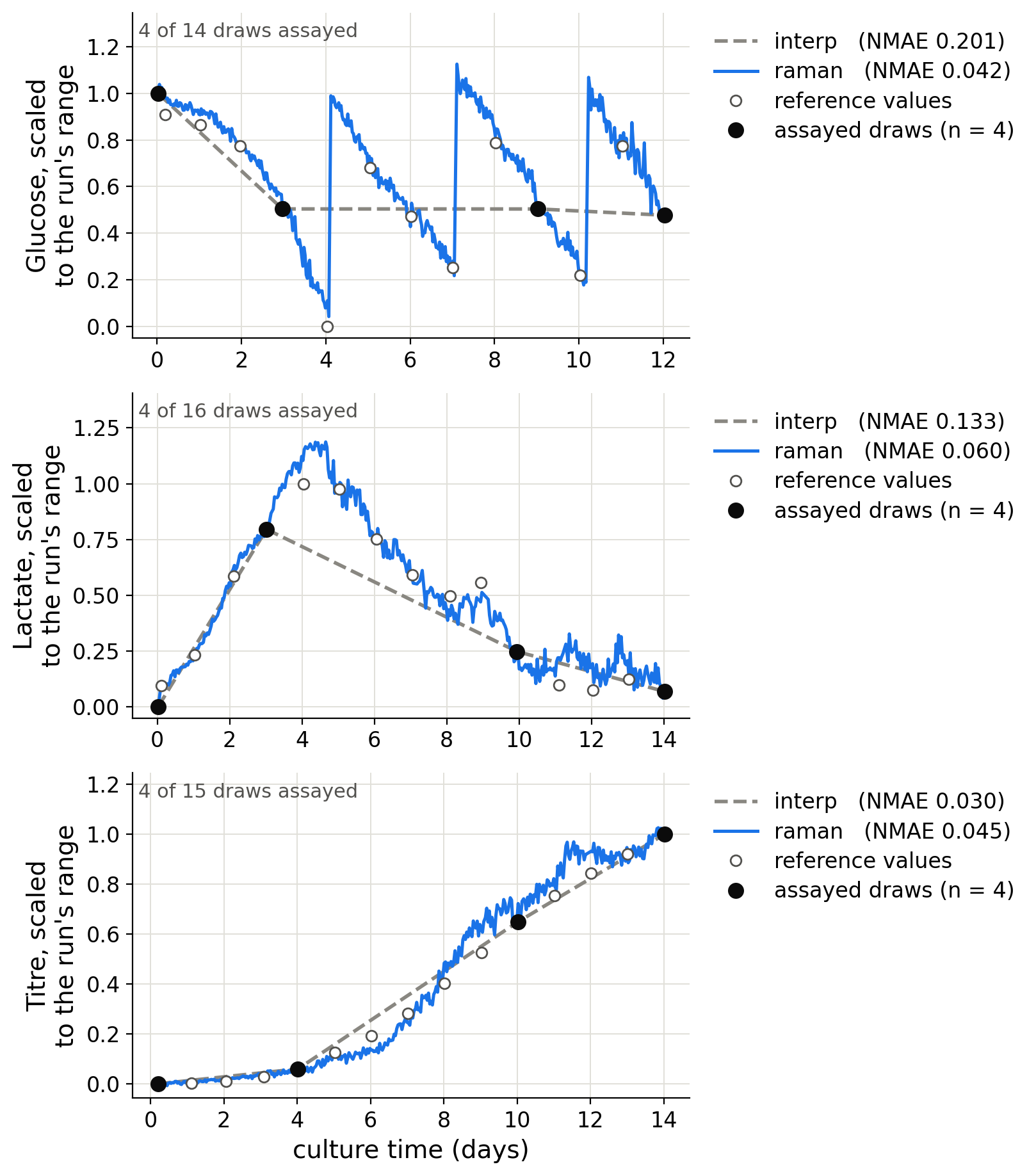}
\caption{Reconstruction of one run per analyte from the four draws that the fixed schedule \textsc{uniform-after} (Section~\ref{sec:baseline}) assays at $B = 4$, which are the two compulsory endpoints and two interior draws (filled points). For each analyte, the run shown is the one with the median difference between the two reconstructors under this schedule. The dashed grey line is \textsc{interp}, a straight line between the assayed values. The solid blue curve is \textsc{raman}, the model of Section~\ref{sec:recon-methods}, drawn at every Raman spectrum of the run. The open points are the reference values of the draws that were not assayed, on which both reconstructors are scored, and the NMAE in each legend is the scored value. Values are scaled to the range of the reference values of each run, as in Fig.~\ref{fig:monitor-example}. Between the draws, no offline value is available against which the excursions of the model could be checked.}
\label{fig:recon-example}
\end{figure}

Once the run has ended, the set $S$ of assayed draws is fixed, and reconstruction estimates the analytical value at every draw time that is not in $S$. Interpolation uses the assayed values only and therefore needs no spectra. A model can additionally use the complete Raman record of the run and the historical archive. Fig.~\ref{fig:recon-example} shows both reconstructions from four assays on one run per analyte. The glucose profile is a sawtooth caused by feeding events, and a straight line between two assays cuts through excursions that are visible in the spectra. Titre, in contrast, rises smoothly between two endpoints that are always measured, so a straight line is already close to the measured values.

\section{Methods}
\label{sec:methods}

\begin{figure}[H]
\centering
\resizebox{\textwidth}{!}{% Overview of the experiment for the main text, in three panels:
%
%   A  data and validation: the historical archive, the evaluated run whose campaign it
%      excludes, and the three analytes;
%   B  the sequential replay of one run under one policy: predict, decide, buy (and update
%      the model) or skip, with the compulsory first and last draws; the hindsight-greedy
%      oracle stands apart as a reference, not a policy;
%   C  the two evaluations of each policy's purchase set, monitoring during the run and
%      reconstruction after it, with a footer separating the retrospective benchmark from
%      the selection analysis of Section 4.2.
%
% The detailed workflow, with every signal family, the calendar and the reconstruction
% patterns, is Fig. S1 (design.tex). Laid out on explicit coordinates, about 15.8 cm wide,
% so it sits at its native size at \textwidth.
%
% Requires: tikz with positioning, arrows.meta, fit, backgrounds, calc.

% single line spacing inside the nodes, whatever the host document sets (the manuscript's
% review mode stretches the baseline, which would make the fixed-position boxes overlap);
% the figure is \input inside a box, so this stays local to it
\linespread{1}\selectfont

\definecolor{onavy}{RGB}{25,35,126}
\definecolor{oteal}{RGB}{0,105,105}
\definecolor{oorng}{RGB}{198,93,15}
\definecolor{ogrey}{RGB}{95,99,104}
\definecolor{ogreen}{RGB}{18,110,65}
\definecolor{opurp}{RGB}{74,20,140}

\begin{tikzpicture}[
  font=\sffamily\fontsize{8.2}{9.8}\selectfont,
  >={Stealth[length=2.2mm]},
  box/.style={rounded corners=2pt, draw, line width=0.7pt, align=center, inner sep=4pt},
  ptitle/.style={font=\sffamily\bfseries\fontsize{9.2}{11}\selectfont, anchor=west,
                 inner sep=0pt},
  flow/.style={->, line width=0.8pt, draw=ogrey},
]

% =============================================================== A: data --
\node[ptitle, text=onavy] (ta) at (0,11.05) {A\quad Data and validation};
\node[box, draw=onavy, fill=onavy!4, text width=41mm, minimum height=14mm] (arch) at (2.25,10.05)
  {\textbf{Historical archive}\\ the other campaigns' Raman\\ spectra and offline assays};
\node[box, draw=onavy, fill=onavy!4, text width=41mm, minimum height=14mm] (run) at (8.35,10.05)
  {\textbf{Evaluated run}\\ its whole campaign is excluded\\ from the archive};
\node[box, draw=onavy, fill=onavy!4, text width=40mm, minimum height=14mm] (anl) at (13.6,10.05)
  {\textbf{Three analytes}\\ glucose, lactate and titre,\\ each evaluated separately};
\draw[<->, line width=0.7pt, draw=ogrey, dashed] (arch.east) -- node[above, font=\sffamily\fontsize{7}{8}\selectfont, text=ogrey] {leave one} node[below, font=\sffamily\fontsize{7}{8}\selectfont, text=ogrey] {campaign out} (run.west);

% ========================================================== B: the replay --
\node[ptitle, text=onavy] (tb) at (0,8.55)
  {B\quad Sequential replay of the evaluated run, under each policy};

% the run: a free Raman stream and the draws, first and last filled because compulsory
\draw[line width=0.9pt, draw=onavy!70]
  plot[smooth, tension=0.7] coordinates
  {(0.45,7.72) (1.6,7.98) (2.9,7.62) (4.2,7.95) (5.5,7.58) (6.8,7.9) (8.1,7.62)
   (9.4,7.96) (10.45,7.7)};
\node[anchor=west, font=\sffamily\fontsize{7}{8}\selectfont, text=onavy] at (0.45,8.17)
  {Raman spectra, recorded continuously at no cost};
\foreach \x in {2.1,3.75,5.4,7.05,8.7}{
  \draw[dashed, line width=0.4pt, draw=ogrey] (\x,7.15) -- (\x,7.95);
  \draw[oteal, line width=0.8pt, fill=white] (\x,7.15) circle (1.2mm);
}
\foreach \x in {0.6,10.3}{
  \draw[dashed, line width=0.4pt, draw=ogrey] (\x,7.15) -- (\x,7.95);
  \draw[oteal, line width=0.8pt, fill=oteal] (\x,7.15) circle (1.2mm);
}
\draw[->, line width=0.6pt, draw=ogrey] (0.35,6.92) -- (10.55,6.92);
\node[anchor=north, font=\sffamily\fontsize{7}{8}\selectfont, text=oteal] at (5.45,6.88)
  {offline draws: first and last always assayed ($\bullet$), the others only if the
   policy assays ($\circ$)};

% at every draw: predict, decide, buy and update, or skip
\node[box, draw=onavy, fill=onavy!4, text width=27mm, minimum height=19mm] (pred)
  at (1.55,5.28)
  {\textbf{1\,\,Predict} $\hat y_j$ before its assay is known, from the spectrum, the archive and the assays selected so far};
\node[box, draw=oorng, fill=oorng!5, text width=31mm, minimum height=19mm] (dec)
  at (5.05,5.28)
  {\textbf{2\,\,Decide} a fixed schedule planned before the run, or an adaptive rule using the information available at that draw};
\node[box, draw=opurp, fill=opurp!5, text width=25mm] (buy) at (8.85,5.82)
  {\textbf{3\,\,Assay}: the value is revealed and updates the model};
\node[box, draw=ogrey, fill=white, text width=25mm] (skip) at (8.85,4.62)
  {\textbf{or skip}: the draw stays unassayed};
\draw[flow] (pred.east) -- (dec.west);
\draw[flow, draw=opurp] (dec.east) -- (buy.west);
\draw[flow] (dec.east) -- (skip.west);
% the next draw: back to the prediction, along a lane under the loop
\draw[flow, draw=oteal] (buy.east) -- ++(0.35,0) |- ($(pred.south)+(0,-0.35)$) -- (pred.south);
\draw[line width=0.8pt, draw=ogrey] (skip.east) -- ++(0.35,0);
\node[font=\sffamily\fontsize{7}{8}\selectfont, text=oteal, anchor=north] at (5.45,3.92)
  {next draw $j + 1$};

\coordinate (bbl) at (0.2,3.62);
\coordinate (bbr) at ($(buy.east)+(0.4,0)$);
\node[draw=onavy, line width=0.9pt, rounded corners=3pt,
      fit=(tb)(pred)(dec)(buy)(skip)(bbl)(bbr), inner sep=5pt] (panelb) {};

% the reference, apart from the policies: it sees the labels
\node[box, draw=black, dashed, fill=white, text width=40mm] (oracle) at (13.55,6.2)
  {\textbf{Reference, not a policy}\\ a hindsight-greedy oracle picks each run's draws
   knowing its labels; it shows how much better placement is possible, in both
   tasks};

% ====================================================== C: two evaluations --
\node[ptitle, text=ogreen] (tc) at (0,2.72)
  {C\quad Two tasks scored on each policy's assays};
\coordinate (split) at (7.9,2.42);
\draw[line width=1.6pt, draw=ogreen] (panelb.south -| split) -- (split);
\node[font=\sffamily\bfseries\fontsize{7.6}{9}\selectfont, text=ogreen, anchor=west]
  at ($(panelb.south -| split)+(0.12,-0.3)$) {the same assayed set $S$ of each policy};
\node[box, draw=ogreen, fill=ogreen!5, text width=70mm] (mon) at (3.95,1.25)
  {\textbf{Monitoring, during the run}\\ the predictions made in the replay before each
   label was known, scored at all $n$ draws\\[3pt]
   {\color{ogreen}assays per run against mean NMAE}};
\node[box, draw=ogreen, fill=ogreen!5, text width=70mm] (rec) at (11.85,1.25)
  {\textbf{Reconstruction, after the run}\\ interpolation, or a Raman model anchored to the\\
   assayed values, scored at the unassayed draws\\[3pt]
   {\color{ogreen}assays per run against reconstruction NMAE}};
\draw[->, line width=1.6pt, draw=ogreen] (split) -| (mon.north);
\draw[->, line width=1.6pt, draw=ogreen] (split) -| (rec.north);

% how the evaluations are used
\node[anchor=north west, text width=158mm, align=left, font=\sffamily\fontsize{7.6}{9.2}\selectfont,
      text=ogrey] at (0,0.3)
  {\textbf{Retrospective frontier}: the cost and accuracy of all settings, compared on
   the runs they are scored on.\\
   \textbf{Training-only selection} (Section~\ref{sec:deploy}): a setting chosen on the
   other campaigns, then applied to the held-out one.};

\end{tikzpicture}}
\caption{Overview of the experiment. (A) Every run is evaluated against a historical archive from which its whole campaign is excluded, separately for each analyte. (B) The run is replayed draw by draw under each policy. At every draw the soft sensor predicts before the assay is known, the policy decides whether to assay the draw, and an assayed value updates the model for later draws. The first and last draws are always assayed. (C) The draws assayed by each policy are scored in two tasks, monitoring during the run and reconstruction after it, which differ in the information available and in the draws that are scored. The hindsight-greedy oracle is a reference and not a policy. Spectra are paired with draws in data preparation (Section~\ref{sec:dataset}), and an assay delay is evaluated separately (Section~S14). Fig.~S1 gives the detailed workflow.}
\label{fig:overview}
\end{figure}
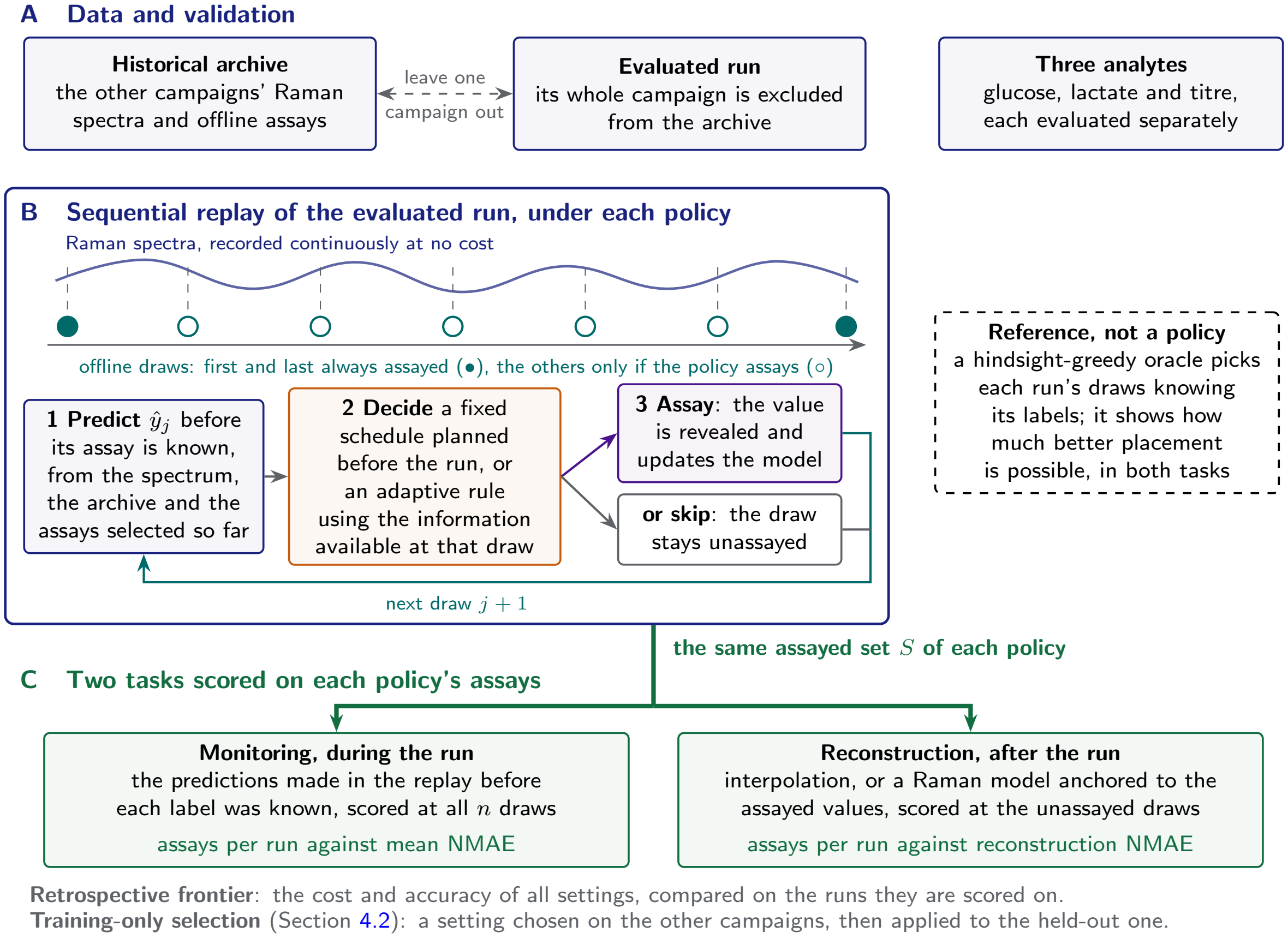

Each run is replayed draw by draw under alternative assay-selection policies, which are the adaptive rules and the fixed schedules, with a historical archive that excludes the campaign of the run. The resulting assay selections are evaluated for both monitoring and retrospective reconstruction (Fig.~\ref{fig:overview}). The Supplementary Methods (Sections~S1 to~S8) provide the detailed workflow (Fig.~S1), the implementation settings and further procedural details.

% the overview sits right after the opening paragraph of the Methods, between paragraphs

\subsection{Dataset and spectral preprocessing}
\label{sec:dataset}

The dataset consists of 45 industrial fed-batch mammalian cell culture runs from fourteen campaigns, and each run is one batch. It is the dataset of our earlier benchmark study \citep{peng2026learning}, which describes the process in more detail. The runs were performed in 5~L bioreactors, Raman spectra were captured in-line and automatically throughout each run, and nine offline quantities were measured on each sample (metabolites, ions and osmolality), including glucose and lactate. Titre was measured separately from this panel. A campaign is one experiment in which one to four bioreactors were run in parallel under similar conditions. The fourteen campaigns cover ten products, so the product and its cell line differ between many of them. This makes a new campaign the unit to which a model must transfer, and the validation is organised by campaign (Section~\ref{sec:model}). Each run lasted 6 to 17 days from its first to its last offline draw. Product identities and formulations are proprietary.

Each spectrum is clipped to the range from 500 to 3000~cm$^{-1}$, which gives 2501 channels. It is then filtered with a first-derivative Savitzky-Golay filter \citep[window 25, polynomial order 2;][]{savitzky1964smoothing} and normalised by its own mean and standard deviation. Because the filter takes the first derivative along the wavenumber axis, the spectral distance compares spectral slopes instead of raw intensities, which removes baseline drift between spectra.

Each offline draw is paired with one spectrum in data preparation. This is done once and in the same way for every method. The pairing aims to give each sample the spectrum that is closest in time and shows the same culture state. It takes the closest spectrum recorded up to 90 minutes after the sample. If a feed followed the sample, it takes the closest spectrum before the sample instead, and if neither exists it takes the closest spectrum overall. The dataset does not record feed times, so a feed is recognised from a rise in glucose at the next draw. This use of a glucose value is a limitation of the historical dataset and not information that the assay-selection rules are assumed to have, since no rule reads the assay value of a draw that it has not selected. In operation, feed timing would be obtained from the process-control system or the feed log. Consequently, the replay assumes that feed timing is known when spectra are paired with retained samples, and a prospective implementation should pair them using recorded feed events. Section~\ref{sec:frontiers} repeats the comparison with a feed-blind pairing that uses no glucose value. The paired spectrum is recorded a median of \AlignMedian{} minutes after the sample and never after the next draw is taken. The replay models the decision whether to assay a sample that has already been taken and retained, and the evaluation depends on the accuracy of these prepared pairs. Section~S4 gives the full procedure, the timing of every pairing and the few draws without a spectrum close to the sample.

We study three analytes. Glucose and lactate are the two analytes of this benchmark for which the historical Raman model achieves a normalised mean absolute error (NMAE) below $0.10$, and the rules were developed on them. Product titre was chosen as a contrast. Raman models of titre are feasible \citep{rubini2025raman}, but the Raman signature of titre itself is weak, so such models rely on correlated metabolites and transfer poorly between processes \citep{umprecht2026titer}. With only the two endpoint assays, the titre model has an NMAE of $0.166$, compared with $0.097$ for glucose and $0.073$ for lactate. Assaying every draw reduces it to $0.078$, so a useful mean-error target can be reached. The titre profile also has a different shape. It rises smoothly, whereas glucose and lactate are driven by feeding, and the time course of titre is a central part of the batch record. Titre is measured on 35 runs from ten campaigns. It was added after the rules and the reconstructors had been fixed on glucose and lactate, so it serves as a held-out test of both. Table~\ref{tab:dataset} summarises the three analytes.

\begin{table}[t]
\centering
\caption{The dataset. \textit{Draws} counts the draws with a reference value for the analyte, which are the decision points, in total and per run. $\mathrm{NMAE}_0$ is the monitoring error with only the two endpoint assays of the benchmark's protocol, the cheapest pattern available to any method, and $\mathrm{NMAE}_\ast$ is the error when every draw is assayed.}
\label{tab:dataset}
\begin{tabular}{lrrrrrrr}
\toprule
 & & & \multicolumn{3}{c}{Draws per run} & & \\
\cmidrule(lr){4-6}
Analyte & Runs & Draws & Min & Max & Mean & $\mathrm{NMAE}_0$ & $\mathrm{NMAE}_\ast$ \\
\midrule
Glucose & 45 & 701 & 7 & 36 & 15.6 & 0.0974 & 0.0634 \\
Lactate & 45 & 685 & 7 & 36 & 15.2 & 0.0727 & 0.0487 \\
Titre & 35 & 460 & 7 & 32 & 13.1 & 0.1663 & 0.0777 \\
\bottomrule
\end{tabular}
\end{table}

NMAE divides the error of each run by the range of that run (Eq.~\eqref{eq:nmae}), so the same absolute error is scored more strictly on a run in which the analyte varies less. Absolute concentrations and titres are proprietary. For this reason, all errors are reported as NMAE and all trajectories are shown scaled to the range of their run.

\subsection{Soft-sensor modelling and campaign-wise validation}
\label{sec:model}

The model configuration is taken from our earlier comparative study on this benchmark \citep{peng2026learning}. Glucose is predicted by partial least squares regression \citep{wold2001pls} and lactate by principal component analysis followed by support vector regression \citep{jolliffe2016pca,smola2004tutorial}. Their hyperparameters were tuned in that study, for each evaluated campaign on the historical archive that excludes this campaign. Titre was not covered there. For titre, principal component analysis followed by a Gaussian process \citep{rasmussen2006gp} matched the accuracy of the best alternatives and was selected because its fitting cost was about an order of magnitude lower, and its hyperparameters were tuned under the same protocol. The resulting configurations are shared by all rules and schedules (Section~S5). Because the model configuration is kept fixed, the sampling decision is the only factor that varies between conditions.

The model is adapted by just-in-time learning (JITL) \citep{cheng2004jitl,fujiwara2009jitl}. At each prediction, the model is refitted on the $k = 100$ nearest neighbours in spectral distance, taken from the historical archive and the assays selected so far in the run. Local refitting of this kind is a standard adaptive soft sensor strategy for drifting processes \citep{kadlec2011adaptation}. It has been developed for cell culture monitoring \citep{peng2025jitl} and used to calibrate and maintain industrial Raman models \citep{tulsyan2020rtjitl}. Replaying the complete benchmark, with every rule and schedule on every analyte and both tasks, takes about twenty hours on one workstation.

Validation is leave-one-campaign-out. The archive for a test run excludes every run of the same campaign and not only the run itself, which follows the standard argument for grouped cross-validation on structured data \citep{roberts2017crossvalidation}. The seeds and partitions are listed in Section~S6.

\subsection{Monitoring error and mean-error targets}
\label{sec:metric}

For a run with draws $j = 1, \dots, n$, predictions $\hat{y}_j$ and reference values $y_j$, the normalised mean absolute error is
\begin{equation}
\nmae = \frac{\frac{1}{n}\sum_{j=1}^{n}\lvert \hat{y}_j - y_j \rvert}{\max_j y_j - \min_j y_j}.
\label{eq:nmae}
\end{equation}
Every prediction is prequential, which means that the model that predicts draw $j$ has only seen the assays selected strictly before $j$. The score covers every draw, whether it is assayed or not.

Targets are defined as fractions of each analyte's own range between the assay-everything error $\nmae_\ast$ and the endpoints-only error $\nmae_0$ of Table~\ref{tab:dataset},
\begin{equation}
\tau_f = \nmae_\ast + f\,\bigl(\nmae_0 - \nmae_\ast\bigr),
\qquad f \in \{0,\,0.15,\,0.30,\,0.45,\,0.60,\,0.80,\,1.0\},
\label{eq:targets}
\end{equation}
so $f = 0$ asks for the accuracy of assaying every draw and $f = 1$ for an accuracy no better than that of the endpoints alone. These targets index relative operating points between the two errors of each analyte. They are not process specifications, tolerances that a site would state in concentration units, or guarantees on individual batches. Assaying every draw does not give the lowest possible error, because under JITL an additional label can displace a better neighbour, so a well-chosen subset can be more accurate (Section~\ref{sec:oracle}). The grid of targets is the same for every run. On the frontiers of Section~\ref{sec:eval}, the grid is computed once from all runs, which only determines where the operating points lie. In the training-only selection of Section~\ref{sec:eval}, where a target is a requirement to be met on a new campaign, Eq.~\eqref{eq:targets} is recomputed in each fold from the training campaigns alone.

We report performance at three levels of aggregation throughout the paper: the mean NMAE over all held-out runs (to which the targets refer), the mean NMAE within one held-out campaign, and the NMAE of an individual run.

A rule whose signal is in the units of the analyte cannot compare it with $\tau$ directly and needs an absolute tolerance. We use $\tau\bar{R}$, where $\bar{R}$ is the mean within-run range over the historical runs. This conversion is practical but not exact, because the range of a new run is unknown when the run starts. As a result, the same $\tau\bar{R}$ is a looser requirement on a run with a narrow range and a stricter one on a run with a wide range. The pooled spread of all archive labels would be the wrong scale, because it also contains the variation between runs and is $2.2$ to $2.6$ times the mean within-run range in this dataset.

Each rule also has a \textbf{sampling frequency}. It may consider every draw, or only the first draw of each day, of every second day or of every third day. Each pair of a target and a sampling frequency is one setting of a rule, in the same way as each pair of a schedule and a budget is one setting of the baseline. An operator specifies both parts of the setting of a rule: the required accuracy and how often a draw is offered to the rule. A setting gives one operating point, which is the mean NMAE and the mean number of assays per run that it produces.

\subsection{Adaptive assay-selection rules}
\label{sec:rules}

The proposed rule and the four comparison rules differ in the part of the available information on which they act. There is one rule for each of four single-signal families and one combination rule. The proposed rule acts on \textbf{spectral distance} (\textsc{novelty}). It treats a spectrum that is unlike any known spectrum as one on which the model extrapolates \citep{pimentel2014novelty}, because the error of a soft sensor grows with the distance from its training data \citep{kaneko2011applicability}. \textbf{Calibrated uncertainty} (\textsc{conformal}) estimates the prediction error with a conformal interval, whose width is in the units of the analyte \citep{vovk2022algorithmic,angelopoulos2023conformal}. \textbf{Realised error} (\textsc{feedback}) uses the errors observed on the assays already selected, and \textbf{prediction dynamics} (\textsc{velocity}) uses the change of the prediction of the model from one draw to the next. \textsc{hybrid} combines spectral distance with realised error. Realised error appears to be the most direct signal because it measures the quantity in which the target is expressed, but the results show that it is the least effective one (Section~\ref{sec:negatives}). Table~S1 gives the reasoning behind each family and Table~S2 defines each rule exactly.

The novelty rule tests the primary hypothesis of the study. Three things were fixed before the analysis: the hypothesis that a rule acting on spectral novelty would need fewer assays than fixed schedules, the primary comparison, and its two analytes, glucose and lactate. Other parts were settled during the study with the data in hand. First, the exact form and operating parameters of the rule were developed together with those of the comparison rules in exploratory work that ended in a screen of eight rules. Second, the four comparison rules were chosen from this screen after the analysis, so that each represents a distinct decision principle. Third, the compulsory endpoint assays of Section~\ref{sec:setting-monitoring} and the training-only selection of Section~\ref{sec:eval} were introduced during the study. Titre was added after the rules had been fixed on glucose and lactate (Section~\ref{sec:dataset}). The other three rules of the screen were variants of the reported signals: a spectral distance that also compares the prediction with known labels, a conformal width inflated by a fixed factor, and a second combination rule. They are not reported, but they remain in the multiplicity correction and in the construction of the accuracy window (Section~\ref{sec:eval}). Accordingly, the glucose and lactate comparisons should be interpreted as retrospective development and internal validation and not as independent confirmatory tests. The multiplicity correction of Section~\ref{sec:eval} accounts for the stated comparisons, but it cannot remove the optimism that comes from developing the rule on the same dataset. Confirmation requires independent campaigns that are evaluated after the rule and its operating procedure have been fixed.

Each rule compares a signal with a threshold at every draw that its sampling frequency admits, and the draw is assayed when the signal exceeds the threshold. The decision is made anew at the next admitted draw, so a rule that has declined a draw can still assay a later one. The exception is a rule such as \textsc{feedback}, whose signal can only change through new assays (Section~\ref{sec:negatives}). Throughout, $q$ denotes a quantile that is linked to the target through its fraction $f$ in Eq.~\eqref{eq:targets}, with $q = f$ clipped to $[0.05, 0.95]$. A tight target gives a low threshold and frequent assays. This link between the target and the threshold is a monotone heuristic that orders the settings, and it does not calibrate the signal to the future NMAE. The setting used for a target is therefore selected on historical campaigns so that their mean error meets the target (Section~\ref{sec:eval}), and Section~\ref{sec:deploy} tests whether its mean error then meets the target on a new campaign.

\textsc{novelty} assays draw $j$ when the Euclidean distance $d_j$ from the preprocessed spectrum at $j$ to its nearest neighbour among the archive and the draws already assayed exceeds a threshold $d_q$. We call $d_j$ the novelty of the draw. The threshold is calibrated on the archive alone. For $200$ archive spectra chosen at random, the distance to the nearest other archive spectrum is computed, and $d_q$ is the $q$-th quantile of these distances. This is how a nearest-neighbour applicability domain is constructed \citep{sahigara2013knn}, but here it is used to trigger an assay instead of flagging a prediction. A draw whose novelty is below the threshold is no further from the reference set than an archive spectrum at the $q$-th quantile is from the rest of the archive. The spectrum of an assayed draw joins the reference set as soon as the draw is selected, because only its label has to wait for the assay.

The other four rules are described briefly here. \textsc{conformal} assays while the half-width of a locally weighted split-conformal interval \citep{lei2018distributionfree}, which is rebuilt at every draw on the neighbours of the just-in-time fit, exceeds $\tau\bar{R}$. Its calibration assumes exchangeability \citep{barber2023beyond}, which a new campaign violates, and the interval of this conformal predictor undercovers held-out draws (Section~S2). \textsc{feedback} stops assaying once the mean absolute error observed on the draws already assayed falls below $\tau\bar{R}$, where each error is the one that the model made before the label of that draw was known. \textsc{velocity} assays when the change of the prediction between consecutive draws exceeds the $q$-th quantile of the changes between consecutive archive labels. The change is measured per draw and not per unit of time. \textsc{hybrid} assays when either the novelty ratio $d_j / d_q$ or the ratio of the realised error to $\tau\bar{R}$ exceeds one.

\subsection{Fixed-schedule baseline}
\label{sec:baseline}

\begin{figure}[H]
\centering
\includegraphics[width=\textwidth]{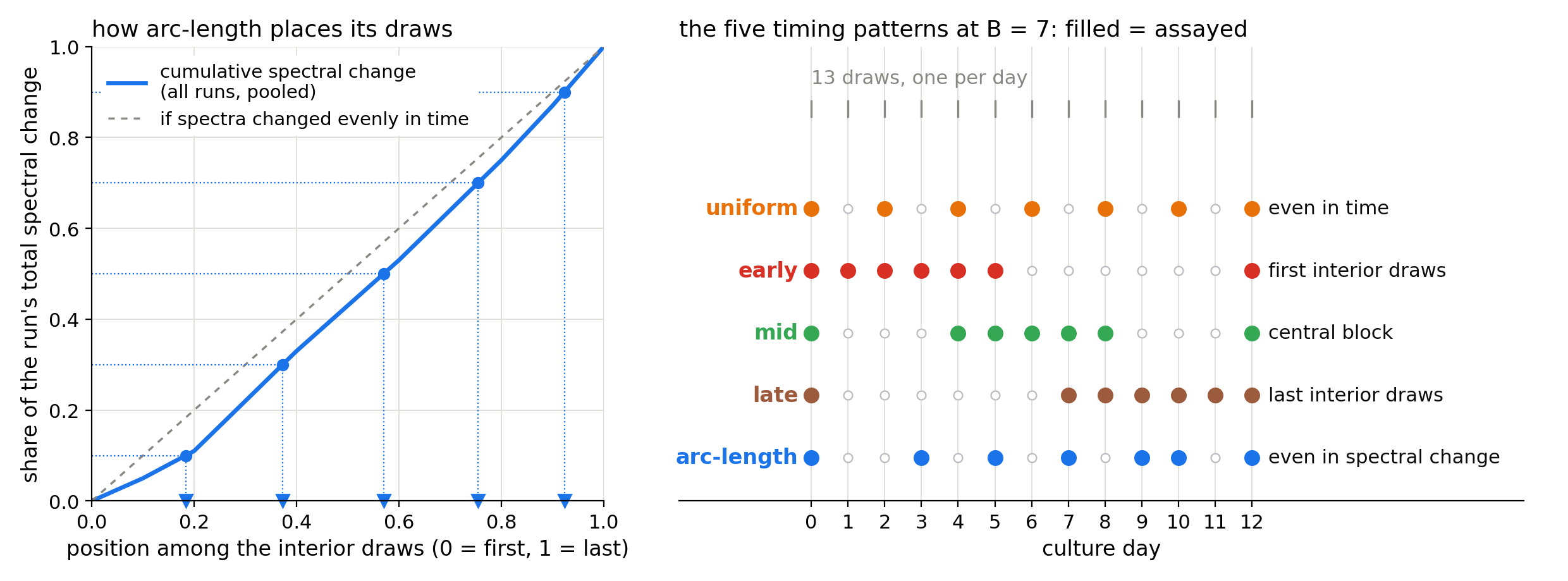}
\caption{How the fixed schedules place their draws. Left: the population arc-length profile, which is the cumulative share of spectral change against the position among the interior draws of a run. It is computed once from all runs pooled, and a campaign-excluded profile is checked in Section~S14. Equal steps of spectral change (dotted) map to positions (triangles) that are sparse early and dense late. Right: the draws that each of the five timing patterns assays at $B = 7$, which are the two compulsory endpoints and five interior draws, on an idealised run of 13 draws with one draw per day. Filled points are assayed. Each pattern is drawn in its plain form. Its before-feed and after-feed forms choose the same days and differ only in which draw they assay on a day with two draws.}
\label{fig:schedules}
\end{figure}

The baseline is the lower envelope of ten fixed schedules at every budget. A fixed schedule chooses its $B$ draws before the run starts, from the timing of the run and of its feeds alone. These are the two compulsory endpoints and $B - 2$ interior draws. The ten schedules consist of five timing patterns, each in a before-feed and an after-feed form (Fig.~\ref{fig:schedules} and Section~S3). \textsc{uniform} spreads the draws evenly across the run and is the conventional default. \textsc{early}, \textsc{mid} and \textsc{late} take a block of draws at the start, in the middle or at the end of the run. \textsc{arc-length} spreads the draws evenly in spectral change instead of in time, using a population profile of the cumulative spectral path length against the position in the run. The form determines which draw is assayed on a day with more than one draw, the one before or the one after the feed, and it is written as a suffix, as in \textsc{uniform-after}. The plain form of a pattern applies it without this choice and uses no feed information. It is not part of the baseline and serves as a check (Section~\ref{sec:frontiers}). Taking the envelope makes the baseline strong, because an adaptive rule must beat the best of ten schedules chosen with hindsight at every accuracy level, and not one schedule fixed in advance. We call this envelope the best fixed schedule. The training-only selection of Section~\ref{sec:eval} instead chooses one schedule and one budget on the training campaigns, which we call the training-selected schedule.

Two inputs of the baseline use information that a prospective, campaign-excluded design would not have. First, the feed forms need to know which draws follow a feed. Because the dataset does not record feed times, a draw is labelled after-feed when glucose has risen by more than $0.2$~g/L since the previous draw and before-feed when it has fallen by more than this amount. In deployment, the feed log provides the same information. The glucose values enter a schedule only through this label, and no rule uses the label. Second, the arc-length profile was computed once from all runs, so the campaign of the scheduled run contributed to it. A third input affects every method and not only the baseline: the pairing of spectra with draws uses the glucose value of the next draw in the same way (Section~\ref{sec:dataset}). Section~S14 checks all three.

\subsection{Hindsight-greedy oracle}
\label{sec:oracle}

To put the size of a saving into context, we add a hindsight-greedy oracle as a reference. For each run, the oracle knows the reference values of the run. It starts from the two endpoints and adds one interior draw at a time, always the draw that reduces the final NMAE of the run the most. This gives an assay order and an error at every assay count. The oracle chooses a \textit{subset} of draws and not a stopping time, because the rules also assay scattered subsets. For a given accuracy, the count may differ between runs, as it does under an adaptive rule. Both choices give the oracle the same action space as the rules.

The oracle is a reference and not a proven bound. Greedy selection does not necessarily find the best subset of a given size. In addition, an extra label can displace a better neighbour under JITL, so the error does not decrease monotonically with the number of assays. On the runs that are short enough to enumerate every subset, the average frontier assay cost of the oracle (the AUC of Section~\ref{sec:eval}) is within \GreedyMonAUCDiffMax{} assays per run of that of an exhaustive search (Section~S17). The gap between a causal rule and the oracle shows how much better the placement could be with information that the rule does not use, but it does not show which information that is.

\subsection{Cost-accuracy evaluation and statistical analysis}
\label{sec:eval}

We ask two questions of every method. The first is retrospective: across a range of mean-error targets, how many assays per run does the method need? The second is operational: if a setting is chosen on historical campaigns for a target, does the mean error on a new campaign meet this target, and at what spend? The frontier answers the first question and the training-only selection answers the second. The reconstruction task asks a third question of the same assays. Table~\ref{tab:layers} summarises how each evaluation chooses its settings and what it supports.

\begin{table}[t]
\centering
\caption{The three evaluations, how each chooses the settings it scores, and what it supports.}
\label{tab:layers}
\small
\begin{tabular}{@{}>{\raggedright\arraybackslash}p{3.3cm}>{\raggedright\arraybackslash}p{6.4cm}>{\raggedright\arraybackslash}p{5.9cm}@{}}
\toprule
Evaluation & How the settings are chosen & What it supports \\
\midrule
Retrospective frontier (Sections~\ref{sec:frontiers}, \ref{sec:negatives} and~\ref{sec:titre}) & Each method's cheapest setting at every accuracy, chosen on the runs it is scored on & A global descriptive comparison of methods over the accuracy window, as the average frontier assay cost (AUC), on which the primary hypothesis is tested \\
Training-only selection (Section~\ref{sec:deploy}) & One setting per target, chosen on the other campaigns and applied unchanged to the held-out campaign & The spend and mean accuracy of a setting applied to a new campaign: the principal monitoring evidence \\
Reconstruction (Sections~\ref{sec:recon-results} and~\ref{sec:titre-plan}) & The assays of the monitoring patterns, of fixed schedules or of calendars chosen on other campaigns, with the unassayed draws estimated after the run & The accuracy of the batch record at the draws not assayed \\
\bottomrule
\end{tabular}
\end{table}

For each method, the per-run results at each setting are averaged into one operating point with mean NMAE $e$ and mean assays per run $c$. The frontier of the method is the lower envelope of its points together with the endpoints-only point $(\nmae_0, 2)$, which every method has:
\begin{equation}
C_m(e) = \min\{\, c_i : e_i \le e \,\}, \qquad
\overline{\mathrm{AUC}}_m = \frac{1}{e_{\mathrm{hi}} - e_{\mathrm{lo}}}\int_{e_{\mathrm{lo}}}^{e_{\mathrm{hi}}} C_m(e)\,\mathrm{d}e .
\label{eq:auc}
\end{equation}
$C_m(e)$ is a non-increasing step function that gives the lowest spend at which method $m$ reaches the mean accuracy $e$. Its average over a window of accuracies is the average frontier assay cost, in assays per run, and a smaller value means a cheaper method. We abbreviate it as AUC, because it is the area under the frontier divided by the width of the window. The window is shared by all methods. Its upper end is $e_{\mathrm{hi}} = \nmae_0$, and its lower end $e_{\mathrm{lo}}$ is the lowest mean NMAE reached by any method evaluated in the replay, which is that of the hindsight-greedy oracle in the observed runs (Section~S7). Where a method cannot reach an accuracy at any spend, $C_m(e)$ is set to the mean number of draws per run. This is a penalty that represents falling back to assaying every draw. It is not the cost of reaching that accuracy, which assaying every draw may not reach either. A high AUC can therefore reflect accuracies that a method never reaches as well as the assays that it selects, and the figures shade the accuracies that none of the causal curves shown reaches. The difference between two AUCs is the number of assays saved at matched mean accuracy, averaged over the window. The saving at an individual setting is reported by the training-only selection. We also report the error at matched spend, which is the lowest mean NMAE that each method reaches at a mean spend of at most $c$ assays (Section~S11). The AUC is computed with the trapezoidal rule on 400 points (Algorithm~S1).

On a frontier, each method is free to choose its best setting on the runs on which it is scored. \textit{Training-only selection} removes this freedom. It is run at the five interior targets, $f = 0.15$ to $0.80$, and for each held-out campaign $H$ it proceeds in three steps. First, the other campaigns are replayed as if $H$ did not exist. Each of their runs is predicted from an archive that excludes both its own campaign and $H$, and the novelty threshold, its reference set and the arc-length profile are rebuilt without $H$. Second, the target $\tau_f$ of Eq.~\eqref{eq:targets} is recomputed on these replays, and the setting of each method is the cheapest one whose mean NMAE meets the target. If no setting meets it, the method falls back to assaying every draw, which does not necessarily meet the target either. This fallback was not needed in any of the \FallMeanCells{} selections (Section~S12). Third, the selected setting is applied unchanged to $H$, and the runs of $H$ are judged against the same target (Section~\ref{sec:deploy}). Every campaign is held out once, and no quantity used to select the setting for $H$ is computed from $H$. We call a selection archive-nested when its archives, reference sets and thresholds exclude the held-out campaign in this way. The replays use the model configuration that was tuned for $H$, that is, on all campaigns other than $H$. This configuration has therefore already seen the campaign of each replayed run, so the selection is conditional on it (Sections~\ref{sec:limitations} and~S12).

A gap is the difference between two AUCs and is positive when the named method is cheaper than the best fixed schedule. Observed gaps are reported as differences between point estimates. Their uncertainty is estimated by rebuilding the frontiers, the window and the oracle within paired bootstrap resamples \citep{efron1979bootstrap}, with 5000 resamples at each of two levels. Resampling \textit{runs} asks whether the ranking would hold for a different set of runs from the same campaigns. Resampling \textit{campaigns}, in which all runs of a resampled campaign enter together, follows the grouping used in validation and asks whether the ranking would hold for a different set of campaigns. With fourteen campaigns, and ten for titre, it is the more conservative of the two levels and is itself approximate. Intervals are percentile intervals, and $p$ is the two-sided empirical $p$-value with the plus-one correction \citep{north2002note}, whose smallest possible value with 5000 resamples is $0.0004$. The percentile construction is used because the AUC of a lower envelope has no convenient variance formula. The bootstrap distribution of a gap is not centred on the observed gap, so the intervals and $p$-values are approximate (Section~S7). The primary hypothesis is tested on the AUC gap, as described below. Because this inference is approximate, the average frontier assay cost is used primarily as a global descriptive summary of the assay requirements over the accuracy window, and operational conclusions are drawn together with the training-only selection of Section~\ref{sec:deploy}.

Multiplicity corrections are applied within families, and a family keeps every comparison of the underlying analysis, whether the comparison is reported or not. The primary hypothesis is tested on its two comparisons, the novelty rule against the best fixed schedule on glucose and on lactate, at a Bonferroni threshold of $p < 0.025$ \citep{dunn1961multiple} at each resampling level. The other rules and titre are secondary comparisons from an exploratory screen of eight rules on three analytes. They are corrected as a family of the \NCausalCells{} causal (analyte, rule) cells of the screen, at a Bonferroni threshold of $p < \BonfThresh$ and by the Benjamini-Hochberg false discovery rate procedure \citep{benjamini1995controlling} applied to the same cells, each separately for each resampling level. The consistency analysis of Section~S13 and the reconstruction task form their own families in the same way. The intervals and $p$-values of the training-only selection (Section~\ref{sec:deploy}) and of the sensitivity checks (Section~S14) are pointwise and do not belong to a corrected family. Designs that were tried and discarded during the development of the rules on glucose and lactate are not part of any family.

\subsection{Reconstruction methods and evaluation}
\label{sec:recon-methods}

For a run with assayed set $S$, the reconstruction error is
\begin{equation}
\nmae^{\mathrm{rec}}(S) = \frac{\frac{1}{n - \lvert S \rvert}\sum_{j \notin S}\lvert \hat{y}_j - y_j \rvert}{\max_j y_j - \min_j y_j},
\label{eq:recon-nmae}
\end{equation}
which is averaged over the unassayed draws only and divided by the range over all draws of the run. A pattern that assays every draw leaves nothing to reconstruct and is given zero error. At five assays no run is covered completely, whereas at ten assays \FullTenGlu{} of the \FullRunsGlu{} glucose runs, \FullTenLac{} of the lactate runs and \FullTenTit{} of the \FullRunsTit{} titre runs are. Frontiers and AUC follow Eq.~\eqref{eq:auc} with this error on the accuracy axis. The window extends from zero error to the endpoints-only reconstruction error $\nmae_0^{\mathrm{rec}}$, which is the error of the raw Raman refit described below with the two endpoints alone: \RecAnchorGlu{}, \RecAnchorLac{} and \RecAnchorTit{} for glucose, lactate and titre. It differs from the monitoring $\nmae_0$ because it is retrospective and scored on the unassayed draws only. Interpolation from the two endpoints alone has a much larger error on glucose and lactate, at \RecInterpEndsGlu{} and \RecInterpEndsLac{}, and a larger error on titre, at \RecInterpEndsTit{}.

The two reconstructors differ in the information that they use. \textsc{interp} connects the assayed values with straight lines in time and holds the nearest value beyond them. It is the current practice and, because it needs no spectra, it can be applied to any process. \textsc{raman} refits the soft sensor retrospectively for each unassayed draw on its $k = 100$ nearest neighbours among the archive and \textit{every} assayed draw of the run, including later ones. It then anchors the raw prediction $\tilde{y}_j$ to the assayed values by interpolating the residuals of the model at these values,
\begin{equation}
\hat{y}_j = \tilde{y}_j + \mathrm{interp}\bigl(t_j;\; t_S,\; y_S - \tilde{y}_S\bigr),
\label{eq:anchored}
\end{equation}
so the record is exact at every assayed draw and informed by the spectra between them. Anchoring does not change any conclusion here, since the raw refit alone is within $0.8$ AUC of the anchored form under every inherited pattern.

Three kinds of assay patterns are scored. \textit{Inherited} patterns are taken unchanged from the monitoring task. They are the ten fixed schedules at budgets from $2$ to $10$, with the envelope taken separately for each reconstructor, and the pattern of the \textsc{novelty} rule at each setting. \textit{Searched calendars} are fixed sets of culture days that are chosen leave-one-campaign-out to minimise the error of each reconstructor. The days are chosen on the runs of the other campaigns. For \textsc{raman}, however, these runs are reconstructed from archives that exclude only their own campaign, so the runs of the held-out campaign are in the archives that score the candidate calendars. Unlike the training-only selection of Section~\ref{sec:eval}, the calendar search is therefore not archive-nested, and its results are reported as exploratory. \textit{Hindsight references} choose the draws of each run greedily with hindsight, either for reconstruction or by replaying the order of the monitoring oracle. Like the monitoring oracle, they are references and not proven bounds. Under interpolation the greedy reference is weak, because the value of a knot depends on the other knots chosen with it (Section~S8).

Inference follows Section~\ref{sec:eval}. The first corrected family consists of the \ReconNCells{} AUC gaps against \textsc{interp} on the best fixed schedule (\textsc{raman} on the schedule, and both reconstructors on the \textsc{novelty} patterns, for three analytes), tested at $p < \ReconBonf$. The second family consists of the calendar comparisons, which use the mean over spends $c = 3$ to $10$ of the error at matched spend and are tested at $p < \ReconOptBonf$. As in the monitoring family, this threshold is computed over all \ReconOptNCells{} comparisons of the calendar analysis, including twelve that are not reported: each calendar scored under the reconstructor for which it was not built, and calendars distilled from the hindsight reference. The contrasts between hindsight references are descriptive.

\FloatBarrier
\section{Monitoring results}
\label{sec:results}

We distinguish two levels of evidence. The retrospective frontiers of Section~\ref{sec:frontiers} compare the attainable cost-accuracy trade-offs of the methods over the complete dataset, whereas the training-only selection of Section~\ref{sec:deploy} asks the more operational question of whether a setting selected without access to a new campaign transfers to that campaign. We therefore place greater weight on the latter when interpreting deployable assay savings.

\subsection{Cost-accuracy performance}
\label{sec:frontiers}

On the frontiers, the baseline is the best fixed schedule, that is, the envelope that gives the lowest spend of any of the ten fixed schedules at each accuracy. Figs.~\ref{fig:frontiers} and~\ref{fig:frontier-titre} show the frontiers for the three analytes. Table~\ref{tab:auc} gives the average frontier assay cost (AUC) of the five rules, and Table~\ref{tab:gaps} gives the gap of the novelty rule against the best fixed schedule at both resampling levels. The gaps of all five rules are in Table~S6.

% the frontier figures and the two tables of this section are top floats declared where
% they are first discussed, so the text runs on beneath them and no float page is needed
\begin{figure}[t]
\centering
\begin{subfigure}{0.74\textwidth}\centering\includegraphics[width=\linewidth]{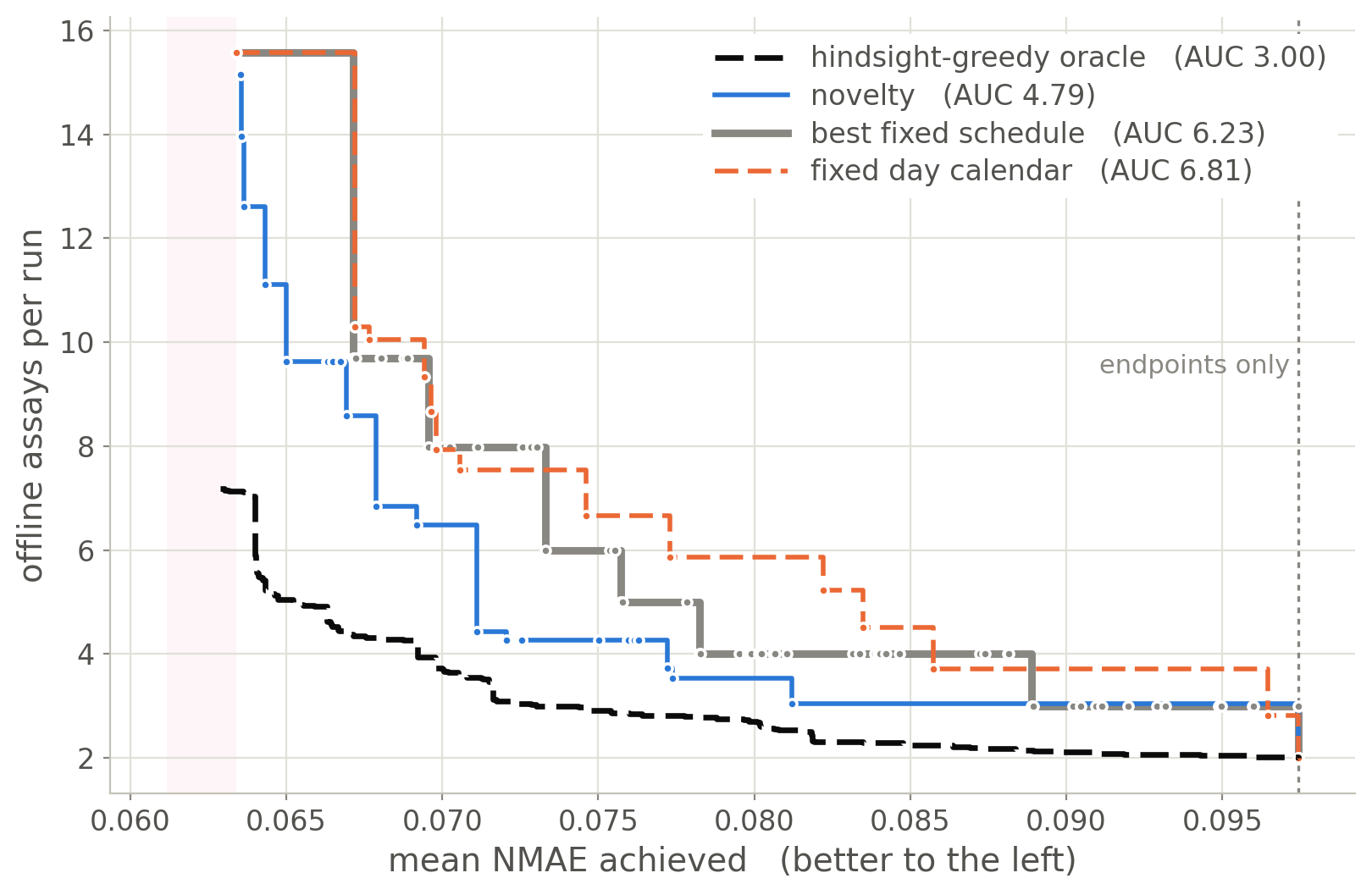}\caption{Glucose.}\end{subfigure}
\caption{Monitoring cost-accuracy frontiers for glucose (a) and lactate (b, in the second part of the figure): assays per run against the mean NMAE reached (better to the left), with the AUC of Eq.~\eqref{eq:auc} in the legend. A curve that is lower and further to the left is cheaper. The dotted line is the endpoints-only accuracy $\nmae_0$. Each curve is drawn only over the accuracies that its method reaches, and beyond them the AUC charges the penalty of Section~\ref{sec:eval}. The shaded band marks accuracies that none of the causal curves shown reaches. For legibility, only four curves are drawn: the hindsight-greedy oracle, \textsc{novelty}, the best fixed schedule and a fixed day calendar selected greedily on the training campaigns as an exploratory check (Section~S15). All five rules are in Table~\ref{tab:auc}.}
\label{fig:frontiers}
\end{figure}

\begin{figure}[t]
\ContinuedFloat
\centering
\begin{subfigure}{0.74\textwidth}\centering\includegraphics[width=\linewidth]{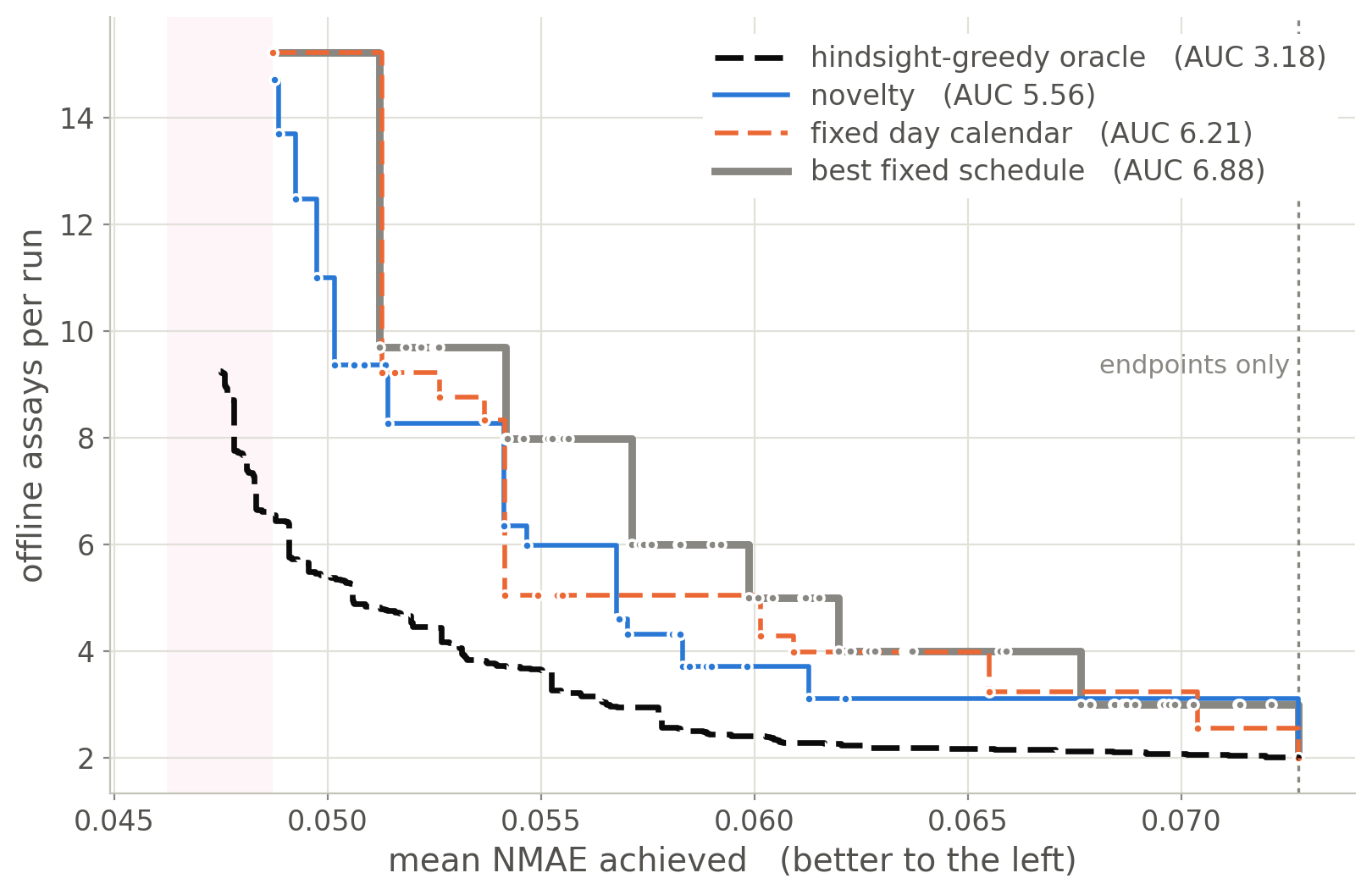}\caption{Lactate.}\end{subfigure}
\caption[]{(continued) Monitoring cost-accuracy frontier for lactate, with the conventions of panel (a).}
\end{figure}

On glucose and lactate, every reported rule except \textsc{feedback} has a lower average frontier assay cost than the best fixed schedule (Table~\ref{tab:auc}). \textsc{novelty} costs \AUCGluNov{} assays per run compared with \AUCGluRef{} on glucose, a gap of $\MonGapGluNov$, and \AUCLacNov{} compared with \AUCLacRef{} on lactate, a gap of $\MonGapLacNov$. A gap of one means one fewer assay per run at matched mean accuracy, averaged over the accuracy window. The saving at a setting chosen for a single target is reported in Section~\ref{sec:deploy}. When runs are resampled, both gaps pass the primary correction ($p = \MonRunPGluNov$ and $\MonRunPLacNov$). Among the secondary comparisons, the only savings that pass their correction on these two analytes are those of \textsc{hybrid}, the other rule that contains a spectral-novelty term ($p = \MonRunPGluHyb$ and $\MonRunPLacHyb$ over runs), and they do not pass it when campaigns are resampled (Table~S6). No rule without a novelty term is significantly cheaper than the best fixed schedule on any analyte after correction. Adding realised error to novelty in \textsc{hybrid} does not reduce the cost, since \textsc{hybrid} costs \AUCGluHyb{} and \AUCLacHyb{} assays per run on the two analytes.

\begin{figure}[t]
\centering
\includegraphics[width=0.74\textwidth]{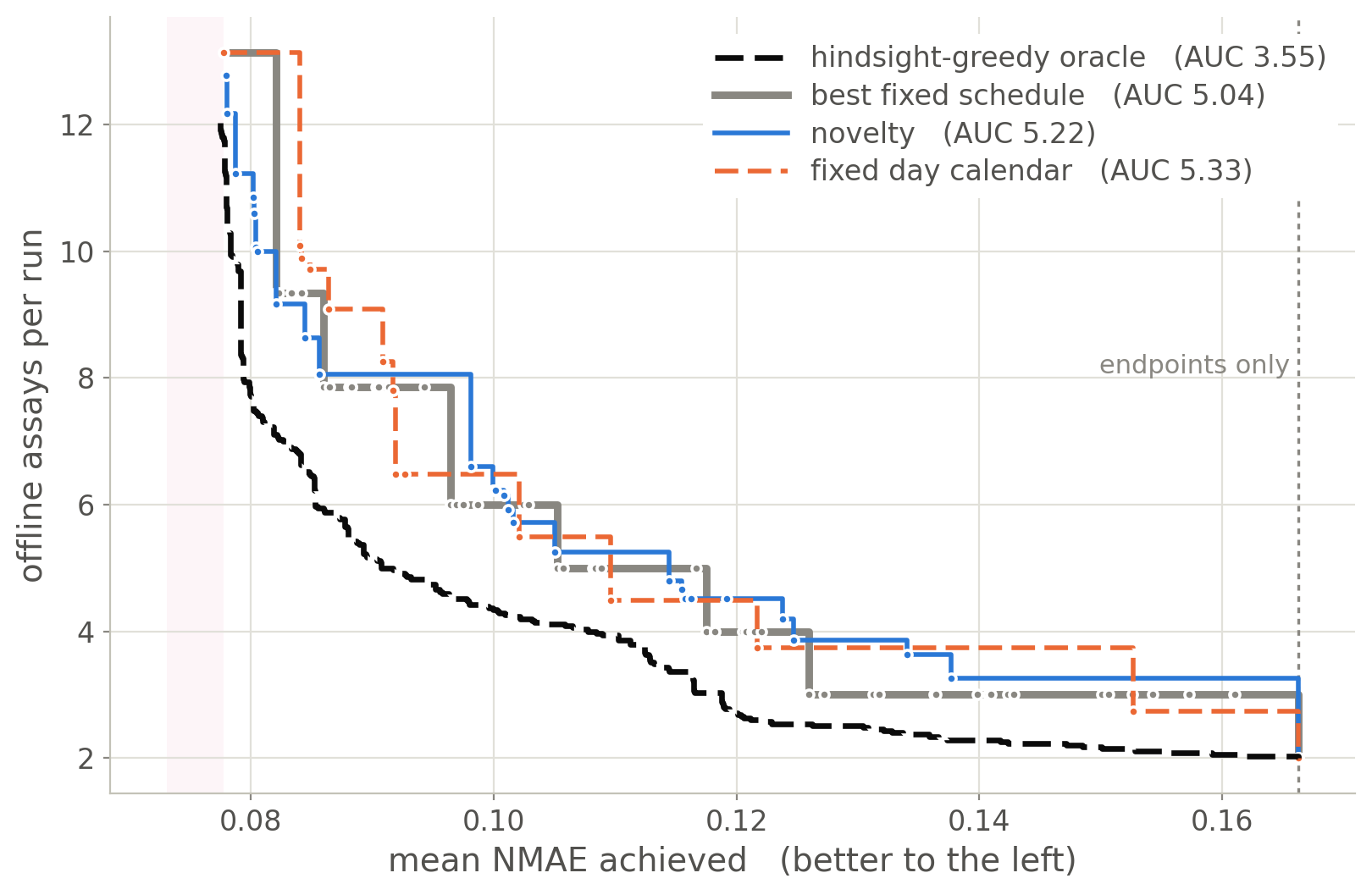}
\caption{Monitoring cost-accuracy frontiers for titre, with the conventions of Fig.~\ref{fig:frontiers}.}
\label{fig:frontier-titre}
\end{figure}

\begin{table}[t]
\centering
\caption{Monitoring AUC, the average frontier assay cost in assays per run over the accuracy window (Eq.~\eqref{eq:auc}), with the accuracies that a method cannot reach charged at the cost of assaying every draw. Lower is cheaper, and no method can fall below two. Rules are ordered by their glucose AUC. The hindsight-greedy oracle is a reference and not a candidate.}
\label{tab:auc}
\begin{tabular}{lrrr}
\toprule
Method & Glucose & Lactate & Titre \\
\midrule
\textsc{novelty} & 4.79 & 5.56 & 5.22 \\
\textsc{hybrid} & 5.05 & 5.70 & 5.21 \\
\textsc{conformal} & 5.22 & 5.92 & 6.28 \\
\textsc{velocity} & 5.82 & 6.48 & 4.83 \\
\midrule
best fixed schedule & 6.23 & 6.88 & 5.04 \\
\midrule
\textsc{feedback} & 11.29 & 13.51 & 12.82 \\
\addlinespace
\emph{hindsight-greedy oracle} & 3.00 & 3.18 & 3.55 \\
\bottomrule
\end{tabular}
\end{table}

Resampling whole campaigns widens the intervals of the novelty rule. The \textsc{novelty} gaps keep their sign in \MonCampWinGluNov{}\% and \MonCampWinLacNov{}\% of the campaign resamples, with intervals of $[\MonCampLoGluNov, \MonCampHiGluNov]$ and $[\MonCampLoLacNov, \MonCampHiLacNov]$. Their $p$-values, \MonCampPGluNov{} and \MonCampPLacNov{}, are below the primary threshold of $0.025$. The savings of \MonAbsGluNov{} and \MonAbsLacNov{} assays per run on glucose and lactate occur at accuracies that both methods reach and are not an effect of the penalty of Section~\ref{sec:eval}. Both methods reach \PenBothGlu\% and \PenBothLac\% of the window on glucose and lactate, and the whole of each gap comes from this shared range. Averaged over the shared range alone, the saving is \PenGCommonAbsGlu{} and \PenGCommonAbsLac{} assays per run (Table~S7).

\begin{table}[t]
\centering
\caption{Gap of the novelty rule against the best fixed schedule, positive where the rule is cheaper. $\Delta$AUC is the observed difference of the AUCs of Table~\ref{tab:auc}; intervals and $p$ come from 5000 paired resamples of runs or of whole campaigns. Bold marks $p$ below the Bonferroni threshold of $0.025$ for the two primary comparisons, glucose and lactate (Section~\ref{sec:eval}); titre is a secondary comparison and is not significant at either level. The gaps of all five reported rules are in Table~S6.}
\label{tab:gaps}
\begin{tabular}{lrrrrr}
\toprule
 & & \multicolumn{2}{c}{Resampling runs} & \multicolumn{2}{c}{Resampling campaigns} \\
\cmidrule(lr){3-4}\cmidrule(lr){5-6}
Analyte & $\Delta$AUC & 95\% CI & $p$ & 95\% CI & $p$ \\
\midrule
Glucose & +1.44 & [+0.63, +2.01] & \textbf{0.0004} & [+0.34, +2.11] & \textbf{0.0104} \\
Lactate & +1.32 & [+0.53, +1.70] & \textbf{0.0008} & [+0.21, +1.76] & \textbf{0.0164} \\
Titre & $-$0.18 & [$-$0.55, +0.18] & 0.3131 & [$-$0.75, +0.35] & 0.4847 \\
\bottomrule
\end{tabular}
\end{table}

Part of the saving could come from timing alone, that is, from culture days that are worth an assay on every run. We examined this in an exploratory check with a fixed day calendar, which was selected greedily to minimise the monitoring NMAE on the training campaigns and scored on the held-out campaign. On lactate, where the selected days are stable across campaigns, the calendar captures some timing benefit, with an AUC of \CalLacLearned{} compared with \AUCLacRef{} for the best fixed schedule. On glucose it transfers poorly (\CalGluLearned{} compared with \AUCGluRef{}). On neither analyte does its AUC reach that of the novelty rule. Like the search for the Raman reconstruction calendars, the calendar search is not archive-nested, so this check is exploratory (Section~S15).

Two further comparisons put the size of the effect into perspective. First, at matched spend the difference in accuracy is small. Averaged over three to ten assays, it is \EasAbsGlu{} NMAE on glucose and \EasAbsLac{} on lactate in favour of the rule and is not significant (Table~S9). Because the error changes little with the number of assays, a saving of one assay per run corresponds to a small change in accuracy. Second, we restricted the rule to its best single sampling frequency, at which every draw is admitted, and compared it with the best single schedule instead of comparing the two envelopes. This schedule is \textsc{arc-length-after} on glucose and \textsc{uniform-after} on lactate. The saving is then about half as large, at $0.64$ on glucose and $0.62$ on lactate, and both intervals include zero ($[-0.20, +1.55]$ and $[-0.20, +1.48]$, with $p = 0.16$ and $0.15$ over runs).

Assay turnaround time affected the strength of the evidence. When each selected assay result was withheld until $24$ hours after its sample was taken, the selected draws did not change, because the rule decides from spectra, but the model was adapted on fewer labels. The delay changes the curves of both methods, so this check uses an accuracy window that is recomputed from the rule and the ten schedules alone. On this window, the savings remained positive, at \DelayDayAbsGlu{} assays per run on glucose and \DelayDayAbsLac{} on lactate, compared with \DelayNoneAbsGlu{} and \DelayNoneAbsLac{} without the delay. However, their campaign-level $p$-values increased to \DelayDayCampPGlu{} and \DelayDayCampPLac{} (Table~S13). The direction and approximate size of the effect were retained, but the statistical evidence was weaker, particularly for lactate. The practical benefit of adaptive assay selection therefore depends partly on how quickly the selected reference measurements become available for model adaptation.

Four further checks each change one assumption. The first replaces the baseline by the five plain timing patterns, which use no feed information, and the second uses a campaign-excluded arc-length profile. The third is restricted to the 35 runs with titre, and the fourth removes the four draws without a spectrum within two hours of the sample. The glucose and lactate gaps keep their sign under each of them (Section~S14). Without feed information the baseline is weaker and the gaps are larger, at $\FeedFreeGapGlu$ and $\FeedFreeGapLac$. On the runs with titre they are $\TitreRunsGapGlu$ and $\TitreRunsGapLac$, so the contrast with titre is not caused by the different sets of runs. We also found no sign that the saving is obtained at the expense of the worst-monitored runs. At matched mean accuracy, no increase in the across-run dispersion of NMAE is significant after correction at either resampling level on any analyte, and on glucose and lactate the point estimates favour the rule. The 90th percentiles of the per-run NMAE under the rule and under the schedule are also close, at \TailPNovGlu{} and \TailPSchGlu{} on glucose. Individual runs do change in both directions, and the spend of the rule varies more between runs because it uses more assays on the runs that drift (Section~S13).

The last check concerns the pairing of spectra with samples, which recognises feeds from glucose values (Section~\ref{sec:dataset}). We repeated the comparison with a feed-blind pairing, which pairs every sample with the first spectrum recorded at the sample time or up to 90 minutes after it and reads no glucose value. On a window recomputed as for the delay, the savings are as large as before, at \PairNofeedAbsGlu{} assays per run on glucose and \PairNofeedAbsLac{} on lactate. The lactate difference remains significant ($p = \PairNofeedRunPLac$ over runs and \PairNofeedCampPLac{} over campaigns), but the glucose difference does not ($p = \PairNofeedRunPGlu$ and \PairNofeedCampPGlu{}). Without the exception for feeds, a sample taken just before a feed is paired with a spectrum of the fed culture. The glucose sensor itself then becomes less accurate, with an NMAE of \PairNofeedAllNmaeGlu{} compared with \PairOrigAllNmaeGlu{} when every draw is assayed, whereas the lactate sensor is practically unchanged, at \PairNofeedAllNmaeLac{} compared with \PairOrigAllNmaeLac{}. We also took the envelope over the five plain timing patterns, so that no glucose value enters the replay except as the label to be predicted. On a window recomputed from the rule and these five patterns, the gaps are $\FBlindGapGlu$ and $\FBlindGapLac$, compared with $\FBlindBenchGapGlu$ and $\FBlindBenchGapLac$ with the pairing of the benchmark, and the glucose $p$-values are \FBlindRunPGlu{} and \FBlindCampPGlu{}. The glucose result on the frontier therefore assumes that feed timing is known when spectra are paired with samples, which a feed log would provide. The savings of settings selected on other campaigns persist without this assumption (Section~\ref{sec:deploy}).

\subsection{Operating-point selection for held-out campaigns}
\label{sec:deploy}

\begin{table}[t]
\centering
\caption{Operating settings selected on the training campaigns and applied unchanged to each held-out campaign (Section~\ref{sec:eval}). $\tau$ is the mean fold target over held-out runs. NMAE and Assays are held-out means over all runs, with an asterisk where the mean exceeds $\tau$; $>\tau$ is the share of individual runs above their own fold's target. Saving is the schedule's assays minus the rule's, with a pointwise 95\% interval from resampling campaigns.}
\label{tab:loco}
\begingroup\footnotesize\setlength{\tabcolsep}{4pt}\begin{tabular}{llrrrrrrrr}
\toprule
 & & & \multicolumn{3}{c}{\textsc{novelty}} & \multicolumn{3}{c}{Fixed schedule} & \\
\cmidrule(lr){4-6}\cmidrule(lr){7-9}
Analyte & $f$ & $\tau$ & NMAE & Assays & $>\tau$ & NMAE & Assays & $>\tau$ & Saving [95\% CI] \\
\midrule
Glucose & 0.15 & 0.0698 & 0.0679 & 7.73 & 42\% & 0.0687 & 8.98 & 49\% & +1.24 [$-$0.09, +2.71] \\
 & 0.30 & 0.0754 & 0.0720 & 4.20 & 31\% & 0.0751 & 6.22 & 38\% & +2.02 [+0.74, +3.17] \\
 & 0.45 & 0.0811 & 0.0793 & 3.24 & 40\% & 0.0798 & 4.24 & 33\% & +1.00 [+0.36, +1.69] \\
 & 0.60 & 0.0868 & 0.0812 & 3.04 & 38\% & 0.0848 & 3.84 & 33\% & +0.80 [+0.24, +1.35] \\
 & 0.80 & 0.0943 & 0.0812 & 3.04 & 27\% & 0.0879 & 3.09 & 36\% & +0.04 [$-$0.42, +0.50] \\
\midrule
Lactate & 0.15 & 0.0531 & 0.0519 & 8.47 & 42\% & 0.0530 & 9.89 & 38\% & +1.42 [+0.16, +2.78] \\
 & 0.30 & 0.0573 & 0.0576$^{\ast}$ & 5.07 & 49\% & 0.0589$^{\ast}$ & 7.22 & 47\% & +2.16 [+1.24, +3.12] \\
 & 0.45 & 0.0615 & 0.0609 & 3.49 & 44\% & 0.0611 & 5.07 & 44\% & +1.58 [+0.67, +2.34] \\
 & 0.60 & 0.0657 & 0.0609 & 3.13 & 40\% & 0.0641 & 4.07 & 42\% & +0.93 [+0.36, +1.49] \\
 & 0.80 & 0.0713 & 0.0613 & 3.11 & 38\% & 0.0723$^{\ast}$ & 3.00 & 40\% & $-$0.11 [$-$0.67, +0.42] \\
\midrule
Titre & 0.15 & 0.0958 & 0.0915 & 7.60 & 40\% & 0.0878 & 7.63 & 34\% & +0.03 [$-$1.62, +1.68] \\
 & 0.30 & 0.1107 & 0.1019 & 5.37 & 34\% & 0.1063 & 5.34 & 37\% & $-$0.03 [$-$1.03, +1.20] \\
 & 0.45 & 0.1255 & 0.1168 & 4.46 & 31\% & 0.1150 & 4.34 & 40\% & $-$0.11 [$-$1.00, +0.86] \\
 & 0.60 & 0.1404 & 0.1263 & 3.83 & 37\% & 0.1244 & 3.09 & 34\% & $-$0.74 [$-$1.82, +0.16] \\
 & 0.80 & 0.1601 & 0.1377 & 3.26 & 34\% & 0.1272 & 3.00 & 20\% & $-$0.26 [$-$1.00, +0.41] \\
\bottomrule
\end{tabular}\endgroup
\end{table}

Table~\ref{tab:loco} reports the principal monitoring result, which is the performance of operating settings selected with the training-only selection of Section~\ref{sec:eval}, a procedure that never sees the held-out campaign. With settings selected in this way, the novelty rule uses fewer assays than the training-selected schedule at the four tighter targets on glucose and lactate. The saving is \LocoSavingMinTightGlu{} to \LocoSavingMaxTightGlu{} assays per run on glucose and \LocoSavingMinTightLac{} to \LocoSavingMaxTightLac{} on lactate, and the pointwise campaign-level intervals exclude zero in seven of these eight cells, the exception being the tightest glucose target. For example, at the glucose target indexed by $f = 0.30$, the rule uses $4.20$ assays per run compared with $6.22$ for the schedule, a saving of $2.02$ with a pointwise interval of $[+0.74, +3.17]$. The held-out mean NMAE is $0.0720$ compared with $0.0751$, and $31\%$ compared with $38\%$ of the runs are above the target. At the loosest target, the two methods use about the same number of assays. On titre, neither method is significantly cheaper at any target.

These results concern the mean performance over held-out runs and do not imply that the target is met on every batch. Whether the mean error of a setting meets its target on a new campaign is less certain than the saving, and this applies equally to both methods. At the target indexed by $f = 0.30$ on glucose, the held-out mean error minus the target is $\ExcNovGluB$~$[\ExcNovLoGluB, \ExcNovHiGluB]$ for the rule and $\ExcSchGluB$~$[\ExcSchLoGluB, \ExcSchHiGluB]$ for the schedule, so both campaign-level intervals include zero. The difference between the two methods is nominally in favour of the rule but is not significant at any of the four tighter targets on either analyte (Table~S10). The three levels of aggregation of Section~\ref{sec:metric} give different pictures. Pooled over the held-out runs, the mean error of the rule meets all five targets on glucose and four on lactate, compared with five and three for the schedule, and on titre both methods meet all five. Within individual held-out campaigns, the mean meets the target in \LocoNovCampMinGlu{} to \LocoNovCampMaxGlu{} of the \LocoNCampGlu{} glucose campaigns for both the rule and the schedule (Section~S12). At the level of individual runs, between \LocoNovExceedMinGlu{} and \LocoNovExceedMaxGlu{}\% of the glucose runs have an error above their target under the rule, compared with \LocoSchExceedMinGlu{} to \LocoSchExceedMaxGlu{}\% under the schedule. When the selection is instead required to make at least $80\%$ of the training runs individually meet the target, both methods approach exhaustive sampling at the tighter targets. In most folds no setting meets this requirement there, so the selection falls back to assaying every draw, and a pointwise interval excludes zero at only one glucose target (Table~S11). The benefit demonstrated here is therefore an adaptive reduction of assay use at a specified mean-error level, not batch-wise accuracy assurance.

The selection was also repeated under each of the two checks of Section~\ref{sec:frontiers} that weaken the frontier evidence. In each case, both parts of the selection were replayed under the check, that is, the replays of the other campaigns and the held-out runs, and the fold targets were recomputed from the replays of that check (Table~S14). With assay results returned $24$ hours after sampling, the rule uses fewer assays than the schedule at the targets indexed by $f = 0.30$ to $0.60$, by \LocoVDelaySavingMinMidGlu{} to \LocoVDelaySavingMaxMidGlu{} assays per run on glucose and \LocoVDelaySavingMinMidLac{} to \LocoVDelaySavingMaxMidLac{} on lactate. With the feed-blind pairing, the savings are \LocoVFBlindSavingMinMidGlu{} to \LocoVFBlindSavingMaxMidGlu{} and \LocoVFBlindSavingMinMidLac{} to \LocoVFBlindSavingMaxMidLac{}. The campaign-level intervals exclude zero in all twelve of these cells. At the tightest target the evidence is weaker. The interval excludes zero only for glucose under the feed-blind pairing, and under the delay the lactate saving disappears ($\LocoVDelaySaveALac$). On glucose and lactate, the held-out mean error of the rule is at most \LocoVNmaeAboveMax{} NMAE above that of the schedule at every target under both checks.

\subsection{Performance of alternative decision signals}
\label{sec:negatives}

\textsc{feedback} has the highest average frontier assay cost on every analyte, with gaps of $\MonGapGluFeed$, $\MonGapLacFeed$ and $\MonGapTitFeed$ on glucose, lactate and titre, although it selects the fewest assays, at most $2.8$ per run. Each of these losses has $p = 0.0004$, the smallest value that the test can return, at both resampling levels. Once the rule stops, it cannot resume, because its signal can only change through new assays. As a result, it reaches only $33\%$, $14\%$ and $3\%$ of the accuracy window on the three analytes and is charged the penalty of assaying every draw over the rest. The rule stops too early because its signal, the prediction error observed at the draws already assayed, understates the error that follows. At the draw where the rule stops, the signal corresponds to an NMAE of \FbStopSignalGlu{}, \FbStopSignalLac{} and \FbStopSignalTit{} on the three analytes, averaged over runs and settings, whereas the NMAE on that draw and the draws that follow is \FbStopFollowGlu{}, \FbStopFollowLac{} and \FbStopFollowTit{} (Section~S2). The comparison is not between adapting and not adapting the model, because a fixed schedule also updates the model with every assay that it selects. This result concerns the feedback-only rule studied here. It does not show that realised-error feedback is harmful in general, and a rule that combines it with a signal computed from the spectra, as \textsc{hybrid} does, can resume.

\textsc{conformal} has a nominally lower average frontier assay cost than the best fixed schedule on glucose and lactate, but the saving does not pass its correction on either analyte. On titre the rule is significantly more expensive at both resampling levels ($p = 0.0004$). The undercoverage of its interval on new campaigns (Section~S2) probably contributes to this result. An interval that is too narrow indicates less error than the model makes, so the rule stops assaying early. The coverage was measured for the conformal predictor itself, which is fitted on 70 of the 100 neighbours of the just-in-time fit and calibrated on the other 30, and not for the prediction that is scored in monitoring. This study does not isolate whether the interval width, the prediction error or the mapping of the target to a width threshold limits the rule. \textsc{velocity} is nominally cheaper than the best fixed schedule on titre, by \MonAbsTitVel{}, but not significantly ($p = \MonRunPTitVel$ over runs and \MonCampPTitVel{} over campaigns).

\subsection{Titre monitoring performance}
\label{sec:titre}

No tested rule significantly outperforms the best fixed schedule on titre. \textsc{novelty} is nominally more expensive, with an AUC of \AUCTitNov{} compared with \AUCTitRef{} ($p = \MonRunPTitNov$). At matched spend it is also less accurate, with an NMAE of \EasNovTit{} compared with \EasSchTit{} averaged over three to ten assays ($p = \EasRunPTit$ over runs). The hindsight-greedy oracle, with an AUC of \AUCTitOrc{}, shows that a better placement is possible. The weak Raman signature of titre is one possible explanation. However, the analytes also differ in the shape of their profiles and in the model used, and the ranking alone cannot separate these causes. Table~\ref{tab:mechanism} asks a narrower question: whether spectral novelty carries information about the error of the model that culture time does not.

% [!ht], like the floats of Sections 5 and 6: a top float that is still pending when the
% \FloatBarrier before the next section is reached forces a page break there and leaves the
% page half empty (seen twice in the review of November 2026)
\begin{table}[!ht]
\centering
\caption{Association between the novelty signal and the error of the endpoints-only model. Novelty is the spectral distance $d_j$ of Section~\ref{sec:rules}, computed with the archive and the first draw of the run as the reference set. \textit{Runs without headroom}: runs on which assaying every draw is no better than the endpoints alone. \textit{Within a run}: mean over runs of the Spearman correlation of the absolute error with culture time, and of novelty with the absolute error after the linear trend in time of each run has been removed from both. \textit{Across runs}: Spearman correlation of the mean novelty of a run with its endpoints-only NMAE, and with its headroom, which is the endpoints-only NMAE minus the assay-everything NMAE.}
\label{tab:mechanism}
\begingroup\footnotesize\setlength{\tabcolsep}{4pt}\begin{tabular}{lrrrrr}
\toprule
 & Runs without & \multicolumn{2}{c}{Within a run} & \multicolumn{2}{c}{Across runs} \\
\cmidrule(lr){3-4}\cmidrule(lr){5-6}
Analyte & headroom & error vs.\ time & novelty vs.\ error, detrended & novelty vs.\ $\mathrm{NMAE}_0$ & novelty vs.\ headroom \\
\midrule
Glucose & 7 of 45 & +0.41 & +0.20 & +0.74 & +0.63 \\
Lactate & 11 of 45 & +0.37 & +0.25 & +0.56 & +0.46 \\
Titre & 0 of 35 & +0.73 & $-$0.04 & +0.20 & +0.44 \\
\bottomrule
\end{tabular}\endgroup
\end{table}

On glucose and lactate, novelty identifies the runs that need more assays. The correlation between the mean novelty of a run and its endpoints-only error is \MechBetweenGlu{} and \MechBetweenLac{}, and novelty also carries some information within a run beyond the time trend ($\MechDetrGlu$ and $\MechDetrLac$). On titre, the error is dominated by culture time (\MechTimeTit{}). Within a run, novelty shows little association with the error once the linear time trend is removed ($\MechDetrTit$), and across runs it shows little association with the endpoints-only error (\MechBetweenTit{}). Novelty does rank the titre runs by how much they benefit from more assays (\MechHeadTit{}), about as well as on lactate. However, every titre run has headroom, so this ranking does not identify runs whose assays a rule could skip. This suggests that, on titre, a fixed schedule that spreads its assays in time may already capture most of the information that novelty carries. These correlations do not rule out that novelty carries useful information beyond time under another model or another form of relationship.

\FloatBarrier
\section{Reconstruction results}
\label{sec:recon-results}

\subsection{Comparison of Raman reconstruction and interpolation}
\label{sec:recon-head}

A Raman model anchored to the selected assays, which uses the historical archive as well as the spectra of the run, reconstructs glucose and lactate much more accurately than linear interpolation, and titre less accurately. Table~\ref{tab:recon-auc} gives the AUC of each reconstructor under the assay patterns inherited from monitoring. Fig.~S3 shows the corresponding frontiers, and Table~S16 gives the gaps against interpolation with their intervals and $p$-values at both resampling levels.

\begin{table}[!ht]
\centering
\caption{Reconstruction AUC for each reconstructor under each inherited assay pattern; lower is better, and the best on each analyte is bold.}
\label{tab:recon-auc}
\small
\begin{tabular}{llrr}
\toprule
Analyte & Assay pattern & \textsc{interp} & \textsc{raman} \\
\midrule
Glucose & best fixed schedule & 15.56 & 9.75 \\
 & \textsc{novelty} & 14.71 & \textbf{8.70} \\
\midrule
Lactate & best fixed schedule & 12.84 & 10.08 \\
 & \textsc{novelty} & 14.57 & \textbf{10.02} \\
\midrule
Titre & best fixed schedule & \textbf{4.77} & 6.26 \\
 & \textsc{novelty} & 5.87 & 6.17 \\
\bottomrule
\end{tabular}
\end{table}

On glucose, \textsc{raman} on its best fixed schedule is cheaper than interpolation on its own best fixed schedule by \RAbsGluRamSched{} AUC, and on lactate by \RAbsLacRamSched{}. Both gaps have $p = 0.0004$ whether runs or campaigns are resampled, which is below the Bonferroni threshold over the \ReconNCells{} reconstruction cells. The glucose gap is large because the error of interpolation stays above the upper end of the window at every budget up to ten. A straight line between two assays cuts through the feeding sawtooth (Fig.~\ref{fig:recon-example}), so interpolation is charged the cost of assaying every draw across the window, which gives an AUC of \RAUCGluIntSched{}. On titre the order is reversed, and interpolation is cheaper than \textsc{raman} by \RAbsTitRamSched{} ($p = \RRunPTitRamSched$ over runs and \RCampPTitRamSched{} over campaigns). From three assays on, straight lines between the assays are closer to the smooth titre profile than the model, which carries the error of an analyte with a weak Raman signature. The \textsc{novelty} patterns help the model on glucose and hurt interpolation on lactate and titre, because a rule that selects on novelty places its assays where the spectrum changes and does not spread them evenly, as interpolation needs.

\begin{figure}[!ht]
\centering
\includegraphics[width=\textwidth]{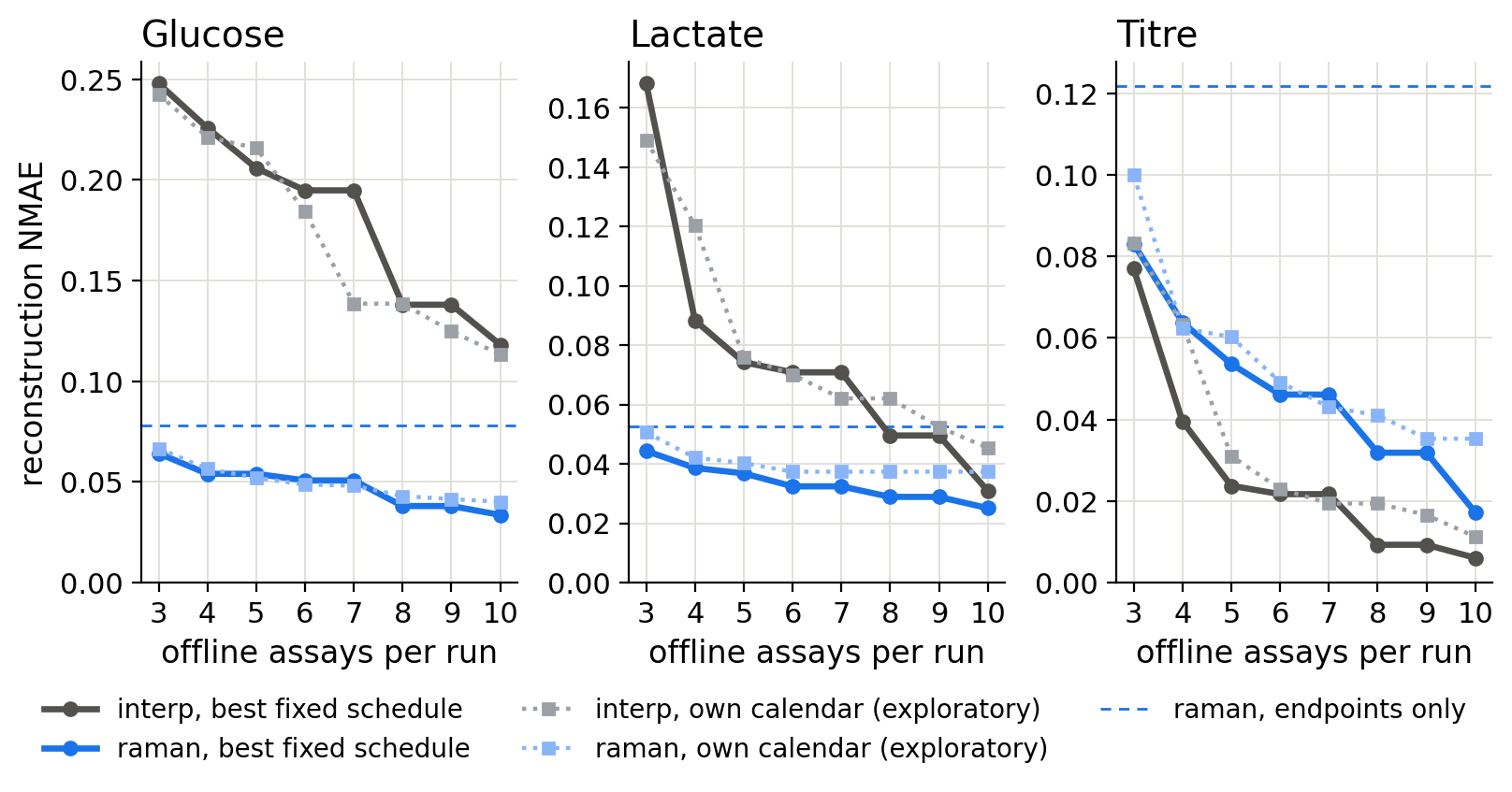}
\caption{Reconstruction error on the unassayed draws against offline assays per run: the lowest mean NMAE that each reconstructor reaches at a mean spend of at most $c$ assays per run, on its own best fixed schedule (solid) and, as an exploratory analysis, on its own searched calendar (dotted; the Raman calendar search is not archive-nested, Section~\ref{sec:recon-methods}). Grey is \textsc{interp} and blue is \textsc{raman}. The thin dashed line is the error of \textsc{raman} with the two endpoints alone. The error of \textsc{interp} from the endpoints alone lies above the plotted range, at \RecInterpEndsGlu{}, \RecInterpEndsLac{} and \RecInterpEndsTit{}. At ten assays, \FullTenGlu{}, \FullTenLac{} and \FullTenTit{} runs are assayed at every draw and are given zero error. At five assays, no run is.}
\label{fig:recon-eas}
\end{figure}

At matched spend the ordering is the same, and it is not explained by the two reconstructors selecting different schedules. At five assays, both envelopes select the same schedule, \SharedSchedGlu{} on glucose and \SharedSchedLac{} on lactate, so the assayed draws are identical. On these draws, the Raman model reduces the reconstruction error from \SharedIntGlu{} to \SharedRamGlu{} NMAE on glucose and from \SharedIntLac{} to \SharedRamLac{} on lactate, which is \SharedRedGlu\% and \SharedRedLac\% lower than interpolation (Tables~S22 and~S23). Thus, the advantage persists when the assayed draws are held fixed. As complete strategies, with each reconstructor on its own best fixed schedule, the mean error of the Raman model over three to ten assays is \SchedErrRedGlu\% and \SchedErrRedLac\% lower than that of interpolation on glucose and lactate and \SchedErrIncTit\% higher on titre (Fig.~\ref{fig:recon-eas}). With the feed-blind pairing of Section~\ref{sec:frontiers}, which makes the glucose sensor less accurate, the error of the Raman model at matched spend is still \FBlindSchedRedGlu\% and \FBlindSchedRedLac\% lower than that of interpolation on glucose and lactate (Section~S14).

\subsection{Effect of assay placement on reconstruction}
\label{sec:recon-place}

The inherited patterns were chosen for monitoring. Each reconstructor was therefore also given a searched calendar of its own. This analysis is exploratory, because the calendar search for \textsc{raman} is not archive-nested (Section~\ref{sec:recon-methods}). For each reconstructor, culture days were added greedily to minimise its reconstruction error on the training campaigns, with each selected day contributing its first draw, and the resulting calendar was evaluated on the held-out campaign. On their own calendars, the two reconstructors rank in the same order as on the schedules. The mean NMAE at matched spend over three to ten assays is \HeadErrModelGlu{} for the Raman model compared with \HeadErrInterpGlu{} for interpolation on glucose, and \HeadErrModelLac{} compared with \HeadErrInterpLac{} on lactate. On titre, interpolation remains preferable, at \HeadErrInterpTit{} compared with \HeadErrModelTit{} for the model. The two calendars differ as expected from what each reconstructor needs. The calendar chosen for interpolation spreads its days through the interior of the run as knots, whereas the calendar chosen for the model selects late days, where the spectra have drifted furthest. The day lists and the calendar comparisons are given in Section~S16. Fig.~\ref{fig:recon-eas} shows the errors at each spend from three to ten assays. On glucose and lactate, the Raman model has a lower error than interpolation at every spend, both on its best fixed schedule and on its own calendar. On titre, interpolation has the lower error at every spend, except at four assays on the searched calendars, where the two are practically equal (Table~S18).

The placements that are best for the two tasks differ. For all three analytes and both reconstructors, the reconstruction-greedy reference gives a lower reconstruction AUC than the monitoring-greedy assay order, with $p = 0.0004$ over runs in every case (Table~S21). These comparisons between hindsight references indicate that a placement chosen for monitoring is not necessarily the best one for the retrospective record.

\FloatBarrier
\section{Titre sampling for batch-record reconstruction}
\label{sec:titre-plan}

\begin{figure}[!ht]
\centering
\includegraphics[width=0.86\textwidth]{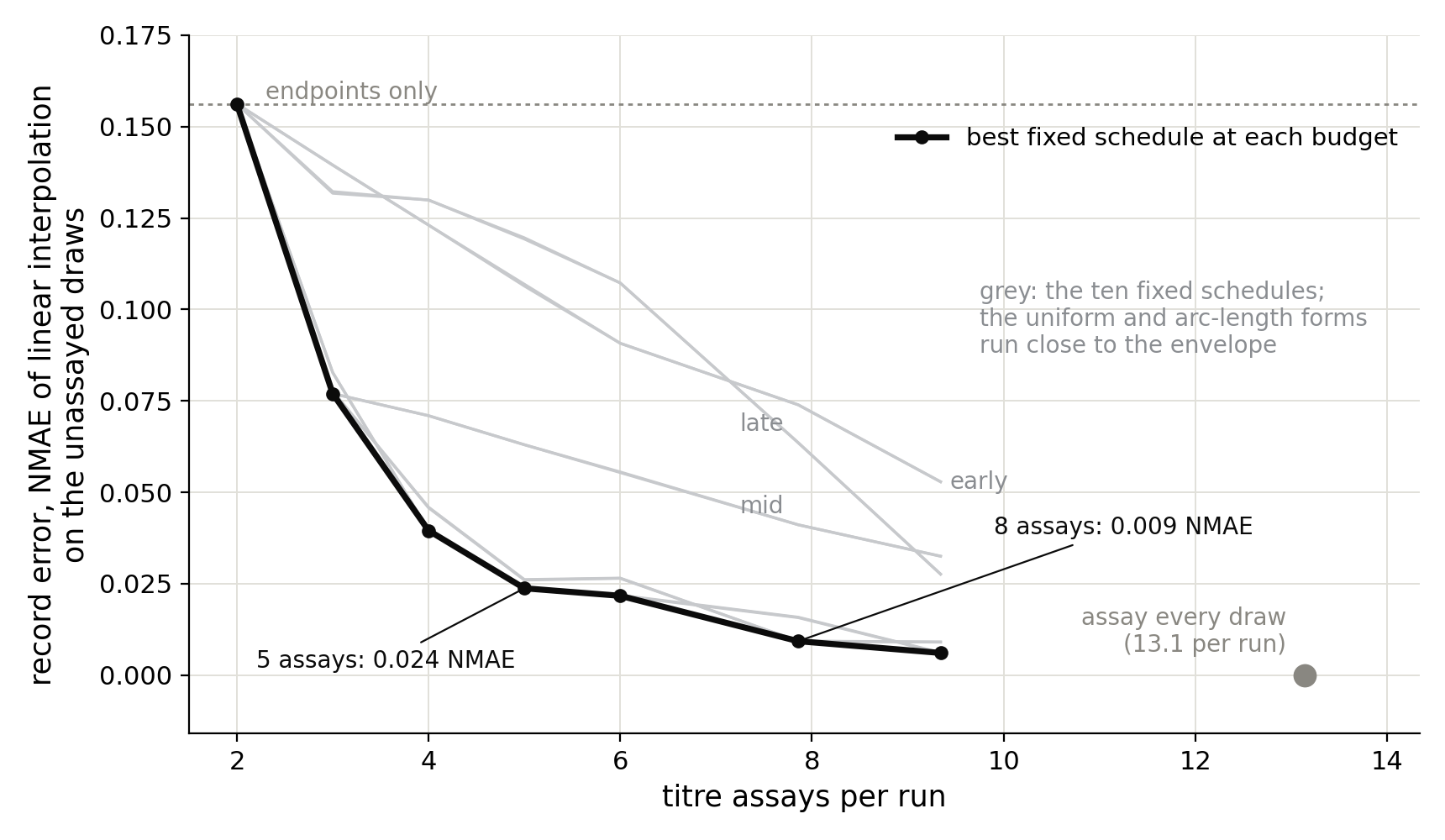}
\caption{Record error of linear interpolation on titre against titre assays per run, for the ten fixed schedules (grey) and their lower envelope (black). Assaying every draw, $13.1$ per run in these data, leaves nothing to reconstruct. The two marked points are the operating points discussed in the text. Fig.~S4 adds the searched reconstruction calendar.}
\label{fig:titre-plan}
\end{figure}

On titre, the record is best reconstructed by interpolation. The remaining question concerns the number and placement of the assays: how few titre assays are needed, and where should they be placed, to keep the error of the interpolated record within a tolerance? Fig.~\ref{fig:titre-plan} answers this question for every fixed schedule at every budget, using the results already computed, and Table~\ref{tab:titre-plan} lists the operating points around five assays. The analysis concerns the retrospective record under a fixed schedule. It does not involve the adaptive rule or the monitoring of titre during the run. The error of the interpolated record, which we call the record error, is the reconstruction NMAE of Eq.~\eqref{eq:recon-nmae}, and for the five-assay operating point it is also given relative to the harvest titre of each run.

% the plan (figure and table) and the examples are placed where they are declared when the page
% has room and at the top of the next page otherwise: as top floats alone they were still pending
% at the barrier before the Discussion, which then forced a page break and left a third of a page empty

\begin{table}[!ht]
\centering
\caption{The titre sampling plan behind Fig.~\ref{fig:titre-plan} at the operating points around five assays. For each assay count, the table gives the best fixed schedule under interpolation, the median culture days of its assays, the mean record error in NMAE and the 90th percentile of the record error over runs. Runs with fewer draws than the count are assayed at every draw and are given zero error. Table~S25 adds three and ten assays and the searched calendar.}
\label{tab:titre-plan}
\small
\begin{tabular}{rlcrr}
\toprule
Assays & Placement & Culture days & NMAE & 90th pct.\ NMAE \\
\midrule
2 & endpoints only & 0, 11 & 0.156 & 0.237 \\
4 & \textsc{arc-length-before} & 0, 3, 8, 11 & 0.040 & 0.051 \\
5 & \textsc{arc-length-after} & 0, 3, 6, 9, 11 & 0.024 & 0.039 \\
6 & \textsc{arc-length-after} & 0, 3, 4, 7, 9, 11 & 0.022 & 0.037 \\
8 & \textsc{uniform-after} & 0, 1, 3, 4, 6, 8, 10, 11 & 0.009 & 0.019 \\
\midrule
13.1 & every draw & all & 0 & 0 \\
\bottomrule
\end{tabular}
\end{table}

\begin{figure}[!ht]
\centering
\includegraphics[width=0.78\textwidth]{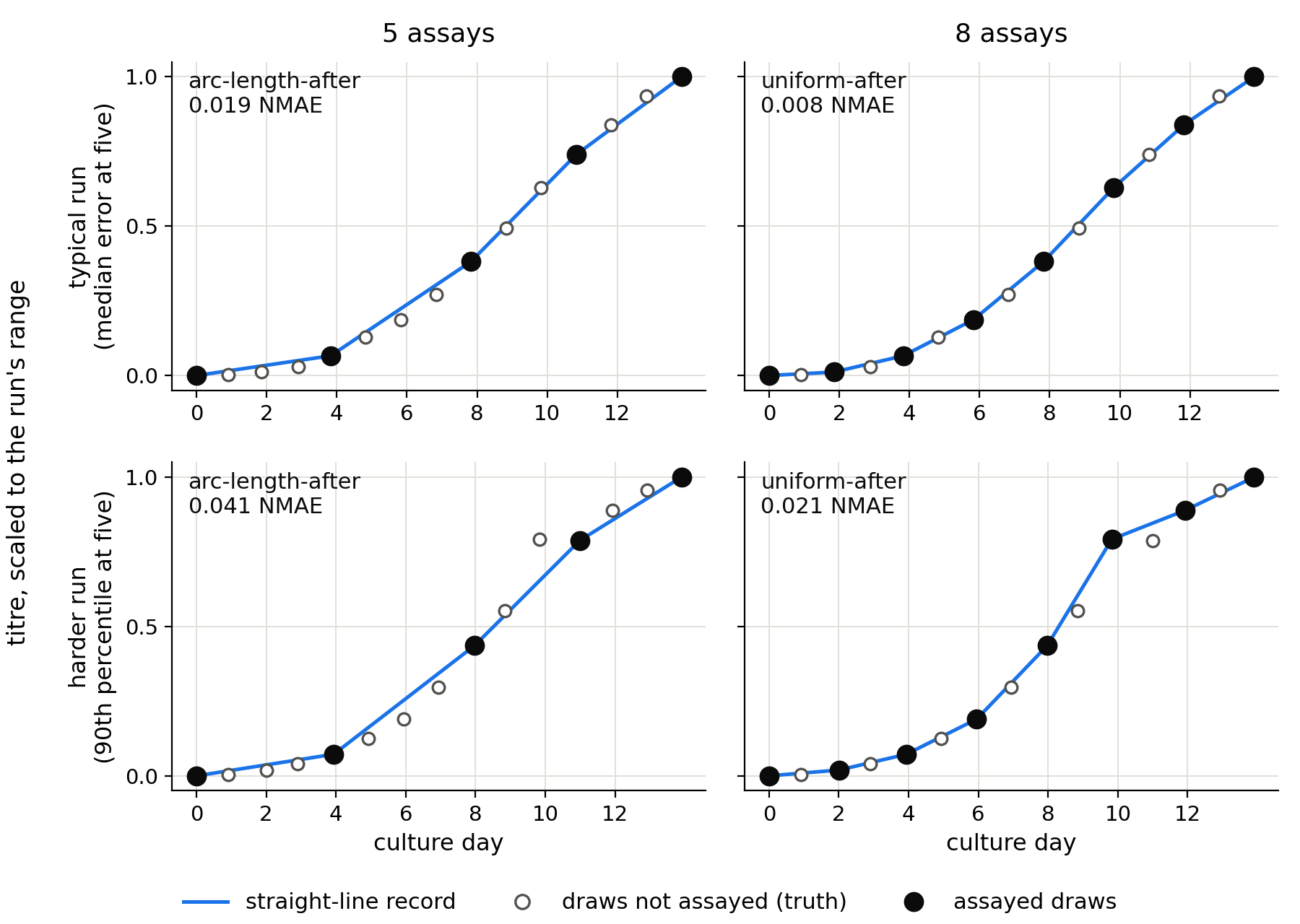}
\caption{The titre record reconstructed by linear interpolation from five and eight assays, the two operating points marked in Fig.~\ref{fig:titre-plan}. The top row shows a typical run, the one with the median record error at five assays, and the bottom row a more difficult run, the one closest to the 90th percentile of that error. At each count the assays are placed by the best fixed schedule for that count, so the eight assays are not the five plus three more. Filled points are the assayed draws, open points are the draws that were not assayed, and the line is the interpolated record. Each panel gives its schedule and its record error in NMAE. Titre is scaled to the range of each run, as in Fig.~\ref{fig:monitor-example}. Fig.~S5 adds six and ten assays.}
\label{fig:titre-examples}
\end{figure}

The curve is steep up to five assays and much flatter afterwards. With the two endpoints alone, the record error is $0.156$ NMAE. Four assays placed by \textsc{arc-length} reduce it to $0.040$, five to $0.024$ and six to $0.022$, and with five assays nine runs in ten have an error below $0.04$. Beyond this point the gain per additional assay is small, and eight evenly spaced assays give $0.009$. Fig.~\ref{fig:titre-examples} shows the record reconstructed from five and eight assays on a typical run and on a more difficult one. Five assays already recover the shape of both records. The remaining error occurs where the straight line cuts across a bend of the curve, most clearly around day 10 on the more difficult run, and eight assays follow these bends more closely.

We carried out four checks on whether five assays could be used as an operating point at a site. First, when the schedule at each assay count is selected leave-one-campaign-out instead of on all runs, the held-out error is the same to three decimals at four assays and above, and every fold selects the same schedule at five assays and above. Second, the plain \textsc{arc-length} pattern, which uses no feed information, gives \TitPlanPlainFive{} at five assays and its after-feed form gives \TitPlanFormFive{}, so the feed information makes no material difference here. Third, when the arc-length profile is rebuilt without the campaign of the scheduled run, the best schedule gives \ArcPlanLocoFive{} at five assays compared with \ArcPlanPooledFive{}, and the same error to three decimals at four and six assays. Fourth, the plan needs no spectra when it is applied, because it is a set of sampling times and the record is reconstructed by interpolation. The spectra of the historical runs were only used to place these times, and time alone places them almost as well. Five assays that are evenly spaced across the run, using neither spectra nor feed information, give $0.026$, and a calendar of culture days selected leave-one-campaign-out from the titre values alone gives $0.023$ at $5.6$ assays per run (Table~S25).

For the titre trajectories studied here, five well-placed assays provide a candidate operating point for retrospective trajectory reconstruction. At this operating point, titre is assayed at seeding and at harvest, which the protocol of the benchmark assays in any case, and at three interior draws spaced by spectral change, which fall near days $3$, $6$ and $9$ on these runs. These five assays are $62\%$ fewer than the $13.1$ assays per run that the runs received. They reduce the mean interpolation error to $0.024$ NMAE, compared with $0.156$ from the two endpoints alone. Relative to the harvest titre of each run, the error is \TitRelFiveMedian{}\% for the median run and \TitRelFiveNinety{}\% at the 90th percentile, and eight evenly spaced assays reduce it to \TitRelEightMedian{}\% and \TitRelEightNinety{}\%. Whether this accuracy is sufficient depends on the intended use, on the repeatability of the titre assay at the site, which is not known to us, and on the titre dynamics of the specific process. The analysis therefore identifies a candidate schedule for prospective evaluation and not a five-assay protocol that is sufficient for every process. The operating point does not apply to titre monitoring during the run, where the prediction error rises from $0.078$ NMAE with every draw assayed to $0.105$ with five assays (Table~S8). It also does not apply directly to processes of a different length, for which the days should be derived again or the plan expressed as positions within the run, as \textsc{arc-length} does.

\FloatBarrier

\section{Discussion}
\label{sec:discussion}

\subsection{Interpretation and implications of the findings}
\label{sec:supports}

The most operationally relevant result is the training-only selection of Section~\ref{sec:deploy}. When the novelty rule and the fixed schedule were each configured on the other campaigns only, the rule generally needed fewer glucose and lactate assays at the four tighter mean-error targets, by \LocoSavingMinTightGlu{} to \LocoSavingMaxTightLac{} assays per run, with a similar observed mean monitoring error. The retrospective frontier shows the same ordering, with average frontier assay costs that are lower by \MonAbsGluNov{} and \MonAbsLacNov{} assays per run. The intervals and $p$-values of these differences are approximate, because the average frontier assay cost is computed from a lower envelope over a data-dependent window and there are only fourteen campaigns. Together, these results support the primary hypothesis on glucose and lactate and provide consistent retrospective evidence that spectral novelty can identify the runs and sampling opportunities at which additional reference measurements are useful. They are not an independent confirmation of the rule, because its design was developed on this dataset (Section~\ref{sec:rules}). Titre, which was added afterwards as a held-out test, does not show the saving. In the sensitivity checks of Section~\ref{sec:frontiers}, the assay delay and the feed-blind pairing each weaken the statistical evidence on the frontier, whereas the held-out savings persist at the intermediate targets under both checks (Section~\ref{sec:deploy}). Overall, the saving is moderate, and it stayed positive under most of the conditions tested.

The comparison between the signals also relates to earlier work. The uncertainty-based rule, \textsc{conformal}, corresponds to uncertainty sampling in active learning \citep{lewis1994sequential,settles2009active}. It gives no saving that passes its correction on any analyte, and the conformal literature suggests a likely reason \citep{barber2023beyond}: its calibration assumes exchangeability, which a new campaign violates (Section~\ref{sec:rules}). The signal that is effective is the relevance measure that just-in-time learning already uses to select its neighbours \citep{cheng2004jitl,kadlec2011adaptation}, interpreted as a novelty score \citep{pimentel2014novelty}. The novelty rule is thus a second use of a quantity that the soft sensor already computes. \textsc{feedback} fails in the same way as uncertainty-driven learners under drift. Once its signal falls below the threshold it stops assaying, and nothing that it observes afterwards can raise the signal again \citep{bohnke2024deal}.

The hindsight-greedy oracle needs clearly fewer assays than any causal rule on all three analytes, and the rules close less than half of the gap between the best fixed schedule and the oracle. Part of the remaining gap might be recovered by a better causal signal, and part needs knowledge of the rest of the run that no causal signal can have. Improving the signal is a plausible direction, and Table~\ref{tab:mechanism} indicates where. On titre, novelty showed little association with the error after linear time detrending, so an adaptive rule would need a signal there that tracks the run-specific error beyond the time trend.

In these results, the spectra have three roles besides prediction. First, they decide which samples to assay. On glucose and lactate, the novelty rule, which uses only spectral distance, is the cheapest of the reported monitoring rules. With the Raman model as the reconstructor, its selected assays give the lowest reconstruction AUC on glucose and match that of the best fixed schedule on lactate (Table~\ref{tab:recon-auc}). Second, the spectra fill the record between assays for the two analytes whose profiles follow feeding, but not for titre. Third, the spectra can be used to place a fixed schedule, although on titre spacing by spectral change is only slightly better than spacing in time (Section~\ref{sec:titre-plan}). The batch-record findings for titre therefore hold without a Raman probe, whereas the monitoring savings require one, because the decision to assay is made from the spectrum.

More generally, the value of an assay depends on the purpose of the measurement. The assays that best support the adaptation of a soft sensor during the run are not necessarily the best knots for the record afterwards (Section~\ref{sec:recon-place}), and the contribution of the spectra between assays differs by analyte. A sampling strategy should therefore be evaluated against the uses of the measurements that it produces, during the run and after it, and not against a single accuracy criterion.

\subsection{Potential applications}
\label{sec:operational}

The unit of cost in this study is one analytical determination of one analyte on one drawn sample. A reduction in the number of assays is most directly useful where the omitted measurement would otherwise require a separate analytical operation. Glucose and lactate are often measured on a sample that is also used for other measurements. For example, an integrated offline analyser reports cell counts, osmolality, gases, electrolytes, nutrients and metabolites from one sample \citep{derfus2010autosampler}. Where a protocol draws a daily sample for such a panel, omitting a glucose or lactate determination saves little. The reduction is more valuable where offline glucose and lactate assays are run mainly as reference measurements for Raman-based monitoring and control. Raman-based feeding strategies have been used to regulate glucose and lactate concentrations \citep{craven2014glucose,berry2016glucose,matthews2016lactate,webster2021feedback}, and their models must be maintained as the process drifts \citep{tulsyan2020rtjitl}. In this case, the novelty rule would decide which reference assays to run (Sections~\ref{sec:frontiers} and~\ref{sec:deploy}). The decision for both analytes is based on the same spectrum, so the two savings overlap. When the decisions for the two analytes were combined on the same samples, the number of samples sent for assay was at most \OvlExtraMax{} per run above the larger of the two individual numbers, over all tested settings (Section~S19). The glucose and lactate reductions should therefore not be added as independent sample savings.

The novelty rule could serve as the decision step for selective assay execution in an automated sampling workflow. Its decision uses only spectra, namely those of the current draw, of the archive and of the draws already assayed, so it is available as soon as the spectrum of the draw is. It could run inside the soft sensor and determine which samples an autosampler delivers to an at-line analyser, an arrangement that is already used for automated monitoring and feed control \citep{derfus2010autosampler,zhang2015feedback}. The application closest to the evaluated decision is the automatic selection of which scheduled samples to assay, because the replay decides once the spectrum of a draw is available and before the next draw (Section~\ref{sec:setting-monitoring}). The fixed schedules, once derived for a process, can be programmed as sampling times without an online selection step. This study evaluated assay selection at the recorded draws only. Integrated autosampler operation and continuously triggered sampling remain to be validated, and the effect on closed-loop control performance was not evaluated. Declining an assay also removes an opportunity to detect model error. A deployment would therefore need safeguards such as a minimum number of assays per run, alarms for spectra outside the coverage of the archive and periodic audit sampling \citep{khuat2026lessons}.

Reference titre measurements commonly require a cell-free sample and a separate analytical workflow, often Protein A affinity chromatography \citep{dunn2020proa}, which can be automated from the bioreactor \citep{chemmalil2020titer,chemmalil2021segflow}. Where titre is measured through such a dedicated workflow, fewer determinations may avoid the associated preparation and analysis steps. Titre measured during the run is also used for retrospective analysis, such as the estimation of cell-specific productivity \citep{renard1988ivcd} and the comparison of production across the phases of a fed-batch culture \citep{templeton2013peak,wang2026hybrid}. Reconstruction could provide the input to such analyses, although the effects of reduced sampling on productivity estimates and on the identification of phase transitions were not evaluated here. Where titre is assayed mainly for retrospective characterisation, the five-assay schedule of Section~\ref{sec:titre-plan} provides a candidate operating point for process-specific evaluation. It requires no spectroscopic sensor, because the samples are taken at set times and the record is reconstructed by interpolation, so it can also be applied to processes that are monitored without Raman. As with the metabolite panel, such savings are only realised if the same operations are not required for other measurements, and one chromatographic run can also provide other product attributes \citep{dunn2020proa}.

For glucose and lactate, the reconstruction result concerns how the record is filled in and not which samples are assayed. Where spectra are recorded, the anchored Raman model has a much lower error than interpolation, which is the reconstructor available without spectra (Section~\ref{sec:recon-results}). This could make sparsely sampled records more useful for investigations, process characterisation and model development \citep{narayanan2020digital}. Reconstructed values should remain explicitly identified as estimates and distinguished from measured analytical results, and their use in subsequent model training or decision-making requires application-specific evaluation.

\subsection{Limitations}
\label{sec:limitations}

All results come from one dataset of 45 runs in fourteen campaigns, which is a small-data setting typical of upstream bioprocessing \citep{peng2026smalldata}, with one adaptation strategy (JITL with $k = 100$) and one model per analyte. The novelty rule tests a hypothesis that was fixed before the analysis, but the rule itself, the comparison rules and parts of the evaluation were settled with the data in hand (Section~\ref{sec:rules}). As a result, the primary comparison is not a test on untouched data. Its correction accounts for the multiplicity of the two stated comparisons, but not for the optimism of developing the rule on the same benchmark, which only new campaigns can remove, nor for the designs discarded during development. The resampling inference is also approximate. The monitoring claims concern two analytes with clear vibrational bands and well-fitted models, and the contrast with titre cannot separate the Raman signature from profile shape and model (Section~\ref{sec:titre}).

Several inputs depend on feed information that the dataset does not record. The feed forms of the fixed schedules locate feeds from glucose values, information that the feed log would provide in deployment, and the baseline built from the plain forms bounds this effect (Section~\ref{sec:frontiers}). The evaluation also depends on the accuracy of the pairing of spectra with samples, which recognises feeds from glucose values and not from recorded feed times (Section~\ref{sec:dataset}). With a feed-blind pairing, the glucose saving on the frontier keeps its size but loses statistical support, although the held-out savings persist (Sections~\ref{sec:frontiers} and~\ref{sec:deploy}). A pairing based on recorded feed events remains untested.

The training-only selection is archive-nested, and it uses the model configuration that was tuned without the held-out campaign. In the replays of the other campaigns, this configuration has already seen the campaign of every replayed run, so the selection is conditional on it and is not a fully independent end-to-end validation of the modelling and selection pipeline. The selection was repeated under the assay delay and under the feed-blind pairing separately (Section~\ref{sec:deploy}), but not with the two combined. The day calendars for monitoring and for the Raman reconstructor are not archive-nested (Sections~\ref{sec:recon-methods} and~S15). For this reason they are exploratory, and the monitoring and reconstruction comparisons both rest on the fixed schedules. The hindsight references are greedy and not proven to be optimal. Finally, the whole study is an offline replay of recorded runs. The draw schedule is available as planned, and there is no out-of-schedule sampling and no late or missing result other than the assay delay of Section~S14 and the missing spectra of Section~S4.

Several directions for future work follow from these limitations. Online process variables such as pH, dissolved oxygen and cell density are recorded continuously but are not used by any rule here. Fusing them with the spectra improves prediction on this benchmark \citep{peng2026learning,khuat2026lessons}, and whether they also improve the decision of which samples to assay is an open question. Reactors are run concurrently and share one laboratory, so a rule that allocates assays across runs, in the manner of batch-mode active learning \citep{settles2009active,hoi2006batch}, could use the same mechanism with more flexibility. A joint objective that values an assay both for its use during the run and for the record has not yet been formulated. Most importantly, a deployed rule needs a minimum number of assays per run and monitoring of its own decisions. It should be treated as part of the soft sensor and validated and maintained with it within Bioprocessing 4.0 workflows \citep{narayanan2020digital,gargalo2020smart}. A joint replay of glucose and lactate on shared samples, an analysis of the effect of reduced titre sampling on productivity estimates, prospective validation with workflow-specific savings and a better-calibrated uncertainty signal would each extend the present retrospective evaluation.

\FloatBarrier
\section{Conclusions}
\label{sec:conclusion}

This study examined whether Raman spectra can guide which retained cell culture samples are sent for offline assay, and whether the resulting sparse measurements can support retrospective reconstruction of analytical trajectories. In campaign-excluded retrospective replay, the spectral-novelty rule was the most effective of the five reported assay-selection rules for glucose and lactate. When operating settings were selected on other campaigns, the novelty rule generally required \LocoSavingMinTightGlu{} to \LocoSavingMaxTightLac{} fewer assays per run than a training-selected schedule at the tighter mean-error targets, with similar observed mean monitoring error, and the retrospective frontier analysis showed the same ordering. Because the rule was developed on this dataset, these results are internal retrospective evidence and require confirmation on independent campaigns.

The benefit was analyte dependent. No tested rule significantly improved titre monitoring over fixed schedules, and the glucose and lactate savings apply to mean performance and do not guarantee the accuracy of every batch. The strength of the evidence also depended on how quickly assay results return and on how spectra are paired with samples. With assay results delayed by 24~h or spectra paired without feed information, the evidence on the retrospective frontier weakened, most for lactate under the delay and for glucose without feed information. Settings selected on other campaigns still saved assays at the intermediate targets on both analytes, though less clearly at the tightest one.

For retrospective reconstruction, Raman and interpolation served different analytes. Raman-informed reconstruction substantially reduced the error for glucose and lactate, including when the assayed draws were held fixed, whereas interpolation was preferable for the smoother titre trajectories, and assay placement that supports monitoring need not be best for reconstruction. For titre, five well-placed assays reconstructed the unassayed trajectory to $0.024$ NMAE, a candidate reduced-sampling operating point for process-specific evaluation rather than a universally sufficient sampling protocol.

Overall, the results support Raman-guided selective assay execution as a promising strategy for reducing the reference-measurement burden of adaptive bioprocess monitoring, in settings where assays are taken for this purpose and not as part of a panel that is measured anyway. They also show that assay requirements depend on the analyte, the purpose of the measurement and operational constraints. Prospective evaluation with fixed decision rules, recorded feed events and realistic assay turnaround is the next step required to establish deployment performance.

\section*{Data availability}
The cell culture dataset and the analysis code are proprietary to CSL Innovation Pty Ltd and the ARC Digital Bioprocess Development Hub and cannot be shared. Every table and figure in this manuscript is generated by that code from the cached runs, and Sections~S1 to~S8 of the Supplementary Material give the definitions, configurations, seeds, partitions and procedures needed to re-implement the analysis.

\section*{CRediT authorship contribution statement}
\textbf{Johnny Peng:} Conceptualisation, Methodology, Investigation, Software, Validation, Visualisation, Writing -- original draft. \textbf{Thanh Tung Khuat:} Conceptualisation, Methodology, Investigation, Validation, Writing -- review \& editing. \textbf{Ellen Otte:} Conceptualisation, Investigation, Validation, Supervision, Writing -- review. \textbf{Katarzyna Musial:} Conceptualisation, Investigation, Validation, Supervision, Writing -- review \& editing. \textbf{Bogdan Gabrys:} Conceptualisation, Methodology, Investigation, Validation, Project administration, Funding acquisition, Writing -- review \& editing.

\section*{Declaration of competing interest}
Ellen Otte is an employee of CSL Innovation Pty Ltd. The other authors declare no competing interests, including no known competing financial interests or personal relationships that could have appeared to influence the work reported in this paper.

\section*{Acknowledgements}
This research was supported under the Australian Research Council's Industrial Transformation Research Program (ITRP) funding scheme (project number IH210100051). The ARC Digital Bioprocess Development Hub is a collaboration between The University of Melbourne, University of Technology Sydney, RMIT University, CSL Innovation Pty Ltd, Cytiva (Global Life Science Solutions Australia Pty Ltd) and Patheon Biologics Australia Pty Ltd.

% Nothing may float past this point, since a figure printed after the bibliography is
% orphaned from the text that discusses it.
\FloatBarrier

\bibliography{ref}

@article{peng2026learning,
  author  = {Peng, Johnny and Khuat, Thanh Tung and Otte, Ellen and
             Musial, Katarzyna and Gabrys, Bogdan},
  title   = {Learning from limited data and feedback for cell culture process
             monitoring: A comparative study},
  journal = {Chemical Engineering Journal},
  year    = {2026},
  volume  = {535},
  pages   = {175264},
  doi     = {10.1016/j.cej.2026.175264}
}

@article{peng2026smalldata,
  author  = {Peng, Johnny and Khuat, Thanh Tung and Musial, Katarzyna and
             Gabrys, Bogdan},
  title   = {Machine learning methods for small data and upstream bioprocessing
             applications: A comprehensive review},
  journal = {Biotechnology Advances},
  year    = {2026},
  volume  = {87},
  pages   = {108749},
  doi     = {10.1016/j.biotechadv.2025.108749}
}

@article{peng2025jitl,
  author  = {Peng, Johnny and Khuat, Thanh Tung and Otte, Ellen and
             Bassett, Robert and Grevis-James, Alistair and Musial, Katarzyna and
             Gabrys, Bogdan},
  title   = {Adaptive Ensemble-Based Hyperparameter-Free Just-In-Time Learning for
             Robust Cell Culture Process Monitoring},
  journal = {Procedia Computer Science},
  year    = {2025},
  volume  = {264},
  pages   = {157--166},
  doi     = {10.1016/j.procs.2025.07.127}
}

@article{khuat2026lessons,
  author  = {Khuat, Thanh Tung and Peng, Johnny and Bassett, Robert and
             Otte, Ellen and Gabrys, Bogdan},
  title   = {Lessons learned from deploying adaptive machine learning agents with
             limited data for real-time cell culture process monitoring},
  journal = {Computers \& Chemical Engineering},
  year    = {2026},
  volume  = {213},
  pages   = {109760},
  doi     = {10.1016/j.compchemeng.2026.109760}
}

@article{savitzky1964smoothing,
  author  = {Savitzky, Abraham and Golay, Marcel J. E.},
  title   = {Smoothing and Differentiation of Data by Simplified Least Squares Procedures},
  journal = {Analytical Chemistry},
  year    = {1964},
  volume  = {36},
  number  = {8},
  pages   = {1627--1639},
  doi     = {10.1021/ac60214a047}
}

@article{abuabsi2011realtime,
  author  = {Abu-Absi, Nicholas R. and Kenty, Brian M. and Cuellar, Maryann Ehly and
             Borys, Michael C. and Sakhamuri, Sivakesava and Strachan, David J. and
             Hausladen, Michael C. and Li, Zheng Jian},
  title   = {Real time monitoring of multiple parameters in mammalian cell culture
             bioreactors using an in-line {R}aman spectroscopy probe},
  journal = {Biotechnology and Bioengineering},
  year    = {2011},
  volume  = {108},
  number  = {5},
  pages   = {1215--1221},
  doi     = {10.1002/bit.23023}
}

@article{esmondewhite2017raman,
  author  = {Esmonde-White, Karen A. and Cuellar, Maryann and Uerpmann, Carsten and
             Lenain, Bruno and Lewis, Ian R.},
  title   = {{R}aman spectroscopy as a process analytical technology for pharmaceutical
             manufacturing and bioprocessing},
  journal = {Analytical and Bioanalytical Chemistry},
  year    = {2017},
  volume  = {409},
  number  = {3},
  pages   = {637--649},
  doi     = {10.1007/s00216-016-9824-1}
}

@article{kadlec2009datadriven,
  author  = {Kadlec, Petr and Gabrys, Bogdan and Strandt, Sibylle},
  title   = {Data-driven Soft Sensors in the process industry},
  journal = {Computers \& Chemical Engineering},
  year    = {2009},
  volume  = {33},
  number  = {4},
  pages   = {795--814},
  doi     = {10.1016/j.compchemeng.2008.12.012}
}

@article{wold2001pls,
  author  = {Wold, Svante and Sj{\"o}str{\"o}m, Michael and Eriksson, Lennart},
  title   = {{PLS}-regression: a basic tool of chemometrics},
  journal = {Chemometrics and Intelligent Laboratory Systems},
  year    = {2001},
  volume  = {58},
  number  = {2},
  pages   = {109--130},
  doi     = {10.1016/S0169-7439(01)00155-1}
}

@article{lei2018distributionfree,
  author  = {Lei, Jing and G'Sell, Max and Rinaldo, Alessandro and
             Tibshirani, Ryan J. and Wasserman, Larry},
  title   = {Distribution-Free Predictive Inference for Regression},
  journal = {Journal of the American Statistical Association},
  year    = {2018},
  volume  = {113},
  number  = {523},
  pages   = {1094--1111},
  doi     = {10.1080/01621459.2017.1307116}
}

@techreport{settles2009active,
  author      = {Settles, Burr},
  title       = {Active Learning Literature Survey},
  institution = {University of Wisconsin--Madison},
  year        = {2009},
  type        = {Computer Sciences Technical Report},
  number      = {1648}
}

@article{vlachos2008stopping,
  author  = {Vlachos, Andreas},
  title   = {A stopping criterion for active learning},
  journal = {Computer Speech \& Language},
  year    = {2008},
  volume  = {22},
  number  = {3},
  pages   = {295--312},
  doi     = {10.1016/j.csl.2007.12.001}
}

@article{efron1979bootstrap,
  author  = {Efron, Bradley},
  title   = {Bootstrap Methods: Another Look at the Jackknife},
  journal = {The Annals of Statistics},
  year    = {1979},
  volume  = {7},
  number  = {1},
  pages   = {1--26},
  doi     = {10.1214/aos/1176344552}
}

@article{north2002note,
  author  = {North, B. V. and Curtis, D. and Sham, P. C.},
  title   = {A Note on the Calculation of Empirical {P} Values from {Monte Carlo} Procedures},
  journal = {The American Journal of Human Genetics},
  year    = {2002},
  volume  = {71},
  number  = {2},
  pages   = {439--441},
  doi     = {10.1086/341527}
}

@article{benjamini1995controlling,
  author  = {Benjamini, Yoav and Hochberg, Yosef},
  title   = {Controlling the False Discovery Rate: A Practical and Powerful Approach
             to Multiple Testing},
  journal = {Journal of the Royal Statistical Society: Series B (Methodological)},
  year    = {1995},
  volume  = {57},
  number  = {1},
  pages   = {289--300},
  doi     = {10.1111/j.2517-6161.1995.tb02031.x}
}

@Article{khba24,
author    = {Khuat, Thanh Tung and Bassett, Robert and Otte, Ellen and Grevis-James, Alistair and Gabrys, Bogdan},
journal   = {Computers \& Chemical Engineering},
title     = {Applications of machine learning in antibody discovery, process development, manufacturing and formulation: Current trends, challenges, and opportunities},
year      = {2024},
issn      = {0098-1354},
month     = mar,
pages     = {108585},
volume    = {182},
doi       = {10.1016/j.compchemeng.2024.108585},
publisher = {Elsevier BV},
}

@article{kadlec2011adaptation,
  author  = {Kadlec, Petr and Grbi{\'c}, Ratko and Gabrys, Bogdan},
  title   = {Review of adaptation mechanisms for data-driven soft sensors},
  journal = {Computers \& Chemical Engineering},
  year    = {2011},
  volume  = {35},
  number  = {1},
  pages   = {1--24},
  doi     = {10.1016/j.compchemeng.2010.07.034}
}

@article{cheng2004jitl,
  author  = {Cheng, Cheng and Chiu, Min-Sen},
  title   = {A new data-based methodology for nonlinear process modeling},
  journal = {Chemical Engineering Science},
  year    = {2004},
  volume  = {59},
  number  = {13},
  pages   = {2801--2810},
  doi     = {10.1016/j.ces.2004.04.020}
}

@article{fujiwara2009jitl,
  author  = {Fujiwara, Koichi and Kano, Manabu and Hasebe, Shinji and Takinami, Akitoshi},
  title   = {Soft-sensor development using correlation-based just-in-time modeling},
  journal = {AIChE Journal},
  year    = {2009},
  volume  = {55},
  number  = {7},
  pages   = {1754--1765},
  doi     = {10.1002/aic.11791}
}

@article{pimentel2014novelty,
  author  = {Pimentel, Marco A. F. and Clifton, David A. and Clifton, Lei and Tarassenko, Lionel},
  title   = {A review of novelty detection},
  journal = {Signal Processing},
  year    = {2014},
  volume  = {99},
  pages   = {215--249},
  doi     = {10.1016/j.sigpro.2013.12.026}
}

@article{roberts2017crossvalidation,
  author  = {Roberts, David R. and Bahn, Volker and Ciuti, Simone and Boyce, Mark S. and
             Elith, Jane and Guillera-Arroita, Gurutzeta and Hauenstein, Severin and
             Lahoz-Monfort, Jos{\'e} J. and Schr{\"o}der, Boris and Thuiller, Wilfried and
             Warton, David I. and Wintle, Brendan A. and Hartig, Florian and Dormann, Carsten F.},
  title   = {Cross-validation strategies for data with temporal, spatial, hierarchical, or
             phylogenetic structure},
  journal = {Ecography},
  year    = {2017},
  volume  = {40},
  number  = {8},
  pages   = {913--929},
  doi     = {10.1111/ecog.02881}
}

@article{whelan2012insitu,
  author  = {Whelan, Jessica and Craven, Stephen and Glennon, Brian},
  title   = {In situ {R}aman spectroscopy for simultaneous monitoring of multiple process
             parameters in mammalian cell culture bioreactors},
  journal = {Biotechnology Progress},
  year    = {2012},
  volume  = {28},
  number  = {5},
  pages   = {1355--1362},
  doi     = {10.1002/btpr.1590}
}

@article{berry2015crossscale,
  author  = {Berry, Brandon and Moretto, Justin and Matthews, Thomas and Smelko, John and
             Wiltberger, Kelly},
  title   = {Cross-scale predictive modeling of {CHO} cell culture growth and metabolites
             using {R}aman spectroscopy and multivariate analysis},
  journal = {Biotechnology Progress},
  year    = {2015},
  volume  = {31},
  number  = {2},
  pages   = {566--577},
  doi     = {10.1002/btpr.2035}
}

@article{craven2014glucose,
  author  = {Craven, Stephen and Whelan, Jessica and Glennon, Brian},
  title   = {Glucose concentration control of a fed-batch mammalian cell bioprocess using
             a nonlinear model predictive controller},
  journal = {Journal of Process Control},
  year    = {2014},
  volume  = {24},
  number  = {4},
  pages   = {344--357},
  doi     = {10.1016/j.jprocont.2014.02.007}
}

@article{rowlandjones2017spectroscopy,
  author  = {Rowland-Jones, Ruth C. and van den Berg, Frans and Racher, Andrew J. and
             Martin, Elaine B. and Jaques, Colin},
  title   = {Comparison of spectroscopy technologies for improved monitoring of cell
             culture processes in miniature bioreactors},
  journal = {Biotechnology Progress},
  year    = {2017},
  volume  = {33},
  number  = {2},
  pages   = {337--346},
  doi     = {10.1002/btpr.2459}
}

@article{umprecht2026titer,
  author  = {Umprecht, Alexander and Uth, Christina and Kim, Su Jin and Spadiut, Oliver and
             Yang, Ou},
  title   = {Rapid development of a transferable {R}aman model using high-throughput cell
             culture for monitoring monoclonal antibody titer},
  journal = {Biotechnology Progress},
  year    = {2026},
  volume  = {42},
  number  = {3},
  doi     = {10.1002/btpr.88506}
}

@article{rubini2025raman,
  author  = {Rubini, Meiline and Boyer, Alexandre and Poulain, Jordan and Berger, Alexandre and
             Saillard, Thomas and Louet, Julien and Souc{\'e}, Martin and Roussel, Sylvie and
             Arnould, Sigrid and Verg{\`e}s, Frank and Chauchard-Rios, Fabien and Chourpa, Igor},
  title   = {Monitoring of nutrients, metabolites, {IgG} titer, and cell densities in 10 {L}
             bioreactors using {R}aman spectroscopy and {PLS} regression models},
  journal = {Pharmaceutics},
  year    = {2025},
  volume  = {17},
  number  = {4},
  pages   = {473},
  doi     = {10.3390/pharmaceutics17040473}
}

@article{wang2026hybrid,
  author  = {Wang, Keqi and Harcum, Sarah W. and Xie, Wei},
  title   = {Multi-scale hybrid modeling to predict cell culture process with metabolic
             phase transitions},
  journal = {Biotechnology and Bioengineering},
  year    = {2026},
  volume  = {123},
  number  = {7},
  pages   = {1745--1770},
  doi     = {10.1002/bit.70205}
}

@article{barberi2024feeding,
  author  = {Barberi, Gianmarco and Giacopuzzi, Christian and Facco, Pierantonio},
  title   = {Bioprocess feeding optimization through in silico dynamic experiments and
             hybrid digital models: a proof of concept},
  journal = {Frontiers in Chemical Engineering},
  year    = {2024},
  volume  = {6},
  pages   = {1456402},
  doi     = {10.3389/fceng.2024.1456402}
}

@article{narayanan2020digital,
  author  = {Narayanan, Harini and Luna, Martin F. and von Stosch, Moritz and
             Cruz Bournazou, Mariano Nicolas and Polotti, Gianmarco and Morbidelli, Massimo and
             Butt{\'e}, Alessandro and Sokolov, Michael},
  title   = {Bioprocessing in the digital age: The role of process models},
  journal = {Biotechnology Journal},
  year    = {2020},
  volume  = {15},
  number  = {1},
  pages   = {1900172},
  doi     = {10.1002/biot.201900172}
}

@article{gargalo2020smart,
  author  = {Gargalo, Carina L. and Udugama, Isuru and Pontius, Katrin and Lopez, Pau C. and
             Nielsen, Rasmus F. and Hasanzadeh, Aliyeh and Mansouri, Seyed Soheil and
             Bayer, Christoph and Junicke, Helena and Gernaey, Krist V.},
  title   = {Towards smart biomanufacturing: a perspective on recent developments in
             industrial measurement and monitoring technologies for bio-based production
             processes},
  journal = {Journal of Industrial Microbiology and Biotechnology},
  year    = {2020},
  volume  = {47},
  number  = {11},
  pages   = {947--964},
  doi     = {10.1007/s10295-020-02308-1}
}

@article{read2010pat,
  author  = {Read, E. K. and Park, J. T. and Shah, R. B. and Riley, B. S. and
             Brorson, K. A. and Rathore, A. S.},
  title   = {Process analytical technology ({PAT}) for biopharmaceutical products:
             Part {I}. concepts and applications},
  journal = {Biotechnology and Bioengineering},
  year    = {2010},
  volume  = {105},
  number  = {2},
  pages   = {276--284},
  doi     = {10.1002/bit.22528}
}

@article{ge2014active,
  author  = {Ge, Zhiqiang},
  title   = {Active learning strategy for smart soft sensor development under a small
             number of labeled data samples},
  journal = {Journal of Process Control},
  year    = {2014},
  volume  = {24},
  number  = {9},
  pages   = {1454--1461},
  doi     = {10.1016/j.jprocont.2014.06.015}
}

@inproceedings{lewis1994sequential,
  author    = {Lewis, David D. and Gale, William A.},
  title     = {A sequential algorithm for training text classifiers},
  booktitle = {SIGIR '94: Proceedings of the 17th Annual International ACM SIGIR Conference
               on Research and Development in Information Retrieval},
  year      = {1994},
  pages     = {3--12},
  publisher = {Springer},
  doi       = {10.1007/978-1-4471-2099-5_1}
}

@article{zhu2010stopping,
  author  = {Zhu, Jingbo and Wang, Huizhen and Hovy, Eduard and Ma, Matthew},
  title   = {Confidence-based stopping criteria for active learning for data annotation},
  journal = {ACM Transactions on Speech and Language Processing},
  year    = {2010},
  volume  = {6},
  number  = {3},
  pages   = {1--24},
  doi     = {10.1145/1753783.1753784}
}

@inproceedings{hoi2006batch,
  author    = {Hoi, Steven C. H. and Jin, Rong and Zhu, Jianke and Lyu, Michael R.},
  title     = {Batch mode active learning and its application to medical image classification},
  booktitle = {Proceedings of the 23rd International Conference on Machine Learning (ICML '06)},
  year      = {2006},
  pages     = {417--424},
  publisher = {ACM},
  doi       = {10.1145/1143844.1143897}
}

@book{vovk2022algorithmic,
  author    = {Vovk, Vladimir and Gammerman, Alexander and Shafer, Glenn},
  title     = {Algorithmic Learning in a Random World},
  edition   = {2},
  publisher = {Springer},
  year      = {2022},
  doi       = {10.1007/978-3-031-06649-8}
}

@article{angelopoulos2023conformal,
  author  = {Angelopoulos, Anastasios N. and Bates, Stephen},
  title   = {Conformal prediction: A gentle introduction},
  journal = {Foundations and Trends in Machine Learning},
  year    = {2023},
  volume  = {16},
  number  = {4},
  pages   = {494--591},
  doi     = {10.1561/2200000101}
}

@article{barber2023beyond,
  author  = {Barber, Rina Foygel and Cand{\`e}s, Emmanuel J. and Ramdas, Aaditya and
             Tibshirani, Ryan J.},
  title   = {Conformal prediction beyond exchangeability},
  journal = {The Annals of Statistics},
  year    = {2023},
  volume  = {51},
  number  = {2},
  pages   = {816--845},
  doi     = {10.1214/23-AOS2276}
}

@article{dunn1961multiple,
  author  = {Dunn, Olive Jean},
  title   = {Multiple comparisons among means},
  journal = {Journal of the American Statistical Association},
  year    = {1961},
  volume  = {56},
  number  = {293},
  pages   = {52--64},
  doi     = {10.1080/01621459.1961.10482090}
}

@book{rasmussen2006gp,
  author    = {Rasmussen, Carl Edward and Williams, Christopher K. I.},
  title     = {Gaussian Processes for Machine Learning},
  publisher = {The MIT Press},
  year      = {2006},
  doi       = {10.7551/mitpress/3206.001.0001}
}

@article{smola2004tutorial,
  author  = {Smola, Alex J. and Sch{\"o}lkopf, Bernhard},
  title   = {A tutorial on support vector regression},
  journal = {Statistics and Computing},
  year    = {2004},
  volume  = {14},
  number  = {3},
  pages   = {199--222},
  doi     = {10.1023/B:STCO.0000035301.49549.88}
}

@article{jolliffe2016pca,
  author  = {Jolliffe, Ian T. and Cadima, Jorge},
  title   = {Principal component analysis: a review and recent developments},
  journal = {Philosophical Transactions of the Royal Society A: Mathematical, Physical and
             Engineering Sciences},
  year    = {2016},
  volume  = {374},
  number  = {2065},
  pages   = {20150202},
  doi     = {10.1098/rsta.2015.0202}
}

@article{berry2016glucose,
  author  = {Berry, Brandon N. and Dobrowsky, Terrence M. and Timson, Rebecca C. and
             Kshirsagar, Rashmi and Ryll, Thomas and Wiltberger, Kelly},
  title   = {Quick generation of {R}aman spectroscopy based in-process glucose control to
             influence biopharmaceutical protein product quality during mammalian cell culture},
  journal = {Biotechnology Progress},
  year    = {2016},
  volume  = {32},
  number  = {1},
  pages   = {224--234},
  doi     = {10.1002/btpr.2205}
}

@article{matthews2016lactate,
  author  = {Matthews, Thomas E. and Berry, Brandon N. and Smelko, John and Moretto, Justin and
             Moore, Brandon and Wiltberger, Kelly},
  title   = {Closed loop control of lactate concentration in mammalian cell culture by {R}aman
             spectroscopy leads to improved cell density, viability, and biopharmaceutical
             protein production},
  journal = {Biotechnology and Bioengineering},
  year    = {2016},
  volume  = {113},
  number  = {11},
  pages   = {2416--2424},
  doi     = {10.1002/bit.26018}
}

@article{webster2021feedback,
  author  = {Webster, Thaddaeus A. and Hadley, Brian C. and Dickson, Marissa and Busa, John K.
             and Jaques, Colin and Mason, Carrie},
  title   = {Feedback control of two supplemental feeds during fed-batch culture on a platform
             process using inline {R}aman models for glucose and phenylalanine concentration},
  journal = {Bioprocess and Biosystems Engineering},
  year    = {2021},
  volume  = {44},
  number  = {1},
  pages   = {127--140},
  doi     = {10.1007/s00449-020-02429-y}
}

@article{esmondewhite2022role,
  author  = {Esmonde-White, Karen A. and Cuellar, Maryann and Lewis, Ian R.},
  title   = {The role of {R}aman spectroscopy in biopharmaceuticals from development to
             manufacturing},
  journal = {Analytical and Bioanalytical Chemistry},
  year    = {2022},
  volume  = {414},
  number  = {2},
  pages   = {969--991},
  doi     = {10.1007/s00216-021-03727-4}
}

@article{tulsyan2020rtjitl,
  author  = {Tulsyan, Aditya and Wang, Tony and Schorner, Gregg and Khodabandehlou, Hamid and
             Coufal, Myra and Undey, Cenk},
  title   = {Automatic real-time calibration, assessment, and maintenance of generic {R}aman
             models for online monitoring of cell culture processes},
  journal = {Biotechnology and Bioengineering},
  year    = {2020},
  volume  = {117},
  number  = {2},
  pages   = {406--416},
  doi     = {10.1002/bit.27205}
}

@article{derfus2010autosampler,
  author  = {Derfus, Gayle E. and Abramzon, Daniel and Tung, Meg and Chang, David and
             Kiss, Robert and Amanullah, Ashraf},
  title   = {Cell culture monitoring via an auto-sampler and an integrated multi-functional
             off-line analyzer},
  journal = {Biotechnology Progress},
  year    = {2010},
  volume  = {26},
  number  = {1},
  pages   = {284--292},
  doi     = {10.1002/btpr.303}
}

@article{zhang2015feedback,
  author  = {Zhang, An and Tsang, Valerie Liu and Moore, Brandon and Shen, Vivian and
             Huang, Yao-Ming and Kshirsagar, Rashmi and Ryll, Thomas},
  title   = {Advanced process monitoring and feedback control to enhance cell culture process
             production and robustness},
  journal = {Biotechnology and Bioengineering},
  year    = {2015},
  volume  = {112},
  number  = {12},
  pages   = {2495--2504},
  doi     = {10.1002/bit.25684}
}

@article{dunn2020proa,
  author  = {Dunn, Zachary D. and Desai, Jayesh and Leme, Gabriel M. and Stoll, Dwight R. and
             Richardson, Douglas D.},
  title   = {Rapid two-dimensional {P}rotein-{A} size exclusion chromatography of monoclonal
             antibodies for titer and aggregation measurements from harvested cell culture
             fluid samples},
  journal = {mAbs},
  year    = {2020},
  volume  = {12},
  number  = {1},
  pages   = {1702263},
  doi     = {10.1080/19420862.2019.1702263}
}

@article{chemmalil2020titer,
  author  = {Chemmalil, Letha and Prabhakar, Tanushree and Kuang, June and West, Jay and
             Tan, Zhijun and Ehamparanathan, Vivekh and Song, Yuanli and Xu, Jianlin and
             Ding, Julia and Li, Zhengjian},
  title   = {Online/at-line measurement, analysis and control of product titer and critical
             product quality attributes ({CQAs}) during process development},
  journal = {Biotechnology and Bioengineering},
  year    = {2020},
  volume  = {117},
  number  = {12},
  pages   = {3757--3765},
  doi     = {10.1002/bit.27531}
}

@article{chemmalil2021segflow,
  author  = {Chemmalil, Letha and Wasalathanthri, Dhanuka P. and Zhang, Xin and Kuang, June and
             Shao, Chun and Barbour, Robin and Bhavsar, Sohil and Prabhakar, Tanushree and
             Knihtila, Ryan and West, Jay and Puri, Neha and McHugh, Kyle and
             Rehmann, Matthew S. and He, Qin and Xu, Jianlin and Borys, Michael C. and
             Ding, Julia and Li, Zhengjian},
  title   = {Online monitoring and control of upstream cell culture process using {1D} and
             {2D-LC} with {SegFlow} interface},
  journal = {Biotechnology and Bioengineering},
  year    = {2021},
  volume  = {118},
  number  = {9},
  pages   = {3593--3603},
  doi     = {10.1002/bit.27873}
}

@article{renard1988ivcd,
  author  = {Renard, J. M. and Spagnoli, R. and Mazier, C. and Salles, M. F. and Mandine, E.},
  title   = {Evidence that monoclonal antibody production kinetics is related to the integral
             of the viable cells curve in batch systems},
  journal = {Biotechnology Letters},
  year    = {1988},
  volume  = {10},
  number  = {2},
  pages   = {91--96},
  doi     = {10.1007/BF01024632}
}

@article{templeton2013peak,
  author  = {Templeton, Neil and Dean, Jason and Reddy, Pranhitha and Young, Jamey D.},
  title   = {Peak antibody production is associated with increased oxidative metabolism in an
             industrially relevant fed-batch {CHO} cell culture},
  journal = {Biotechnology and Bioengineering},
  year    = {2013},
  volume  = {110},
  number  = {7},
  pages   = {2013--2024},
  doi     = {10.1002/bit.24858}
}

@article{wilms2026raman,
  author  = {Wilms, Terrance and Schwenke, Fabian and King, Rudibert and Knorn, Steffi},
  title   = {Raman-guided sample subset selection for cost-efficient offline calibration in
             bioprocesses},
  journal = {Bioprocess and Biosystems Engineering},
  year    = {2026},
  volume  = {49},
  number  = {10},
  pages   = {2651--2671},
  doi     = {10.1007/s00449-026-03402-x}
}

@article{cernuda2014incremental,
  author  = {Cernuda, Carlos and Lughofer, Edwin and Mayr, Georg and R{\"o}der, Thomas and
             Hintenaus, Peter and M{\"a}rzinger, Wolfgang and Kasberger, J{\"u}rgen},
  title   = {Incremental and decremental active learning for optimized self-adaptive
             calibration in viscose production},
  journal = {Chemometrics and Intelligent Laboratory Systems},
  year    = {2014},
  volume  = {138},
  pages   = {14--29},
  doi     = {10.1016/j.chemolab.2014.07.008}
}

@article{cacciarelli2022stream,
  author  = {Cacciarelli, Davide and Kulahci, Murat and Tyssedal, John S{\o}lve},
  title   = {Stream-based active learning with linear models},
  journal = {Knowledge-Based Systems},
  year    = {2022},
  volume  = {254},
  pages   = {109664},
  doi     = {10.1016/j.knosys.2022.109664}
}

@article{cacciarelli2024survey,
  author  = {Cacciarelli, Davide and Kulahci, Murat},
  title   = {Active learning for data streams: a survey},
  journal = {Machine Learning},
  year    = {2024},
  volume  = {113},
  number  = {1},
  pages   = {185--239},
  doi     = {10.1007/s10994-023-06454-2}
}

@article{wise2015roadmap,
  author  = {Wise, Barry M. and Roginski, Robert T.},
  title   = {A calibration model maintenance roadmap},
  journal = {IFAC-PapersOnLine},
  year    = {2015},
  volume  = {48},
  number  = {8},
  pages   = {260--265},
  doi     = {10.1016/j.ifacol.2015.08.191}
}

@article{kennard1969cadex,
  author  = {Kennard, R. W. and Stone, L. A.},
  title   = {Computer aided design of experiments},
  journal = {Technometrics},
  year    = {1969},
  volume  = {11},
  number  = {1},
  pages   = {137--148},
  doi     = {10.1080/00401706.1969.10490666}
}

@article{shenk1991population,
  author  = {Shenk, J. S. and Westerhaus, M. O.},
  title   = {Population definition, sample selection, and calibration procedures for near
             infrared reflectance spectroscopy},
  journal = {Crop Science},
  year    = {1991},
  volume  = {31},
  number  = {2},
  pages   = {469--474},
  doi     = {10.2135/cropsci1991.0011183x003100020049x}
}

@article{wu2019greedy,
  author  = {Wu, Dongrui and Lin, Chin-Teng and Huang, Jian},
  title   = {Active learning for regression using greedy sampling},
  journal = {Information Sciences},
  year    = {2019},
  volume  = {474},
  pages   = {90--105},
  doi     = {10.1016/j.ins.2018.09.060}
}

@article{kurlej2012drift,
  author  = {Kurlej, B. and Wo{\'z}niak, M.},
  title   = {Active learning approach to concept drift problem},
  journal = {Logic Journal of the IGPL},
  year    = {2012},
  volume  = {20},
  number  = {3},
  pages   = {550--559},
  doi     = {10.1093/jigpal/jzr011}
}

@inproceedings{bohnke2024deal,
  author    = {B{\"o}hnke, B{\'e}la H. and Fouch{\'e}, Edouard and B{\"o}hm, Klemens},
  title     = {{DEAL}: Data-efficient active learning for regression under drift},
  booktitle = {Advances in Knowledge Discovery and Data Mining, PAKDD 2024, Lecture Notes in
               Computer Science, vol. 14650},
  year      = {2024},
  pages     = {188--200},
  publisher = {Springer},
  doi       = {10.1007/978-981-97-2266-2_15}
}

@article{sahigara2013knn,
  author  = {Sahigara, Faizan and Ballabio, Davide and Todeschini, Roberto and Consonni, Viviana},
  title   = {Defining a novel k-nearest neighbours approach to assess the applicability domain
             of a {QSAR} model for reliable predictions},
  journal = {Journal of Cheminformatics},
  year    = {2013},
  volume  = {5},
  pages   = {27},
  doi     = {10.1186/1758-2946-5-27}
}

@article{kaneko2011applicability,
  author  = {Kaneko, Hiromasa and Arakawa, Masamoto and Funatsu, Kimito},
  title   = {Applicability domains and accuracy of prediction of soft sensor models},
  journal = {AIChE Journal},
  year    = {2011},
  volume  = {57},
  number  = {6},
  pages   = {1506--1513},
  doi     = {10.1002/aic.12351}
}

\end{document}

\maketitle

This document contains the implementation details, the complete comparisons and the secondary analyses of the study. Sections~\ref{sec:design} to~\ref{sec:recon-patterns} are supplementary methods. They cover the experiment design, the exact definitions of the rules and the schedules, the pairing of spectra with draws, the model configurations, the seeds and procedures, and the reconstruction assay patterns. Sections~\ref{sec:gaps-all} to~\ref{sec:shared-samples} are supplementary results and follow the order of the main text. Section, figure, table and equation numbers without an S prefix refer to the main text. Every table and figure is generated by the same analysis code and from the same result files as the main text.

\tableofcontents

\section{Experiment design}
\label{sec:design}

\begin{figure}[p]
\centering
\resizebox{0.86\textwidth}{!}{\input{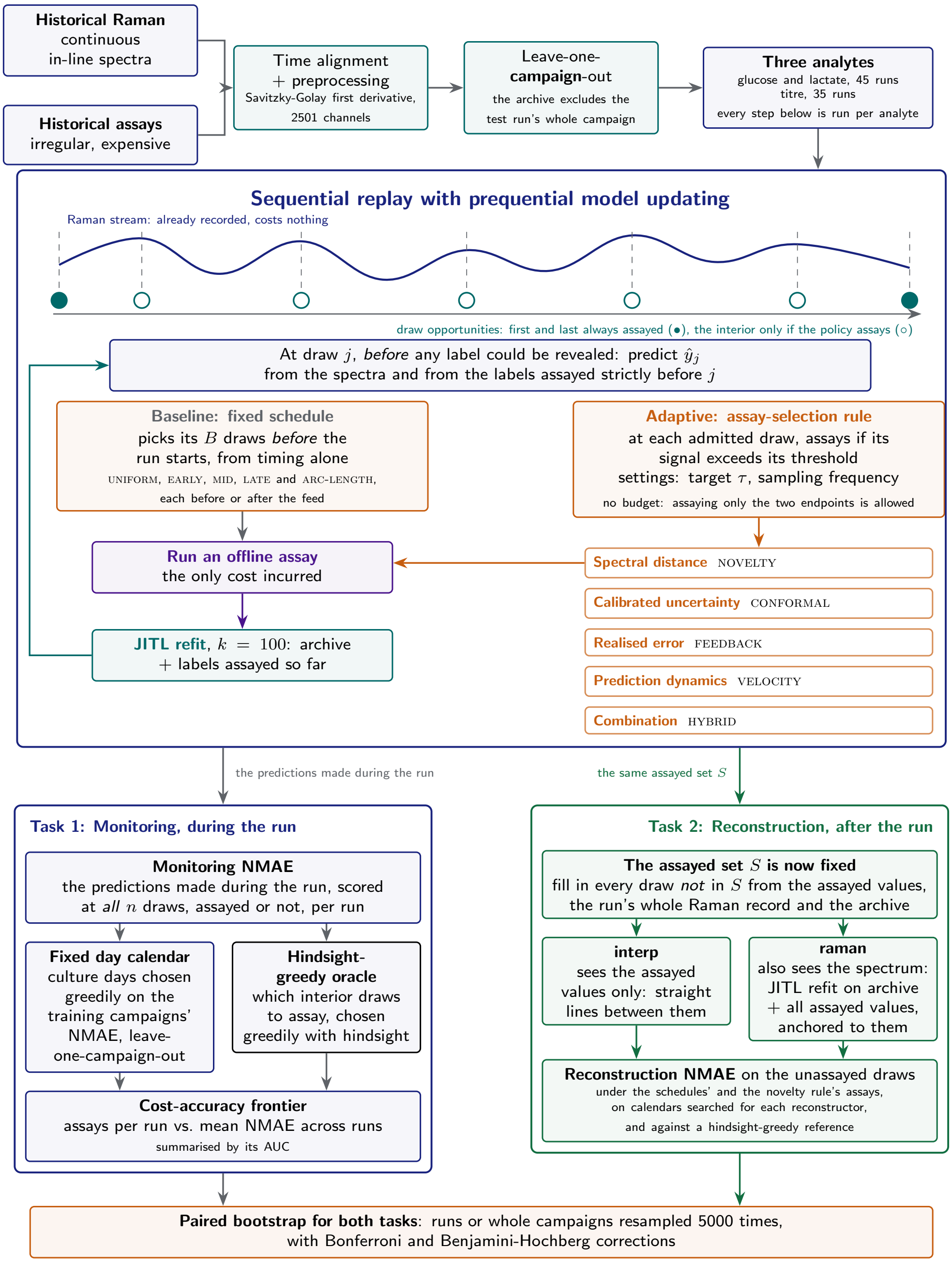}}
\caption{Experiment design: three analytes, one replayed run, two tasks. Every step is run separately for glucose, lactate and titre. In the monitoring task, each run is replayed draw by draw with prequential model updating, which means that a prediction is made at every draw before its label could be known. The spectra are paired with draws in data preparation by the pairing procedure of the benchmark, which uses the glucose value of the next draw in place of feed times (Section~\ref{sec:alignment}). The baseline commits to $B$ draws before the run starts, from timing alone, whereas the adaptive arm assays a draw whenever its signal exceeds its threshold, with no budget. Both always assay the first and last draw. A selected assay is the only cost. It enters the model through a just-in-time refit, and accuracy is scored at all $n$ draws. The reconstruction task then takes the set of assayed draws of each run as fixed and fills in the unassayed draws with a reconstructor that uses only the assayed values (\textsc{interp}) or one that also uses the Raman record (\textsc{raman}). The same paired bootstraps are used for both tasks.}
\label{fig:design}
\end{figure}

Fig.~\ref{fig:design} shows the complete experiment design: the data and validation, the replay of one run in the monitoring task with the two arms that are compared, and the two tasks that are scored on the same selected assays.

\FloatBarrier
\section{Decision signals and rule definitions}
\label{sec:rule-defs}

Table~\ref{tab:signals} lists the four single-signal families and the combination rule, with the challenge that each addresses and the reasoning behind it, and Table~\ref{tab:rule-defs} defines each of the five reported rules. Every rule compares its signal with a threshold at each draw that its sampling frequency admits and decides anew at the next admitted draw. The quantile $q$ is linked to the target through the fraction $f$ of Eq.~(2), with $q = f$ clipped to $[0.05, 0.95]$ (Section~3.4).

\renewcommand{\arraystretch}{1.5}
\begin{table}[!htbp]
\centering
\caption{The decision signals of the five reported rules, the challenge each addresses and the reasoning behind it. The last row is the rule that combines spectral distance with a second signal.}
\label{tab:signals}
\small
\begin{tabular}{@{}>{\raggedright\arraybackslash}p{3.0cm}>{\raggedright\arraybackslash}p{4.0cm}>{\raggedright\arraybackslash}p{8.0cm}@{}}
\toprule
\textbf{Signal family (rules)} & \textbf{Challenge addressed} & \textbf{Why it could be effective} \\
\midrule
Spectral distance (\textsc{novelty}) & Finding the runs and moments at which the model extrapolates & The distance from the current spectrum to the nearest known spectrum costs nothing to compute, and a spectrum unlike anything the model was trained on marks where local feedback is most valuable \\
Calibrated uncertainty (\textsc{conformal}) & Expressing the decision in the units of the accuracy requirement & A conformal interval half-width is in the analyte's units, so a target on the error maps onto it directly \\
Realised error (\textsc{feedback}) & Measuring monitoring quality directly rather than by proxy & The errors observed on assays already selected are the most direct evidence of how the model performs on this run \\
Prediction dynamics (\textsc{velocity}) & Detecting rapid process change without spectral distance & A prediction that moves faster between draws than the archive's labels typically do marks a phase in which the model may fall behind \\
Combination (\textsc{hybrid}) & Whether a second signal adds to spectral distance & Realised error measures the quantity the target is set on, and the spectral term can still trigger an assay after the error signal has stopped changing \\
\bottomrule
\end{tabular}
\end{table}

\begin{table}[!htbp]
\centering
\caption{Definition of each reported rule. The signal is computed at each draw $j$ that the sampling frequency of the rule admits, and the draw is assayed when the condition in the last column holds. $\tau\bar{R}$ is the target in the units of the analyte (Section~3.3), and $\hat{y}_j$ is the prediction made before the label of the draw is known.}
\label{tab:rule-defs}
\small
\begin{tabular}{@{}>{\raggedright\arraybackslash}p{2.5cm}>{\raggedright\arraybackslash}p{7.2cm}>{\raggedright\arraybackslash}p{5.3cm}@{}}
\toprule
\textbf{Rule} & \textbf{Signal at draw $j$} & \textbf{Assays when} \\
\midrule
\textsc{novelty} & $d_j$, the Euclidean distance from the preprocessed spectrum at $j$ to its nearest neighbour among the archive spectra and the spectra of the draws already assayed & $d_j > d_q$, the $q$-th quantile of the distances from $200$ random archive spectra to their nearest other archive spectrum \\
\textsc{conformal} & half-width of a locally weighted split-conformal interval at nominal coverage $0.90$, rebuilt on the $100$ neighbours of the just-in-time fit & half-width $> \tau\bar{R}$ \\
\textsc{feedback} & mean absolute error over the draws already assayed, where each error is that of the prediction made before the label of the draw was known & error $> \tau\bar{R}$; once the error falls below $\tau\bar{R}$, the rule stops assaying \\
\textsc{velocity} & $\lvert \hat{y}_j - \hat{y}_{j-1} \rvert$ & exceeds the $q$-th quantile of the absolute changes between consecutive labels, pooled over the archive runs \\
\textsc{hybrid} & $\max\{d_j / d_q,\ \text{realised error} / \tau\bar{R}\}$ & exceeds $1$ \\
\bottomrule
\end{tabular}
\end{table}
\renewcommand{\arraystretch}{1}

\paragraph{Spectral distance} The spectrum of an assayed draw joins the reference set of \textsc{novelty} as soon as the draw is selected, because only its label has to wait for the assay. A draw whose distance is below the threshold is no further from the reference set than an archive spectrum at the $q$-th quantile is from the rest of the archive.

\paragraph{Calibrated uncertainty} The conformal interval is built at every draw on the $100$ neighbours of the just-in-time fit. Of these, $70$ are used to fit the model, the difficulty of a query is the mean absolute residual over its $25$ nearest among these $70$, and the remaining $30$ calibrate the normalised residual at a nominal coverage of $0.90$. Conformal validity assumes exchangeability, which a new campaign violates. Measured on the endpoints-only state of every run, the interval covers \ConfCovGlu{}, \ConfCovLac{} and \ConfCovTit{} of the glucose, lactate and titre draws, compared with its nominal $0.90$, so its width tends to understate the error that the model makes on a new campaign. The coverage refers to this conformal predictor, whose point prediction is fitted on the $70$ neighbours, and not to the prediction of the full just-in-time fit that is scored in monitoring. Undercoverage is therefore a plausible contributor to the weak result of the rule, but it has not been established as the cause.

\paragraph{Realised error} The signal of \textsc{feedback} is the prediction error observed at the draws already assayed, whereas whether it is right to stop depends on how far the run drifts afterwards. We compared the two in the stored replay, over every run and setting in which the rule stops (\FbStopCountGlu{} of \FbStopCellsGlu{} on glucose, \FbStopCountLac{} of \FbStopCellsLac{} on lactate and \FbStopCountTit{} of \FbStopCellsTit{} on titre). At the draw where the rule stops, its signal, divided by the range of the run, has a mean of \FbStopSignalGlu{}, \FbStopSignalLac{} and \FbStopSignalTit{} NMAE on the three analytes. The error that the model then makes on this draw and on the draws that follow has a mean of \FbStopFollowGlu{}, \FbStopFollowLac{} and \FbStopFollowTit{} NMAE, which is \FbStopRatioGlu{}, \FbStopRatioLac{} and \FbStopRatioTit{} times as large, and it exceeds the signal in \FbStopShareGlu{}\%, \FbStopShareLac{}\% and \FbStopShareTit{}\% of these cases. In the median case the rule stops at the first interior draw, when it has seen only the error at the first draw of the run. Once the rule has stopped, its signal can no longer change, and in the replay it never assayed an interior draw after it had stopped.

\paragraph{Prediction dynamics} The change that \textsc{velocity} tracks is a change per draw and not per unit of time. The draws are irregularly spaced, but the threshold is derived from the same irregular spacing in the archive, so on average like is compared with like.

\section{The fixed schedules}
\label{sec:schedules}

Table~\ref{tab:schedules} gives the placement of each of the ten fixed schedules whose envelope is the baseline of Section~3.5. Each schedule assays the two compulsory endpoints and $B - 2$ interior draws chosen by its timing pattern, and its form takes the before-feed or the after-feed draw on any chosen day that has both. The plain form of a pattern, which is used in the checks of Section~\ref{sec:robust}, applies the pattern without this step and uses no feed information. Fig.~4 shows the five timing patterns on an idealised run and how \textsc{arc-length} turns equal steps of spectral change into positions in the run.

\begin{table}[!htbp]
\centering
\caption{The ten fixed schedules: five timing patterns, each in a before-feed and an after-feed form. Every schedule assays the two compulsory endpoints, and its timing pattern chooses the other $B - 2$ assayed draws among the interior draws. ``Even spread'' means equal-width bin centres over the candidate indices.}
\label{tab:schedules}
\small
\begin{tabular}{>{\raggedright\arraybackslash}p{4.3cm}>{\raggedright\arraybackslash}p{10.6cm}}
\toprule
Schedule & Which $B - 2$ interior draws it assays \\
\midrule
\mbox{\textsc{uniform-before}}, \mbox{\textsc{uniform-after}} & Even spread across the interior of the run; the conventional default. \\
\addlinespace
\mbox{\textsc{early-before}}, \mbox{\textsc{early-after}} & The first interior draws; a stress case that puts all assays early in the run. \\
\addlinespace
\mbox{\textsc{late-before}}, \mbox{\textsc{late-after}} & The last interior draws. \\
\addlinespace
\mbox{\textsc{mid-before}}, \mbox{\textsc{mid-after}} & A contiguous block of interior draws centred in the run. \\
\addlinespace
\mbox{\textsc{arc-length-before}}, \mbox{\textsc{arc-length-after}} & Even spread in spectral change instead of in time. The spectra drift faster late in a run, so a population profile of the cumulative spectral path length against the position in the run is inverted to place the interior assays at equal increments of spectral change. \\
\bottomrule
\end{tabular}
\end{table}

\section{Spectrum-to-draw alignment}
\label{sec:alignment}

\paragraph{The pairing of the benchmark} Culture time is measured in days from 30 minutes before the earliest offline record of the run. Each offline draw is paired with one Raman spectrum by the procedure of the benchmark on which this study builds (Section~3.1). The procedure takes the spectrum closest to the sample time among those recorded at or up to 90 minutes after it and falls back to the closest spectrum overall if none exists. There is one exception. A glucose value at the next draw that exceeds that of the current draw by more than $0.2$~g/L indicates that a feed followed the sample. The closest spectrum recorded before the sample time is then used instead, so that a pre-feed sample is not paired with a spectrum of the fed culture. Where two draws are paired with the same spectrum, the later draw is kept. Like the feed labels of Section~3.5, this procedure uses a glucose value to locate feeds, and in deployment the feed log would provide this information. Section~\ref{sec:robust} repeats the comparison with a feed-blind pairing, which is the same procedure without its feed exception.

\paragraph{When the spectrum exists} A rule decides at a draw from the spectrum of that draw, so its decision can only be made once the spectrum exists. Among the \AlignDraws{} draws with at least one of the three analytes (\AlignDrawsGlu{}, \AlignDrawsLac{} and \AlignDrawsTit{} of them have glucose, lactate and titre, the counts of Table~1), the paired spectrum is recorded a median of \AlignMedian{} minutes after the sample and within \AlignNinetyFive{} minutes for 95\% of the draws. An earlier spectrum is paired with \AlignShareBefore\% of the draws, a median of \AlignBeforeMedian{} minutes before the sample, and \AlignBeforeFeedShare\% of these draws are before-feed samples. No draw is paired with a spectrum recorded after the next draw was taken, and the shortest interval between draws is \AlignMinGap{} minutes. The replay thus models the decision whether to assay a sample that has already been taken and retained. This decision is made once the spectrum is available and before the next draw, and it is not the decision whether to take the sample. The fallback pairs \AlignFarAfter{} draws with a spectrum recorded more than 90 minutes after the sample, at most \AlignMax{} minutes, and \AlignFarBefore{} draws with a spectrum recorded more than 90 minutes before it, where the probe recorded nothing close to the sample. Three of the latter are the last draws of the three runs of one campaign, which are paired with spectra recorded up to \AlignMostBeforeDays{} days earlier. The last draw is compulsory, so no rule decides on these draws, but their predictions enter the NMAE of every method. Such a pairing is a missing current spectrum and not an ordinary timing offset.

\paragraph{Draws without a current spectrum} As a check, we treated every draw without a spectrum within 120 minutes of the sample as unavailable and removed it from the replay (\PairFreshUnavailAll{} draws, including the three final draws). The first and last remaining draws were assayed in their place. On a window shared by the two methods, the gap of the novelty rule is then $\PairFreshGapGlu$ on glucose and $\PairFreshGapLac$ on lactate, compared with $\DelayNoneGapGlu$ and $\DelayNoneGapLac$ when every draw is kept, on the same kind of window (Table~\ref{tab:robust}). The $p$-values are \PairFreshRunPGlu{} and \PairFreshRunPLac{} when runs are resampled and \PairFreshCampPGlu{} and \PairFreshCampPLac{} when campaigns are resampled, all below the primary threshold of $0.025$. Counting the endpoint assays that a site would still take on the removed draws adds the same assays to both methods and changes no gap. In the reconstruction task, the measured value of such a draw is still a knot of the interpolation but cannot enter the Raman model. The \ReconAlignCells{} gaps against interpolation then change by at most \ReconAlignMaxChange{} AUC, and none changes its sign or its Bonferroni decision. In operation, a draw without a current spectrum gives the rule no basis for a decision, and the conservative treatment is to assay it, as the protocol does for the last draw.

\section{Models and hyperparameters}
\label{sec:models}

Table~\ref{tab:hyper} lists the model of each analyte and the range of its hyperparameters over the campaign folds on which it is evaluated (fourteen for glucose and lactate, ten for titre). Titre configurations are also stored for the four campaigns without titre, but they are not used. The hyperparameters were tuned once per campaign, on the archive of that campaign only, by a tree-structured Parzen estimator with 100 trials and seed 42. This was done in our earlier study for glucose and lactate (Section~3.2) and under the same protocol for titre, and the configurations are shared by every rule and schedule. Partial least squares uses the NIPALS solver, principal component analysis a full singular value decomposition, and the support vector regressor a radial basis kernel. The Gaussian process uses a radial basis kernel whose length scale and noise term $\alpha$ are set by the tuning and are not optimised during fitting, with random state 0. Under just-in-time learning (JITL), the number of latent components is capped at $k - 1 = 99$, and inside the conformal split it is capped at the size of the proper-training set. For titre, ten combinations of dimensionality reduction and regressor were compared under the leave-one-campaign-out protocol. Principal component analysis followed by a Gaussian process, principal component analysis followed by support vector regression, and partial least squares followed by gradient-boosted trees could not be distinguished in a paired per-run comparison, and the first was chosen for its lower fitting cost.

\begin{table}[!htbp]
\centering
\caption{Models and hyperparameters. Ranges are over the campaign folds on which each analyte is evaluated, each tuned on its own archive.}
\label{tab:hyper}
\small
\begin{tabular}{llp{9.4cm}r}
\toprule
Analyte & Model & Hyperparameters (range over the campaign folds) & Folds \\
\midrule
Glucose & PLSR & components 10 to 14 & 14 \\
Lactate & PCA + SVR & components 32 to 99; $C$ 39 to $1.4\times10^{3}$; $\epsilon$ $1.0\times10^{-3}$ to 0.07; $\gamma$ $7.5\times10^{-5}$ to $8.9\times10^{-3}$; kernel: radial basis & 14 \\
Titre & PCA + GP & components 28 to 84; $\alpha$ $2.3\times10^{-8}$ to $2.6\times10^{-4}$; length scale 11 to 124 & 10 \\
\bottomrule
\end{tabular}
\end{table}

\section{Seeds and partitions}
\label{sec:seeds}

Folds are fixed by campaign. For every held-out campaign, the archive-nested selection of Section~3.7 adds a leave-one-campaign-out replay of the remaining campaigns with the same seeds. The threshold of \textsc{novelty} is computed from 200 archive spectra sampled with seed 42, and the conformal split permutes the 100 neighbours with seed 42 and takes 30 of them for calibration. Both resampling levels use 5000 resamples with seed 0. The exception is the comparison of upper-tail errors in Section~\ref{sec:consistency-supp}, which uses 1000 resamples because each resample rebuilds the frontiers at every accuracy level, and its $p$-value follows the same form with $n_{\mathrm{boot}} = 1000$. Nothing else in the pipeline is random. The schedules, the decisions of the rules given their inputs, the greedy references and the calendars are deterministic.

\section{Frontier, AUC and bootstrap procedures}
\label{sec:procedures}

Algorithms~\ref{alg:auc} and~\ref{alg:boot} give the frontier, AUC and bootstrap procedures used throughout. A gap is reported as the observed difference between the two point estimates, which can be checked against the AUC tables by subtraction. Because an AUC is computed from a lower envelope over many operating points, the bootstrap distribution of a gap is not centred on the observed difference. For the headline cells, its mean is \MonBootAbsGluNov{} and \MonBootAbsLacNov{} when runs are resampled and \MonCampBootAbsGluNov{} and \MonCampBootAbsLacNov{} when campaigns are resampled, compared with observed gaps of \MonAbsGluNov{} and \MonAbsLacNov{}. We report this shift and make no claim about its effect on the calibration of the intervals and $p$-values. The $p$-value has the plus-one form $p = \min\{1,\ 2(r + 1)/(n_{\mathrm{boot}} + 1)\}$, with $n_{\mathrm{boot}} = 5000$ resamples and $r$ the number of resamples on the less populated side of zero, so its smallest value is $2/5001 \approx 0.0004$. The hindsight-greedy oracle enters Algorithm~\ref{alg:auc} through its own points. For every error value $t$ that occurs in the greedy curve of any run, each run takes the smallest assay count whose greedy error is at most $t$, or falls back to assaying every draw. The means over runs of the error achieved and of the count give one point.

\paragraph{The window and the methods not reported} The left edge $e_{\mathrm{lo}}$ of Algorithm~\ref{alg:auc} is the lowest mean NMAE reached by any method evaluated in the replay, whether reported or not, as in the original analysis, and it is recomputed inside every resample. In the observed runs, the hindsight-greedy oracle sets this edge on all three analytes, so no reported AUC or gap depends on the methods that are not reported. Inside the resamples, a method that is not reported sets the edge in \WinMovedRunGlu{}, \WinMovedRunLac{} and \WinMovedRunTit{} of the \WinResamples{} run resamples on glucose, lactate and titre, and in \WinMovedCampGlu{}, \WinMovedCampLac{} and \WinMovedCampTit{} of the campaign resamples. The reported intervals and $p$-values keep the original construction. When the window is instead rebuilt from the reported methods alone in every resample, the $p$-values of the \WinCells{} reported cells (five rules on three analytes at two resampling levels) change by at most \WinMaxPChange{} and their interval endpoints by at most \WinMaxCIChange{} assays per run. No significance mark changes under either correction of Section~3.7, primary or secondary, and no interval changes from excluding zero to including it or the reverse.

\begin{algorithm}[!htbp]
\caption{Frontier and AUC for one analyte}
\label{alg:auc}
\begin{algorithmic}[1]
\Require per-run NMAE and assays for every method $m$ and setting $o$; the endpoints-only mean $\nmae_0$; the mean draws per run $C_{\mathrm{all}}$
\For{each method $m$}
  \State $e_{m,o} \gets$ mean over runs of NMAE; $c_{m,o} \gets$ mean over runs of assays, for every $o$
  \State add the point $(\nmae_0, 2)$
  \State $C_m(e) \gets \min\{c_{m,o} : e_{m,o} \le e\}$ \Comment{undefined where no point qualifies}
\EndFor
\State $e_{\mathrm{lo}} \gets \min_{m,o} e_{m,o}$; \quad $e_{\mathrm{hi}} \gets \nmae_0$
\State $e_1, \dots, e_{400} \gets$ evenly spaced from $e_{\mathrm{lo}}$ to $e_{\mathrm{hi}}$
\For{each method $m$}
  \State $\gamma_g \gets C_m(e_g)$ if defined, else $C_{\mathrm{all}}$, for $g = 1, \dots, 400$
  \State $\overline{\mathrm{AUC}}_m \gets \mathrm{trapezoid}(\gamma, e) / (e_{\mathrm{hi}} - e_{\mathrm{lo}})$
\EndFor
\end{algorithmic}
\end{algorithm}

\begin{algorithm}[!htbp]
\caption{Paired bootstrap of an AUC gap, at the run or the campaign level}
\label{alg:boot}
\begin{algorithmic}[1]
\Require runs grouped by campaign; methods $a$ (reference) and $m$; level $\in \{$run, campaign$\}$
\State $\Delta_{\mathrm{obs}} \gets \overline{\mathrm{AUC}}_a - \overline{\mathrm{AUC}}_m$ on all runs
\For{$b = 1, \dots, 5000$}
  \If{level is run} \State resample as many runs as there are, with replacement
  \Else \State resample as many campaigns as there are, with replacement, and take all their runs
  \EndIf
  \State recompute Algorithm~\ref{alg:auc} on the resampled runs, a run resampled twice counting twice
  \State $\Delta_b \gets \overline{\mathrm{AUC}}_a - \overline{\mathrm{AUC}}_m$
\EndFor
\State interval $\gets$ 2.5th and 97.5th percentiles of $\Delta_b$
\State $r \gets \min\bigl(\#\{b : \Delta_b \le 0\},\ \#\{b : \Delta_b \ge 0\}\bigr)$
\State $p \gets \min\bigl(1,\ 2(r + 1)/5001\bigr)$
\State \Return $\Delta_{\mathrm{obs}}$, interval, $p$
\end{algorithmic}
\end{algorithm}

\FloatBarrier
\section{Reconstruction assay patterns}
\label{sec:recon-patterns}

Table~\ref{tab:naming} lists how each reconstruction assay pattern of Section~3.8 is obtained. \textit{Inherited} patterns are taken unchanged from the monitoring task. \textit{Searched calendars} are fixed sets of culture days that are chosen leave-one-campaign-out on the reconstruction objective itself, with each chosen day contributing its first draw. \textsc{cal-interp} and \textsc{cal-raman} are found by a greedy search on the error of each reconstructor. The search scores every candidate calendar on the runs of the other campaigns. For \textsc{cal-raman}, it reconstructs these runs with the archives of the main replay, which exclude only the campaign of each run, so the runs of the held-out campaign are in the archives that score the candidates. The held-out runs themselves are always reconstructed without their own campaign. The search is therefore not archive-nested in the way that the training-only selection of Section~3.7 is, whereas \textsc{cal-interp} uses no archive. \textit{Hindsight references} choose the draws of each run greedily with hindsight, either for reconstruction (\textit{reconstruction-greedy}) or by replaying the order of the monitoring oracle (\textit{monitoring-greedy}), which is the hindsight-greedy oracle of Section~3.6. Their cost is computed in the same way as that of the monitoring oracle, and they are capped at twelve assays. Like the monitoring oracle, they are references and not proven bounds. Under interpolation the greedy reference is weak, because the value of a knot depends on the other knots chosen with it. On the runs that are short enough to enumerate, it comes within $0.0002$ NMAE of the best subset in only \GreedyRecInterpOptMin{} to \GreedyRecInterpOptMax{}\% of the cells, and the AUC of its frontier exceeds the exhaustive one by up to \GreedyRecInterpAUCDiffMax{}, compared with at most \GreedyRecRamanAUCDiffMax{} under \textsc{raman} (Section~\ref{sec:greedy}).

\begin{table}[!htbp]
\centering
\caption{How each reconstruction assay pattern is obtained, crossed with the reconstructor that fills in the record. Each searched calendar is scored under the reconstructor it was searched for; the calendar and reference rows are reported in Section~\ref{sec:recon-supp}.}
\label{tab:naming}
\small
\begin{tabular}{>{\raggedright\arraybackslash}p{4.2cm}>{\raggedright\arraybackslash}p{5.0cm}cc}
\toprule
Pattern source & How the draws are chosen & \textsc{interp} & \textsc{raman} \\
\midrule
Best fixed schedule & Envelope of the ten schedules of Table~\ref{tab:schedules} & \checkmark & \checkmark \\
\textsc{novelty} rule & The monitoring rule's selected assays & \checkmark & \checkmark \\
Searched calendar (\textsc{cal-}) & Greedy day search on the reconstructor's own error & \textsc{cal-interp} & \textsc{cal-raman} \\
Reconstruction-greedy & Per-run greedy with hindsight, reconstruction objective & \checkmark & \checkmark \\
Monitoring-greedy & The monitoring oracle's order, replayed & \checkmark & \checkmark \\
\bottomrule
\end{tabular}
\end{table}

\section{Monitoring gaps of the reported rules}
\label{sec:gaps-all}

Table~4 reports the gap of the novelty rule against the best fixed schedule, and Table~\ref{tab:gaps-all} reports the gaps of all five reported rules. The corrections are those of Section~3.7. The two primary comparisons are the novelty rule on glucose and on lactate, each tested at a Bonferroni threshold of $p < 0.025$. Every other cell of the table is a secondary comparison and is corrected within a family that is larger than the table, namely the \NCausalCells{} cells of the exploratory screen of eight rules on three analytes.

\begin{table}[!htbp]
\centering
\caption{Gap of each reported rule against the best fixed schedule, positive where the rule is cheaper. $\Delta$AUC is the observed difference of the AUCs of Table~3; intervals and $p$ come from 5000 paired resamples of runs or of whole campaigns. Within each resampling level, bold marks $p$ below the Bonferroni threshold of its comparison: $0.025$ for the two primary comparisons, the novelty rule on glucose and on lactate, and $\BonfThresh$ over the \NCausalCells{} cells of the eight-rule screen for the secondary comparisons. No secondary comparison in the table passes the Benjamini-Hochberg cutoff, ranked over the same cells, without also passing the Bonferroni threshold.}
\label{tab:gaps-all}
\widetable{tables/gaps}
\end{table}

Table~\ref{tab:penalty} splits each gap over the accuracy window according to which of the two methods reaches each accuracy. Accuracies that neither method reaches are charged the cost of assaying every draw on both sides and contribute nothing. Where only one method reaches an accuracy, the other is charged this cost, so that part of the gap is an effect of the penalty and not a demonstrated saving. Where the envelope reaches an accuracy only by assaying every draw, its cost equals the penalty and that part is zero. For the novelty rule on glucose and lactate, the whole gap comes from accuracies that both methods reach. Averaged over these accuracies alone, the saving is \PenGCommonAbsGlu{} and \PenGCommonAbsLac{} assays per run, with intervals of $[\PenGCommonCampLoGlu, \PenGCommonCampHiGlu]$ and $[\PenGCommonCampLoLac, \PenGCommonCampHiLac]$ and $p = \PenGCommonCampPGlu$ and $\PenGCommonCampPLac$ when campaigns are resampled. The penalty dominates only the gaps of \textsc{feedback}, which stops before it reaches most of the window, and the loss of \textsc{conformal} on titre (Section~4.3).

\begin{table}[!htbp]
\centering
\caption{Each gap of Table~\ref{tab:gaps-all} split over the accuracy window of Eq.~(3) by which of the two methods reaches each accuracy. The columns give the share of the window that both reach, that one of them reaches and that neither reaches, the part of $\Delta$AUC that comes from accuracies both reach and from accuracies one reaches (a penalty effect), and the mean saving over only the accuracies that both reach.}
\label{tab:penalty}
\widetable{tables/penalty}
\end{table}

\FloatBarrier
\section{Composition of the monitoring envelopes}
\label{sec:composition}

\begin{figure}[!tp]
\centering
\begin{subfigure}{\textwidth}
  \centering
  \includegraphics[width=\linewidth]{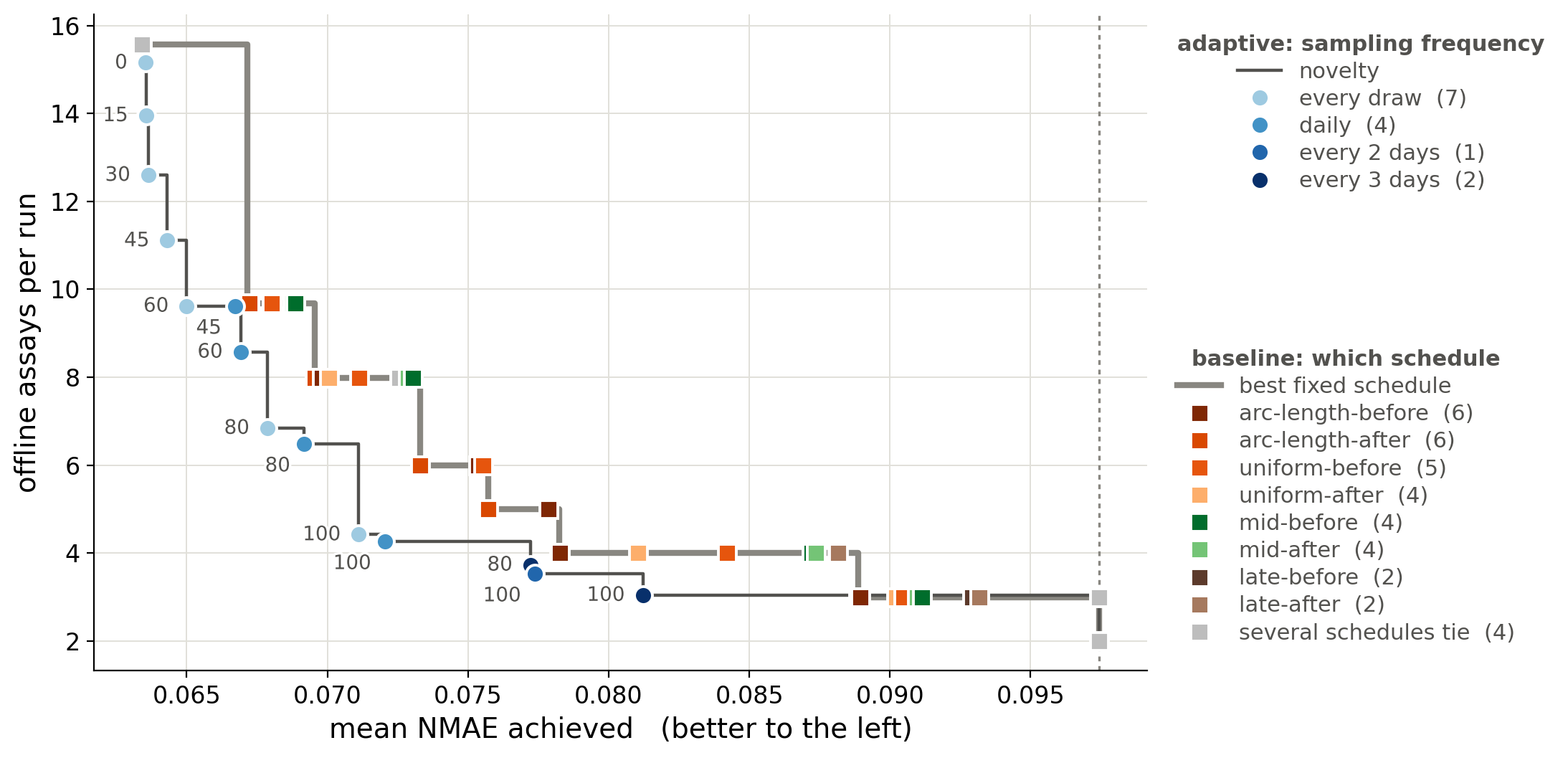}
  \caption{Glucose.}
\end{subfigure}
\par\bigskip
\begin{subfigure}{\textwidth}
  \centering
  \includegraphics[width=\linewidth]{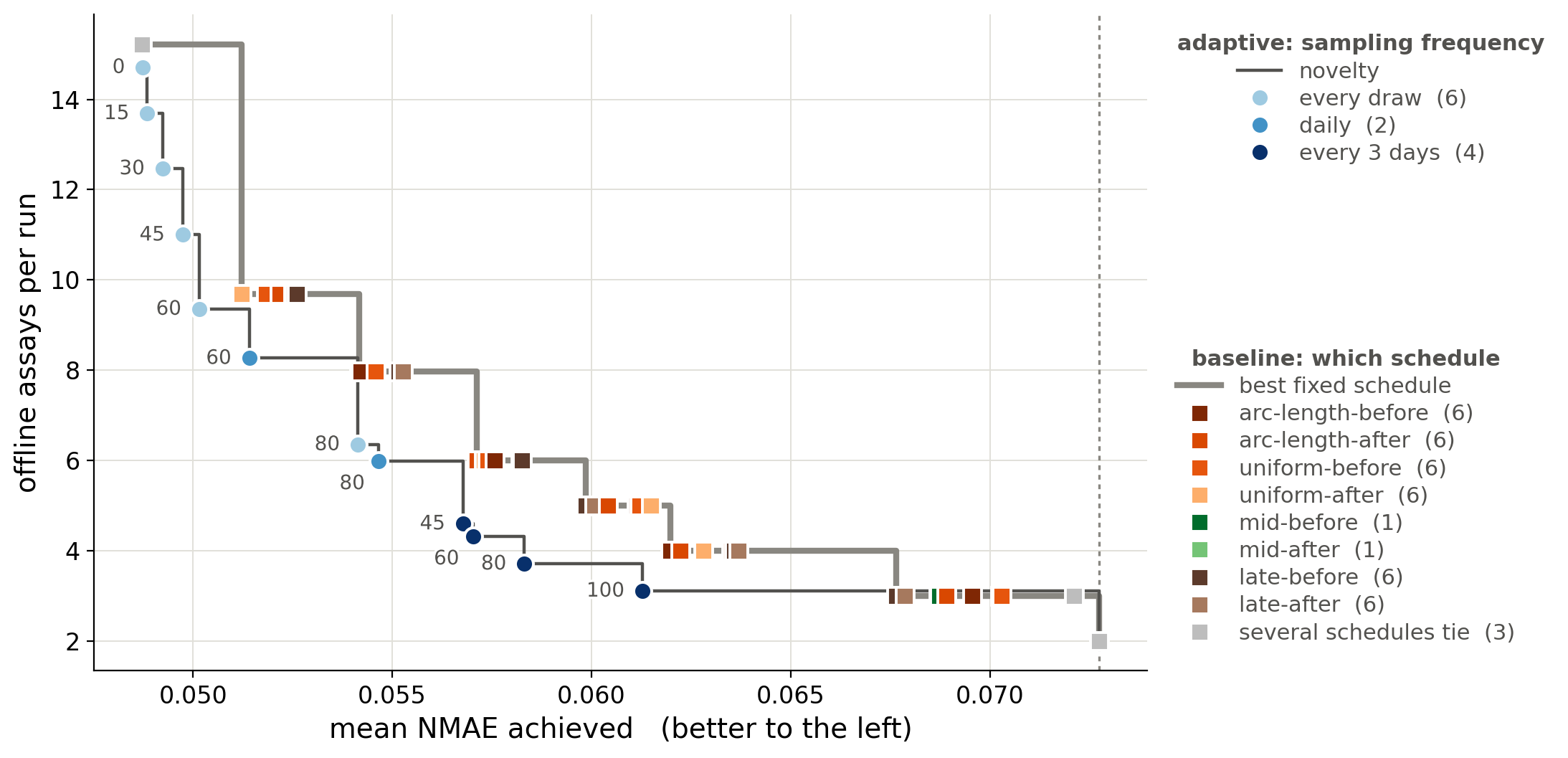}
  \caption{Lactate.}
\end{subfigure}
\caption{Composition of both envelopes. Every frontier point is marked with the setting that supplied it. Circles are points of the novelty rule, shaded by sampling frequency, and squares are points of the baseline, with one colour per schedule. Grey squares mark the points that more than one schedule supplies. All ten schedules coincide by construction when every draw is assayed and when only the endpoints are, and at the other grey points the before-feed and after-feed forms of one pattern give the same point. The number beside each circle is the target that produced it, given as its position $100f$ in the sweep of Eq.~(2).}
\label{fig:composition}
\end{figure}

Each frontier is a lower envelope over a grid of settings, and the setting that supplies the envelope varies along it. Fig.~\ref{fig:composition} marks every frontier point with the setting that supplied it, for the novelty rule on glucose and lactate and for the ten-schedule baseline, and Table~\ref{tab:best-schedule-mon} names the best schedule at each budget from three to ten. The sparse sampling frequencies cannot reach the tight end of the accuracy range at any target, since sampling every third day covers only $63\%$ of the accuracy range of Eq.~(2) on glucose and $66\%$ on lactate. The same target also occurs at several frequencies with clearly different costs, so the target and the sampling frequency are not interchangeable. The envelope of the baseline is taken over the larger grid, ten schedules at eight budgets compared with seven targets at four frequencies for the rule, and it alternates between \textsc{arc-length}, \textsc{late} and \textsc{uniform}.

The side of the feed on which a sample is taken makes little difference. On glucose and lactate, the after-feed form is the better single schedule for \textsc{uniform} ($6.62$ compared with $6.93$ and $7.09$ compared with $7.29$ AUC) and for \textsc{arc-length} ($6.24$ compared with $6.56$ and $7.18$ compared with $7.33$). The two forms of \textsc{early}, \textsc{mid} and \textsc{late} are within $0.25$ of each other. The two forms assay identical draws in $83$ to $97\%$ of the run-budget cells, and where they differ the mean monitoring error changes by at most $0.003$ NMAE.

\begin{table}[!htbp]
\centering
\caption{The fixed schedule with the lowest mean monitoring NMAE at each budget on each analyte, the culture days on which it assays and that NMAE. A schedule fixes draw positions and not dates, so the days listed are medians across runs of the day of the $i$-th assayed draw, over the runs that can spend the whole budget, which the \textit{Runs} column counts.}
\label{tab:best-schedule-mon}
\small
\begin{tabular}{lrlcrr}
\toprule
Analyte & $B$ & Schedule & Median culture days & Runs & NMAE \\
\midrule
Glucose & 3 & \textsc{arc-length-after} & 0, 6, 12 & 45 & 0.0889 \\
 & 4 & \textsc{arc-length-after} & 0, 3, 9, 12 & 45 & 0.0782 \\
 & 5 & \textsc{arc-length-after} & 0, 3, 6, 10, 12 & 45 & 0.0757 \\
 & 6 & \textsc{arc-length-after} & 0, 2, 5, 8, 10, 12 & 45 & 0.0733 \\
 & 8 & \textsc{arc-length-after} & 0, 2, 3, 5, 7, 9, 10, 12 & 44 & 0.0696 \\
 & 10 & \textsc{uniform-after} & 0, 0, 2, 3, 5, 6, 8, 9, 11, 12 & 36 & 0.0671 \\
\midrule
Lactate & 3 & \textsc{late-before} & 0, 11, 11 & 45 & 0.0676 \\
 & 4 & \textsc{arc-length-before} & 0, 3, 9, 11 & 45 & 0.0620 \\
 & 5 & \textsc{late-before} & 0, 9, 10, 11, 11 & 45 & 0.0599 \\
 & 6 & \textsc{arc-length-after} & 0, 2, 5, 7, 10, 11 & 45 & 0.0571 \\
 & 8 & \textsc{arc-length-after} & 0, 2, 3, 5, 6, 9, 10, 11 & 44 & 0.0542 \\
 & 10 & \textsc{uniform-after} & 0, 0, 2, 3, 5, 6, 8, 9, 11, 12 & 36 & 0.0512 \\
\midrule
Titre & 3 & \textsc{arc-length-before} & 0, 6, 11 & 35 & 0.1259 \\
 & 4 & \textsc{arc-length-before} & 0, 3, 8, 11 & 35 & 0.1175 \\
 & 5 & \textsc{arc-length-after} & 0, 3, 6, 9, 11 & 35 & 0.1053 \\
 & 6 & \textsc{uniform-before} & 0, 1, 4, 6, 9, 11 & 35 & 0.0964 \\
 & 8 & \textsc{uniform-before} & 0, 1, 3, 4, 6, 8, 10, 11 & 30 & 0.0860 \\
 & 10 & \textsc{arc-length-before} & 0, 1, 3, 4, 5, 7, 8, 9, 10, 13 & 26 & 0.0821 \\
\bottomrule
\end{tabular}
\end{table}

\section{Monitoring accuracy at matched spend}
\label{sec:eas}

Table~\ref{tab:eas-mon} reads the monitoring frontiers in the other direction from the AUC and gives the lowest mean NMAE that each method reaches at a mean spend of at most $c$ assays per run. Because the error changes little with the number of assays over much of the window, a saving of about one assay per run corresponds to a small difference in accuracy at matched spend. Averaged over $c = 3$ to $10$, this difference is \EasAbsGlu{} NMAE on glucose and \EasAbsLac{} on lactate in favour of the novelty rule, and neither average is significant ($p = \EasRunPGlu{}$ and $\EasRunPLac{}$ over runs). The two views describe the same curves. An operator who keeps the accuracy fixed saves assays, whereas an operator who keeps the spend fixed gains little accuracy.

\begin{table}[!htbp]
\centering
\caption{Lowest mean monitoring NMAE at a mean spend of at most $c$ assays per run, read from each method's raw operating points, with its mean over $c$. Bold marks the lower of the two at each spend. The mean difference has $p = \EasRunPGlu$, \EasRunPLac{} and \EasRunPTit{} over runs and \EasCampPGlu{}, \EasCampPLac{} and \EasCampPTit{} over campaigns on glucose, lactate and titre.}
\label{tab:eas-mon}
\widetable{tables/error_at_spend_monitoring}
\end{table}

\section{Operating-point selection: fold targets and a per-run requirement}
\label{sec:p80}

\paragraph{Fold targets} For every held-out campaign, the training-only selection replays the other campaigns without it (Section~3.7). We call these the inner replays of the fold, and the targets of Table~5 are recomputed from them in each fold. The target of a fold differs from the target computed on all runs by a median of \LocoTargetShiftMedian\% and by up to \LocoTargetShiftMax\%. The largest shift occurs in one \LocoTargetShiftTopMeasure{} fold, in which a run of another campaign becomes much harder to predict once the held-out campaign is removed from the archive. Because the error changes little with the number of assays, even a small shift in the target can change the selected setting. On the held-out campaigns, the rule misses one mean target, on lactate, by \LocoNovMissMaxLac{} NMAE, because a setting whose mean error meets a target on the inner replays can fall just short on the held-out campaign. The schedule misses lactate targets by up to \LocoSchMissMaxLac{} NMAE. The mean of the held-out campaign itself meets its target in \LocoNovCampMinGlu{} to \LocoNovCampMaxGlu{} of the \LocoNCampGlu{} glucose campaigns under the rule and in \LocoSchCampMinGlu{} to \LocoSchCampMaxGlu{} under the schedule, which is to be expected when a target is set on a mean.

\paragraph{Whether the target is met} For the selection of Table~5, Table~\ref{tab:excess} gives the held-out mean of the NMAE of each run minus the target of its fold, for each method, with the paired difference and campaign-level intervals. On glucose and lactate, this excess is within about $0.015$ NMAE of zero for both methods at every target. For each method, every interval of the excess includes zero, on titre as well, so it is uncertain for both methods alike whether the mean error of a setting meets its target on a new campaign. The excess of the rule is nominally lower than that of the schedule at each of the four tighter glucose and lactate targets, but the difference is not significant at any of them. It is significant at the loosest target on both analytes, where the two methods use about the same number of assays.

\paragraph{A per-run requirement} Table~5 selects the setting of each method on the training campaigns so that the \textit{mean} NMAE meets the target. Table~\ref{tab:loco-p80} repeats the selection with a per-run requirement instead: the cheapest setting under which at least $80\%$ of the training runs individually meet the target. The selection is archive-nested as in Table~5. The targets and the settings come from inner replays of the other campaigns, in which the held-out campaign is absent from every archive and every run uses a model configuration tuned only on the outer-training campaigns. Both methods assay nearly every draw at the three tighter targets on glucose and lactate, and all or most draws at the two tighter targets on titre. The reason is that no setting brings four fifths of the training runs below the target, so the selection falls back to assaying every draw, which does not necessarily meet the target either. For the rule, this occurred in \FallPeightGluANov{}, \FallPeightGluBNov{} and \FallPeightGluCNov{} of the \FallFoldsGlu{} glucose folds at the three tighter targets, in \FallPeightLacANov{}, \FallPeightLacBNov{} and \FallPeightLacCNov{} of the \FallFoldsLac{} lactate folds and in \FallPeightTitANov{}, \FallPeightTitBNov{} and \FallPeightTitCNov{} of the \FallFoldsTit{} titre folds, and for the schedule in as many folds or one fewer. Under the mean criterion of Table~5 it never occurred. At the two looser targets, the savings are $\LocoPeightGapGluD$ and $\LocoPeightGapGluE$ assays per run on glucose ($p = \LocoPeightPGluD$ and $\LocoPeightPGluE$ over campaigns), $\LocoPeightGapLacD$ and $\LocoPeightGapLacE$ on lactate ($p = \LocoPeightPLacD$ and $\LocoPeightPLacE$), and $\LocoPeightGapTitD$ and $\LocoPeightGapTitE$ on titre ($p = \LocoPeightPTitD$ and $\LocoPeightPTitE$), where a negative saving means that the rule is the more expensive method. Under a per-run requirement, the pointwise interval of the saving therefore excludes zero at only one glucose target. The savings of Table~5 are savings under a requirement on the mean.

\begin{table}[!htbp]
\centering
\caption{Held-out mean excess error, NMAE minus the fold's target, under the selection of Table~5, negative where the target is met, with 95\% intervals from resampling campaigns; the difference is the rule's excess minus the schedule's. The assay savings are in Table~5.}
\label{tab:excess}
\widetable{tables/excess}
\end{table}

\begin{table}[!htbp]
\centering
\caption{Archive-nested training-only selection with the per-run criterion: the cheapest setting under which at least $80\%$ of the training runs meet $\tau$, applied unchanged to the held-out campaign. Columns as in Table~5.}
\label{tab:loco-p80}
\widetable{tables/loco_selection_p80}
\end{table}

\section{Between-run variability and upper-tail errors}
\label{sec:consistency-supp}

A rule that selects fewer assays could keep the same mean error while monitoring some runs worse. Table~\ref{tab:variance} compares the across-run standard deviation of NMAE at matched mean accuracy. At each accuracy level, each method uses the operating point that its own frontier selects, and the standard deviation is averaged over the accuracy range that every compared method reaches. The oracle rows are descriptive. The corrected family consists of all \NVarCells{} causal comparisons of the consistency analysis, namely the three shown and three on a complementary frontier of cost against across-run dispersion that is not reported, at a Bonferroni threshold of $\VarBonf$.

\begin{table}[!htbp]
\centering
\caption{Across-run standard deviation of NMAE at matched mean accuracy. $\Delta$ is the observed difference from the best fixed schedule, positive where the method is more consistent, with the run-level interval and the $p$-values of both resampling levels. SD(spend) is the across-run standard deviation of the number of assays selected at the same operating points.}
\label{tab:variance}
\narrowtable{tables/variance}
\end{table}

After correction, no increase in the across-run dispersion is significant at either resampling level on any analyte. On glucose and lactate, the point estimates favour the rule by \VarAbsGluNov{} and \VarAbsLacNov{} NMAE, and the run-level interval on glucose excludes a dispersion penalty larger than $0.0017$, which is about $4\%$ of the standard deviation of the schedule itself, \VarSDGluRef{}. On titre the rule is less consistent, by \VarAbsTitNov{} ($p = \VarRunPTitNov$ over runs), which does not pass the correction. A standard deviation estimated from 45 runs, or 35 for titre, is a much noisier statistic than a mean, so these data bound the change in dispersion but do not establish its sign.

A standard deviation does not describe the tail or individual runs. For this reason we also compare, at every matched accuracy level, the 90th percentile of the per-run NMAE and the NMAE of each run under the two methods. The 90th percentiles are close, at \TailPNovGlu{} compared with \TailPSchGlu{} on glucose and \TailPNovLac{} compared with \TailPSchLac{} on lactate, averaged over the window, and the differences are far from significant ($p = \TailPGapRunPGlu$ and $\TailPGapRunPLac$). Individual runs change in both directions. On glucose, \TailWorseGlu{}\% of the runs are monitored worse by more than $0.01$ NMAE under the rule and \TailBetterGlu{}\% are monitored better, with a largest single deterioration of \TailWorstGlu{} and a largest improvement of \TailBestGlu{} on average over the window. On lactate the shares are \TailWorseLac{}\% and \TailBetterLac{}\%. We therefore find no evidence of a systematic deterioration in the upper tail, although the rule redistributes accuracy between individual runs, and an operator who needs a guarantee for every run needs a minimum number of assays per run (Section~7.2). The spend, however, does vary more. The across-run standard deviation of the number of assays is about $1.8$ for the rule, compared with $0.4$ to $0.9$ for the schedule, because the rule uses more assays on the runs that drift.

\FloatBarrier
\section{Sensitivity to operational and preprocessing assumptions}
\label{sec:robust}

Table~\ref{tab:robust} repeats the novelty comparison of Section~4.1 under the operational and design checks raised in Section~3, each of which changes one assumption. Section~4.1 summarises the results.

When each assay result is withheld until $24$ hours after its sample was taken, the selected draws do not change, because the rule decides from spectra, but the predictions use fewer labels. On a window shared by the rule and the schedule alone, the glucose saving changes from \DelayNoneAbsGlu{} to \DelayDayAbsGlu{} and the lactate saving from \DelayNoneAbsLac{} to \DelayDayAbsLac{}. Both remain positive, with campaign-level $p$-values of \DelayDayCampPGlu{} and \DelayDayCampPLac{}. On titre the delay makes no material difference. The feed forms make the baseline stronger and not weaker. When the envelope is taken over the five plain timing patterns, which use no feed information at all, the novelty gap is $\FeedFreeGapGlu$ on glucose and $\FeedFreeGapLac$ on lactate, compared with $\FeedTenGapGlu$ and $\FeedTenGapLac$ with the ten schedules. With an arc-length profile that excludes the campaign of the scheduled run, the gaps are $\ArcLocoGapGlu$, $\ArcLocoGapLac$ and $\ArcLocoGapTit$, compared with $\ArcPooledGapGlu$, $\ArcPooledGapLac$ and $\ArcPooledGapTit$ (this check has no row in the table). Restricted to the 35 runs with titre, the glucose and lactate gaps are $\TitreRunsGapGlu$ and $\TitreRunsGapLac$, so the contrast with titre is not caused by the different sets of runs.

Four draws have no spectrum within two hours of the sample. They include the last draws of the three runs of one campaign, which are paired with spectra recorded up to \AlignMostBeforeDays{} days earlier. When these draws are removed from the replay (the third row of Table~\ref{tab:robust}), the novelty gap is $\PairFreshGapGlu$ on glucose and $\PairFreshGapLac$ on lactate, compared with $\DelayNoneGapGlu$ and $\DelayNoneGapLac$ when every draw is kept. Section~\ref{sec:alignment} gives the procedure and the effect on reconstruction.

\paragraph{Feed-blind replay} The benchmark recognises feeds from the change in glucose between consecutive draws and uses this information twice. The pairing gives a sample taken just before a feed the spectrum recorded before it (Section~\ref{sec:alignment}), and the feed forms of the fixed schedules use it to choose between two draws of one day (Section~3.5). The feed-blind pairing is the pairing of the benchmark without its feed exception. Every sample is paired with the first spectrum recorded at or up to 90 minutes after it, or with the closest spectrum where none exists, so every draw keeps a spectrum and none is removed. Every run is replayed with this pairing as in the main study, with leave-one-campaign-out archives paired in the same way. The arc-length profile, which is computed from the paired spectra, is rebuilt from the feed-blind ones and differs from the profile under the pairing of the benchmark in one of its eleven points. The fourth row of Table~\ref{tab:robust} compares the novelty rule with the ten schedules on a window shared by the two. The sixth row compares it with the five plain timing patterns, so that no glucose value enters the replay except as the label to be predicted, and the fifth row is the same comparison with the pairing of the benchmark. The glucose sensor itself is less accurate under the feed-blind pairing, with an NMAE of \PairNofeedAllNmaeGlu{} compared with \PairOrigAllNmaeGlu{} when every draw is assayed and \PairNofeedEndsNmaeGlu{} compared with \PairOrigEndsNmaeGlu{} with the endpoints alone. The lactate and titre sensors are practically unchanged, at \PairNofeedAllNmaeLac{} compared with \PairOrigAllNmaeLac{} and \PairNofeedAllNmaeTit{} compared with \PairOrigAllNmaeTit{} when every draw is assayed. The reconstruction was also re-run with the feed-blind pairing, in each run and in the archive, on the inherited assay patterns of the main study. Every reported reconstruction gap keeps its sign, and \FBlindReconDecisionsKept{} of the \FBlindReconCells{} cells keep their Bonferroni decision at both resampling levels. The exception is interpolation on the novelty patterns on glucose. Its run-level decision changes although interpolation itself is unchanged, because the upper end of the window, which is the error of the Raman refit from the endpoints alone, changes with the pairing. On the best fixed schedule, the error of the Raman model at matched spend is \FBlindSchedRedGlu\% and \FBlindSchedRedLac\% lower than that of interpolation on glucose and lactate, compared with \SchedErrRedGlu\% and \SchedErrRedLac\% with the pairing of the benchmark.

\begin{table}[!htbp]
\centering
\caption{The observed AUC gap of the novelty rule against its fixed-schedule baseline under each check, with the $p$-values of both resampling levels. The baseline is the best of the ten schedules, or of the five plain timing patterns where the row says so. The first four rows are computed on a window shared by the rule and the ten schedules alone, and the next two rows on a window shared by the rule and the five plain timing patterns alone, because the delay, the removal of draws and the pairing change both curves. The remaining rows use the window of Table~4, which is built over every evaluated method (Section~3.7), and the first of them is the comparison of that table. All $p$-values are pointwise.}
\label{tab:robust}
\narrowtable{tables/robustness}
\end{table}

\paragraph{Training-only selection} Table~\ref{tab:loco-variants} repeats the training-only selection of Table~5 under the assay delay and under the feed-blind pairing. Both parts of the selection are replayed under each check. The first part is the inner replays of the other campaigns. In these, the archives, the novelty reference sets and thresholds and the arc-length profile are rebuilt without the held-out campaign, and every inner run is fitted with the configuration tuned for the held-out campaign, that is, on the campaigns other than it (Section~3.7). The second part is the held-out runs, which are those of the delayed and feed-blind replays described above. The fold targets are recomputed from the inner replays of each check, so each target lies within the attainable range of that check. Under the delay, a given setting assays the same draws as without it. Only the labels available to the model change, and with them the fold targets and the settings that are selected. On titre, the rule is not significantly cheaper at any target under either check. Under the delay it is significantly more expensive at $f = 0.60$, where it is also nominally more expensive in Table~5.

\begin{table}[!htbp]
\centering
\caption{The training-only selection of Table~5 as reported, under the assay delay and under the feed-blind pairing. Under each check, its inner replays and its held-out runs are both replayed. Saving is the schedule's held-out assays per run minus the rule's, with a pointwise 95\% interval from resampling campaigns, and $\Delta$NMAE is the rule's held-out mean NMAE minus the schedule's. The fold targets are recomputed under each check, so the three entries of a row are not at the same NMAE target.}
\label{tab:loco-variants}
\narrowtable{tables/loco_variants}
\end{table}

\FloatBarrier
\section{Headroom and a fixed day calendar}
\label{sec:oracle-days}

\paragraph{Headroom} The value of additional assays differs between runs. Assaying every available draw is no more accurate than assaying only the first and last draw on \NoHeadroomGlu{} of \NRunsGlu{} runs for glucose and \NoHeadroomLac{} of \NRunsLac{} runs for lactate, so the interior assays of a fixed schedule add little on these runs. Well-chosen interior assays can still help there. On all \NoHeadNGlu{} of these glucose runs and on \NoHeadHelpedLac{} of the \NoHeadNLac{} lactate runs, a subset chosen with hindsight still improves on the endpoints alone, by a median of \NoHeadGainGlu{}\% of their error on glucose and \NoHeadGainLac{}\% on lactate, and by up to \NoHeadGainMaxGlu{}\% and \NoHeadGainMaxLac{}\%. For titre, every one of the \NRunsTit{} runs benefits from more assays.

\paragraph{A fixed day calendar} If some culture days are consistently worth an assay, this is a property of the process, and a fixed calendar can capture it without an adaptive rule. We select such a calendar by a greedy leave-one-campaign-out search, which adds at each step the culture day that most improves the mean NMAE given the days already chosen, and we score it on the held-out campaign. The search scores candidate calendars on the runs of the other campaigns, replayed with the archives of the main replay. These archives exclude only the campaign of each run, so the runs of the held-out campaign are in the archives that score the candidates. As with \textsc{cal-raman} (Section~\ref{sec:recon-patterns}), the search is not archive-nested, and the calendar is an exploratory check. Table~\ref{tab:calendar} lists the calendar at representative sizes, and Fig.~5 shows its frontier.

\begin{table}[!htbp]
\centering
\caption{A fixed day calendar against the best fixed schedule and the novelty rule at matched spend. The calendar is selected leave-one-campaign-out and scored on held-out runs, as an exploratory check whose search is not archive-nested. The days listed are those it adds to the two compulsory endpoints, for the calendar most folds agreed on, in the order the search added them. The three columns on the right give the mean monitoring NMAE of the calendar, of the best fixed schedule (baseline) and of the novelty rule at that spend, and the best of the three is bold.}
\label{tab:calendar}
\small
\begin{tabular}{lrlrrrr}
\toprule
Analyte & Days & Calendar (added days) & Spend & Calendar & Baseline & Novelty rule \\
\midrule
Glucose & 1 & \texttt{5} & 2.82 & \textbf{0.0965} & 0.0974 & 0.0974 \\
 & 2 & \texttt{8,4} & 3.71 & 0.0857 & 0.0889 & \textbf{0.0774} \\
 & 3 & \texttt{8,4,11} & 4.51 & 0.0835 & 0.0782 & \textbf{0.0711} \\
 & 4 & \texttt{8,4,11,6} & 5.22 & 0.0822 & 0.0757 & \textbf{0.0711} \\
 & 6 & \texttt{8,4,11,6,3,9} & 6.67 & 0.0746 & 0.0733 & \textbf{0.0692} \\
 & 8 & \texttt{8,4,11,6,3,9,5,12} & 7.93 & 0.0698 & 0.0733 & \textbf{0.0679} \\
 & 10 & \texttt{8,4,11,6,3,9,5,12,2,10} & 9.33 & 0.0694 & 0.0696 & \textbf{0.0669} \\
 & 12 & \texttt{8,4,11,6,3,9,5,12,2,10,7,13} & 10.29 & 0.0672 & 0.0671 & \textbf{0.0650} \\
\midrule
Lactate & 1 & \texttt{11} & 2.56 & \textbf{0.0704} & 0.0727 & 0.0727 \\
 & 2 & \texttt{11,7} & 3.24 & 0.0655 & 0.0676 & \textbf{0.0613} \\
 & 3 & \texttt{11,7,3} & 3.98 & 0.0609 & 0.0676 & \textbf{0.0583} \\
 & 4 & \texttt{11,7,3,12} & 4.29 & 0.0601 & 0.0620 & \textbf{0.0583} \\
 & 6 & \texttt{11,7,3,12,9,8} & 5.87 & \textbf{0.0554} & 0.0599 & 0.0568 \\
 & 8 & \texttt{11,7,3,12,9,8,5,6} & 7.40 & 0.0549 & 0.0571 & \textbf{0.0541} \\
 & 10 & \texttt{11,7,3,12,9,8,5,6,1,13} & 8.76 & 0.0526 & 0.0542 & \textbf{0.0514} \\
 & 12 & \texttt{11,7,3,12,9,8,5,6,1,13,10,0} & 9.71 & 0.0516 & 0.0512 & \textbf{0.0502} \\
\midrule
Titre & 1 & \texttt{7} & 2.74 & \textbf{0.1527} & 0.1663 & 0.1663 \\
 & 2 & \texttt{7,4} & 3.74 & \textbf{0.1217} & 0.1259 & 0.1340 \\
 & 3 & \texttt{7,4,9} & 4.49 & \textbf{0.1096} & 0.1175 & 0.1238 \\
 & 4 & \texttt{7,4,9,3} & 5.49 & \textbf{0.1021} & 0.1053 & 0.1051 \\
 & 6 & \texttt{7,4,9,3,5,1} & 7.14 & \textbf{0.0927} & 0.0964 & 0.0981 \\
 & 8 & \texttt{7,4,9,3,5,1,10,6} & 8.26 & 0.0909 & 0.0860 & \textbf{0.0857} \\
 & 10 & \texttt{7,4,9,3,5,1,10,6,2,12} & 9.71 & 0.0849 & 0.0821 & \textbf{0.0821} \\
 & 12 & \texttt{5,7,3,9,4,1,6,10,12,2,13,11} & 10.09 & 0.0841 & 0.0821 & \textbf{0.0804} \\
\bottomrule
\end{tabular}
\end{table}

On lactate, the calendar is cheaper than the best fixed schedule, with an AUC of \CalLacLearned{} compared with \AUCLacRef{}, because the days that it chooses are stable across campaigns: $13$ of the $14$ folds start with day $11$. On glucose, where the folds disagree on the first day, it transfers poorly and is worse than the best fixed schedule (AUC \CalGluLearned{}). On titre it is competitive only at low spend (AUC \CalTitLearned{}). On no analyte does its AUC reach that of the novelty rule, although at some spends its error at matched spend is the lowest of the three (Table~\ref{tab:calendar}). These exploratory results suggest that shared timing patterns may contribute to the lactate benefit; the remaining difference is consistent with a contribution from run-specific assay allocation, which a calendar cannot encode.

\FloatBarrier
\section{Reconstruction gaps, calendars, references and full frontiers}
\label{sec:recon-supp}

Table~\ref{tab:recon-bootstrap} gives the gaps of the corrected reconstruction family of Section~3.8 against interpolation on the best fixed schedule. Table~\ref{tab:recon-calendars} lists the searched calendars of the reconstruction task, and Fig.~\ref{fig:recon-full} shows the reconstruction frontiers with the two reconstruction-greedy references. Table~\ref{tab:recon-eas} gives the error at matched spend shown in Fig.~7, Table~\ref{tab:recon-opt-auc} the AUC of each calendar and reference curve, Tables~\ref{tab:recon-opt-bootstrap} and~\ref{tab:recon-opt-auc-bootstrap} the calendar comparisons, and Tables~\ref{tab:best-schedule-recon-anchored} and~\ref{tab:best-schedule-recon-interp} the best schedule at every budget under each reconstructor.

\begin{table}[!htbp]
\centering
\caption{Observed reconstruction AUC gaps against \textsc{interp} on the best fixed schedule, positive where the named combination is cheaper, with $p$ from resampling runs ($p_{\mathrm{run}}$) and campaigns ($p_{\mathrm{camp}}$). A bold gap passes the Bonferroni threshold over the \ReconNCells{} cells at the run level, and a bold $p_{\mathrm{camp}}$ marks a gap that passes it at the campaign level.}
\label{tab:recon-bootstrap}
{\footnotesize\setlength{\tabcolsep}{2.8pt}\begin{tabular}{llrrrrrrrrr}
\toprule
Assay pattern & Reconstructor & \multicolumn{3}{c}{Glucose} & \multicolumn{3}{c}{Lactate} & \multicolumn{3}{c}{Titre} \\
 & & $\Delta$AUC & $p_{\mathrm{run}}$ & $p_{\mathrm{camp}}$ & $\Delta$AUC & $p_{\mathrm{run}}$ & $p_{\mathrm{camp}}$ & $\Delta$AUC & $p_{\mathrm{run}}$ & $p_{\mathrm{camp}}$ \\
\midrule
best fixed schedule & \textsc{raman} & \textbf{+5.81} & 0.0004 & \textbf{0.0004} & \textbf{+2.75} & 0.0004 & \textbf{0.0004} & \textbf{\boldmath$-$1.49} & 0.0004 & \textbf{0.0004} \\
\textsc{novelty} & \textsc{raman} & \textbf{+6.86} & 0.0004 & \textbf{0.0004} & \textbf{+2.82} & 0.0004 & \textbf{0.0024} & \textbf{\boldmath$-$1.40} & 0.0004 & \textbf{0.0004} \\
\textsc{novelty} & \textsc{interp} & \textbf{+0.85} & 0.0008 & 0.0248 & \textbf{\boldmath$-$1.73} & 0.0016 & 0.0660 & \textbf{\boldmath$-$1.10} & 0.0004 & \textbf{0.0016} \\
\bottomrule
\end{tabular}}
\end{table}

\paragraph{The calendars} With each reconstructor on its own best fixed schedule, the error of the Raman model is \SchedErrRedGlu\% and \SchedErrRedLac\% lower than that of interpolation on glucose and lactate and \SchedErrIncTit\% higher on titre (Table~\ref{tab:recon-eas}). The searched calendars are exploratory, because the Raman calendar search is not archive-nested (Section~\ref{sec:recon-patterns}). The two calendars differ as expected from what each reconstructor needs. \textsc{cal-interp} spreads its days through the interior of the run as knots. On every analyte, one of the first three days that \textsc{cal-raman} chooses is late in the run. The Raman model knows the shape of the profile from the archive and the spectrum, and what it mainly lacks is the level of the run late in the culture, where the spectra have drifted furthest. On their own searched calendars, the two reconstructors rank in the same order as on the schedules. Averaged over three to ten assays, the error of the Raman model on glucose and lactate is \HeadErrModelGlu{} and \HeadErrModelLac{}, compared with \HeadErrInterpGlu{} and \HeadErrInterpLac{} for interpolation, and on titre it is \HeadErrModelTit{} compared with \HeadErrInterpTit{} ($p = \HeadPGlu$, $\HeadPLac$ and $\HeadPTit$ over runs; \HeadCampPGlu{}, \HeadCampPLac{} and \HeadCampPTit{} over campaigns).

\begin{table}[!htbp]
\centering
\caption{The searched calendars of the reconstruction task: the modal day at each position across the leave-one-campaign-out folds, with the number of folds choosing it in parentheses.}
\label{tab:recon-calendars}
\small
\begin{tabular}{llccccccr}
\toprule
Analyte & Objective & 1 & 2 & 3 & 4 & 5 & 6 & Folds \\
\midrule
Glucose & \textsc{cal-interp} & 5 (13) & 6 (13) & 11 (11) & 2 (12) & 3 (12) & 4 (12) & 14 \\
 & \textsc{cal-raman} & 8 (12) & 5 (12) & 11 (13) & 9 (11) & 10 (7) & 3 (7) & 14 \\
\midrule
Lactate & \textsc{cal-interp} & 5 (14) & 9 (14) & 4 (14) & 2 (13) & 3 (10) & 7 (11) & 14 \\
 & \textsc{cal-raman} & 5 (8) & 10 (13) & 8 (11) & 4 (4) & 3 (4) & 2 (5) & 14 \\
\midrule
Titre & \textsc{cal-interp} & 4 (9) & 9 (9) & 3 (9) & 6 (9) & 1 (7) & 10 (6) & 10 \\
 & \textsc{cal-raman} & 8 (8) & 5 (4) & 10 (5) & 4 (4) & 9 (6) & 7 (5) & 10 \\
\bottomrule
\end{tabular}
\end{table}

\begin{table}[!htbp]
\centering
\caption{Reconstruction error at spend $c$ and its mean over $c$, for each reconstructor on its searched calendar and on the best fixed schedule. Bold marks the best value at each spend on each analyte.}
\label{tab:recon-eas}
\widetable{tables/recon_error_at_spend}
\end{table}

\paragraph{Calendars against the schedule envelope} The searched calendars stay close to the schedule envelope. Among the six combinations of analyte and reconstructor, the calendar is worse than the envelope in five, significantly so under \textsc{raman} on lactate and under \textsc{interp} on titre, and better only under \textsc{interp} on glucose, without significance (Table~\ref{tab:recon-opt-bootstrap}). Two structural differences favour the envelope. First, it selects the best of ten schedules on the same runs on which it is scored, whereas the calendar is selected on other campaigns. Second, a schedule is defined by positions within the run, so \textsc{late} follows each run to its own end, whereas a day calendar names fixed days that a short run never reaches and that end before a long run does.

\begin{table}[!htbp]
\centering
\caption{Reconstruction AUC of each reconstructor on the best fixed schedule, on its own searched calendar and under the two hindsight references. The references are adaptive per-run frontiers capped at twelve assays.}
\label{tab:recon-opt-auc}
\small
\begin{tabular}{lrrr}
\toprule
Curve & Glucose & Lactate & Titre \\
\midrule
best fixed schedule / \textsc{interp} & 15.56 & 12.84 & 4.77 \\
\textsc{cal-interp} / \textsc{interp} & 15.56 & 14.41 & 5.20 \\
\emph{monitoring-greedy} / \textsc{interp} & 12.82 & 11.33 & 4.55 \\
\emph{reconstruction-greedy} / \textsc{interp} & 11.77 & 8.22 & 3.47 \\
best fixed schedule / \textsc{raman} & 9.75 & 10.08 & 6.26 \\
\textsc{cal-raman} / \textsc{raman} & 10.15 & 11.92 & 6.70 \\
\emph{monitoring-greedy} / \textsc{raman} & 5.90 & 6.61 & 4.68 \\
\emph{reconstruction-greedy} / \textsc{raman} & 5.23 & 5.73 & 3.83 \\
\bottomrule
\end{tabular}
\end{table}

\begin{figure}[!tp]
\centering
\begin{subfigure}{0.9\textwidth}\centering\includegraphics[width=\linewidth]{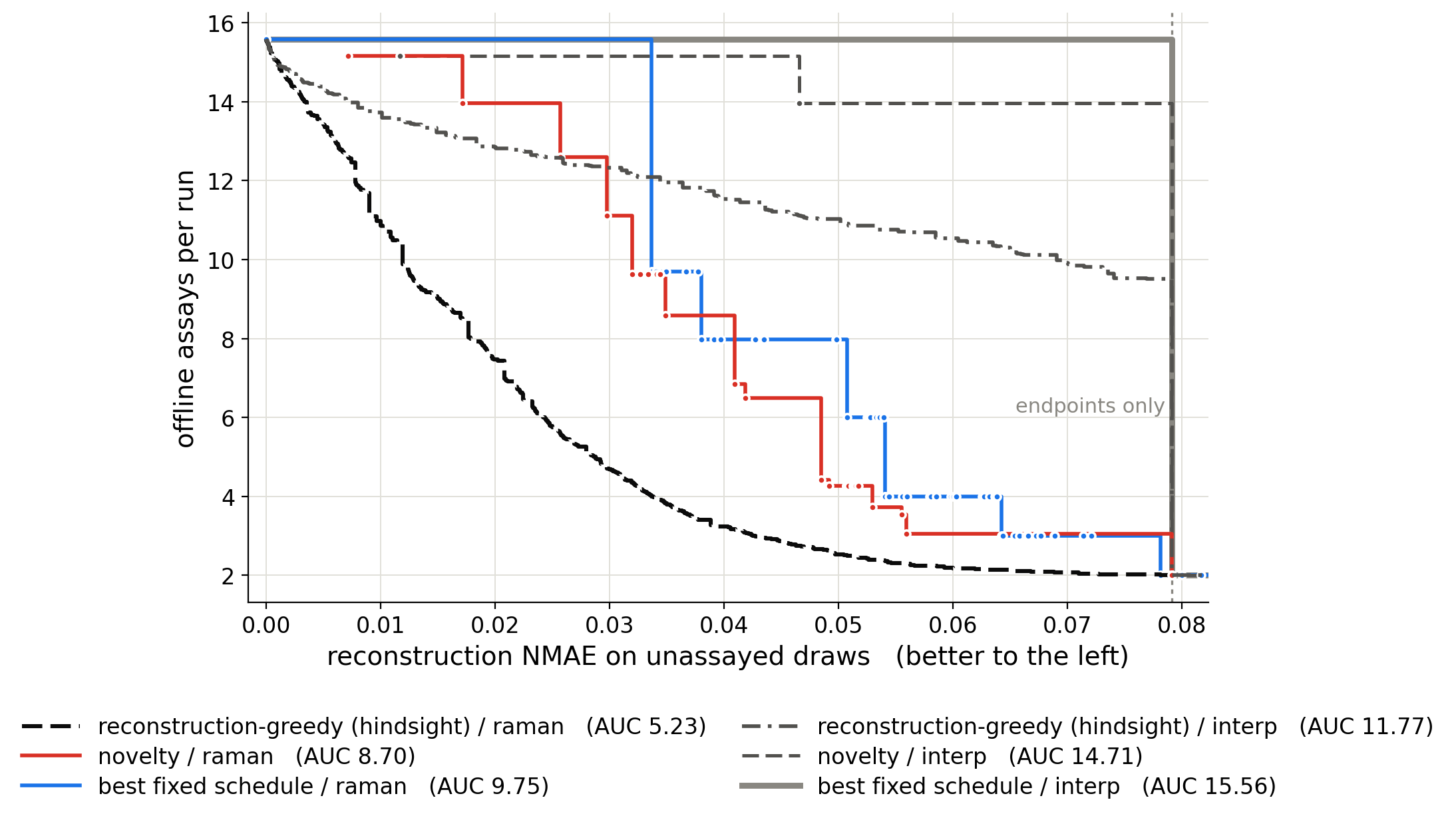}\caption{Glucose.}\end{subfigure}
\par\medskip
\begin{subfigure}{0.9\textwidth}\centering\includegraphics[width=\linewidth]{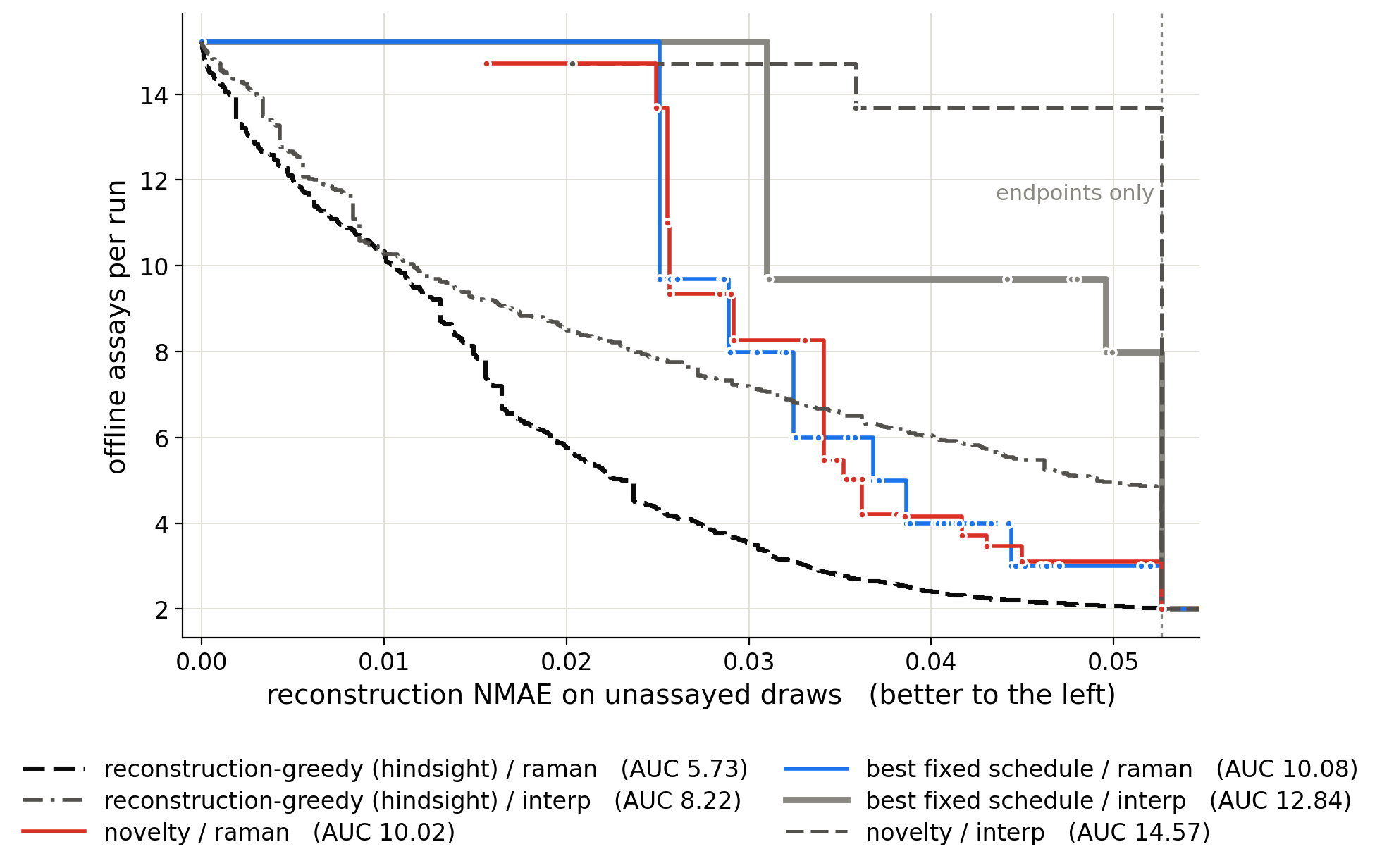}\caption{Lactate.}\end{subfigure}
\caption{Reconstruction frontiers for glucose (a), lactate (b) and titre (c, in the second part of the figure): assays per run against the mean reconstruction NMAE on the unassayed draws (better to the left), for each reconstructor on the best fixed schedule and on the \textsc{novelty} patterns, with the two reconstruction-greedy references and the AUC in the legend. The dotted line is the endpoints-only reconstruction error $\nmae_0^{\mathrm{rec}}$. Where a curve runs along the top of the panel, the reconstructor does not reach that accuracy at any budget up to ten and is charged the cost of assaying every draw, at which nothing is left to reconstruct. The references are greedy with hindsight and are not proven bounds (Section~\ref{sec:greedy}).}
\label{fig:recon-full}
\end{figure}

\begin{figure}[!tp]
\ContinuedFloat
\centering
\begin{subfigure}{0.9\textwidth}\centering\includegraphics[width=\linewidth]{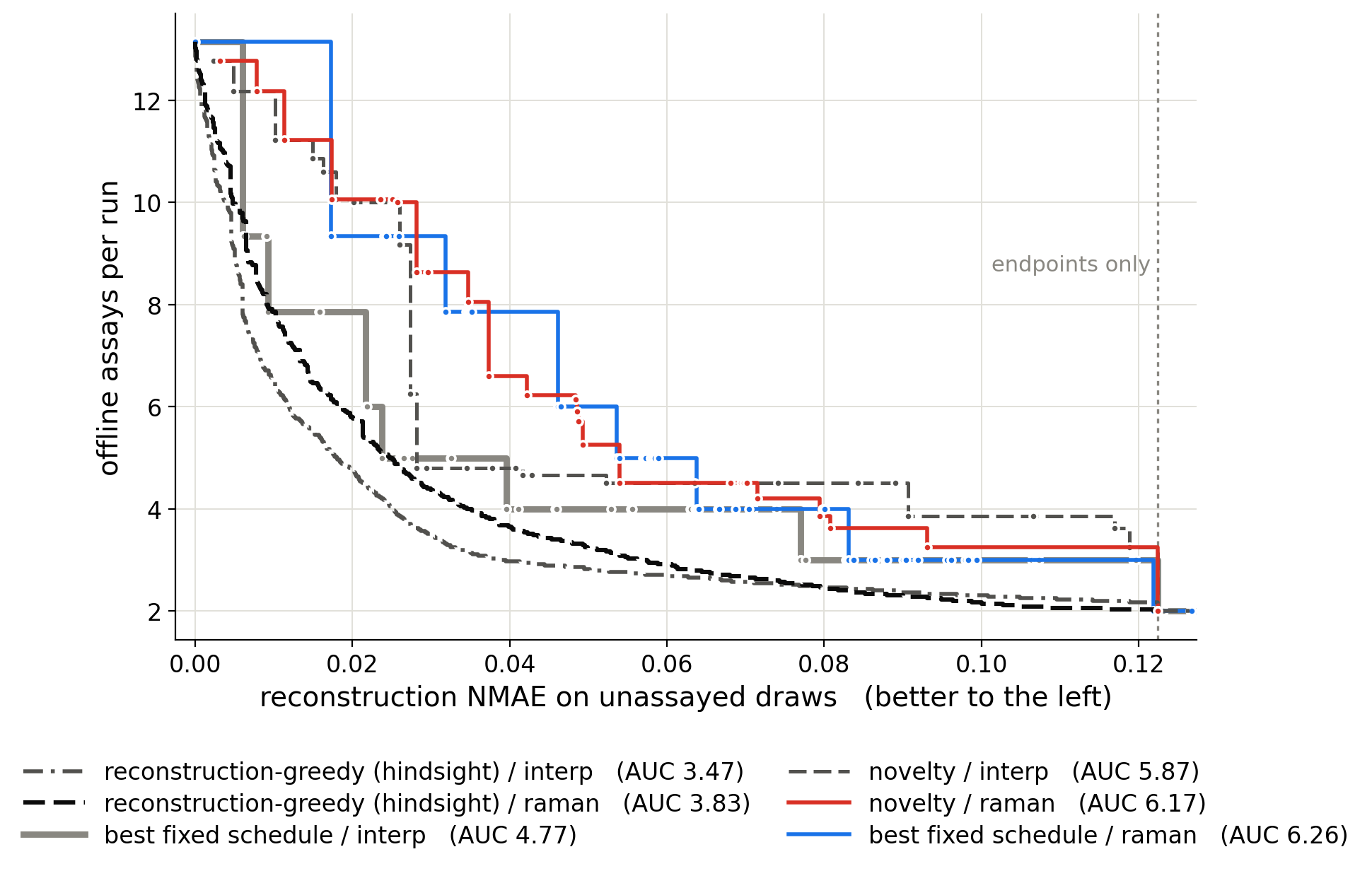}\caption{Titre.}\end{subfigure}
\caption[]{(continued) Reconstruction frontier for titre, with the conventions of panels (a) and (b).}
\end{figure}

\begin{table}[!htbp]
\centering
\caption{The reported calendar comparisons, on the error at matched spend averaged over spends. $\Delta$ is the observed difference, positive where the first-named combination is better; bold marks gaps that pass the Bonferroni threshold of $p < \ReconOptBonf$ when runs are resampled. The threshold is computed over all \ReconOptNCells{} comparisons of the calendar analysis, including twelve that are not reported: each calendar scored under the reconstructor for which it was not built, and calendars distilled from the reconstruction-greedy reference.}
\label{tab:recon-opt-bootstrap}
\narrowtable{tables/recon_opt_bootstrap}
\end{table}

\begin{table}[!htbp]
\centering
\caption{The same comparisons on reconstruction AUC, together with the two contrasts between the hindsight references, reported descriptively.}
\label{tab:recon-opt-auc-bootstrap}
\narrowtable{tables/recon_opt_auc_bootstrap}
\end{table}

\begin{table}[!htbp]
\centering
\caption{The fixed schedule with the lowest mean reconstruction NMAE at each budget under \textsc{raman}, with its median culture days and that error.}
\label{tab:best-schedule-recon-anchored}
\small
\begin{tabular}{lrlcrr}
\toprule
Analyte & $B$ & Schedule & Median culture days & Runs & NMAE \\
\midrule
Glucose & 3 & \textsc{late-after} & 0, 11, 12 & 45 & 0.0642 \\
 & 4 & \textsc{arc-length-after} & 0, 3, 9, 12 & 45 & 0.0540 \\
 & 5 & \textsc{arc-length-after} & 0, 3, 6, 10, 12 & 45 & 0.0541 \\
 & 6 & \textsc{arc-length-after} & 0, 2, 5, 8, 10, 12 & 45 & 0.0508 \\
 & 8 & \textsc{uniform-after} & 0, 1, 2, 5, 6, 9, 11, 12 & 44 & 0.0380 \\
 & 10 & \textsc{late-before} & 0, 4, 6, 7, 7, 8, 9, 10, 11, 12 & 36 & 0.0337 \\
\midrule
Lactate & 3 & \textsc{uniform-before} & 0, 6, 11 & 45 & 0.0444 \\
 & 4 & \textsc{arc-length-after} & 0, 3, 9, 11 & 45 & 0.0386 \\
 & 5 & \textsc{arc-length-before} & 0, 3, 6, 9, 11 & 45 & 0.0368 \\
 & 6 & \textsc{arc-length-before} & 0, 2, 5, 7, 10, 11 & 45 & 0.0324 \\
 & 8 & \textsc{arc-length-after} & 0, 2, 3, 5, 6, 9, 10, 11 & 44 & 0.0289 \\
 & 10 & \textsc{uniform-after} & 0, 0, 2, 3, 5, 6, 8, 9, 11, 12 & 36 & 0.0251 \\
\midrule
Titre & 3 & \textsc{arc-length-before} & 0, 6, 11 & 35 & 0.0831 \\
 & 4 & \textsc{arc-length-before} & 0, 3, 8, 11 & 35 & 0.0638 \\
 & 5 & \textsc{uniform-after} & 0, 2, 5, 9, 11 & 35 & 0.0536 \\
 & 6 & \textsc{arc-length-after} & 0, 3, 4, 7, 9, 11 & 35 & 0.0461 \\
 & 8 & \textsc{late-before} & 0, 5, 6, 7, 8, 9, 10, 11 & 30 & 0.0319 \\
 & 10 & \textsc{late-before} & 0, 3, 4, 5, 6, 7, 8, 9, 10, 13 & 26 & 0.0173 \\
\bottomrule
\end{tabular}
\end{table}

% everything above is placed before the last table of this section, which heads the page on
% which the next section starts
\FloatBarrier

\begin{table}[!htbp]
\centering
\caption{The fixed schedule with the lowest mean reconstruction NMAE at each budget under \textsc{interp}, with its median culture days and that error.}
\label{tab:best-schedule-recon-interp}
\small
\begin{tabular}{lrlcrr}
\toprule
Analyte & $B$ & Schedule & Median culture days & Runs & NMAE \\
\midrule
Glucose & 3 & \textsc{arc-length-after} & 0, 6, 12 & 45 & 0.2478 \\
 & 4 & \textsc{uniform-after} & 0, 2, 9, 12 & 45 & 0.2258 \\
 & 5 & \textsc{arc-length-after} & 0, 3, 6, 10, 12 & 45 & 0.2058 \\
 & 6 & \textsc{arc-length-before} & 0, 2, 5, 8, 10, 12 & 45 & 0.1948 \\
 & 8 & \textsc{arc-length-before} & 0, 2, 3, 5, 7, 9, 10, 12 & 44 & 0.1380 \\
 & 10 & \textsc{mid-after} & 0, 2, 3, 4, 5, 6, 7, 8, 9, 12 & 36 & 0.1182 \\
\midrule
Lactate & 3 & \textsc{mid-after} & 0, 5, 11 & 45 & 0.1682 \\
 & 4 & \textsc{arc-length-before} & 0, 3, 9, 11 & 45 & 0.0883 \\
 & 5 & \textsc{arc-length-before} & 0, 3, 6, 9, 11 & 45 & 0.0743 \\
 & 6 & \textsc{arc-length-before} & 0, 2, 5, 7, 10, 11 & 45 & 0.0709 \\
 & 8 & \textsc{arc-length-after} & 0, 2, 3, 5, 6, 9, 10, 11 & 44 & 0.0496 \\
 & 10 & \textsc{uniform-before} & 0, 0, 2, 3, 5, 6, 8, 9, 11, 12 & 36 & 0.0310 \\
\midrule
Titre & 3 & \textsc{mid-after} & 0, 5, 11 & 35 & 0.0770 \\
 & 4 & \textsc{arc-length-before} & 0, 3, 8, 11 & 35 & 0.0396 \\
 & 5 & \textsc{arc-length-after} & 0, 3, 6, 9, 11 & 35 & 0.0238 \\
 & 6 & \textsc{arc-length-after} & 0, 3, 4, 7, 9, 11 & 35 & 0.0217 \\
 & 8 & \textsc{uniform-after} & 0, 1, 3, 4, 6, 8, 10, 11 & 30 & 0.0093 \\
 & 10 & \textsc{arc-length-after} & 0, 1, 3, 4, 5, 7, 8, 9, 10, 13 & 26 & 0.0061 \\
\bottomrule
\end{tabular}
\end{table}

\section{Greedy versus exhaustive search}
\label{sec:greedy}

The hindsight references add one draw at a time and keep the draw that most improves the objective given the draws already chosen. Greedy selection is not guaranteed to find the best subset of a given size, so the hindsight references are not proven bounds. Table~\ref{tab:greedy} measures the difference on the runs that are short enough to enumerate every subset of interior draws. These are runs of up to $13$ draws for monitoring, of up to $16$ draws for reconstruction under \textsc{interp} and of up to $9$ to $11$ draws, depending on the analyte, under \textsc{raman}. Each enumeration also re-scores the greedy subsets and reproduces the cached greedy values, exactly for the partial least squares model and to within about $10^{-4}$ NMAE for the support vector and Gaussian-process models, whose fits depend on the summation order of the linear algebra. For this reason, greedy selection is counted as optimal when it comes within $0.0002$ NMAE of the best subset. For the monitoring oracle, greedy selection comes within this tolerance in \GreedyMonOptMin{} to \GreedyMonOptMax{}\% of the (run, count) cells, its largest excess over the best subset is \GreedyMonMaxExcess{} NMAE, and its frontier is within \GreedyMonAUCDiffMax{} AUC of the exhaustive one. Under JITL, the error does not decrease monotonically with the number of assays, because an extra label can displace a better neighbour. On glucose, over the 36 runs that reach thirteen assays, the greedy error falls to $0.0585$ at nine assays and rises to $0.0619$ at thirteen.

\begin{table}[!htbp]
\centering
\caption{Greedy hindsight selection against exhaustive enumeration on short runs. \textit{Cells} counts (run, assay count) pairs with a choice to make; \textit{Optimal} is the share of them on which greedy selection comes within $0.0002$ NMAE of the best subset; the excess is the greedy NMAE minus the exhaustive NMAE; the last column is the AUC of the adaptive per-run frontier built from each set of curves over the checked runs.}
\label{tab:greedy}
\narrowtable{tables/greedy_check}
\end{table}

\section{The full titre sampling plan}
\label{sec:titre-full}

\begin{figure}[!htbp]
\centering
\includegraphics[width=0.8\textwidth]{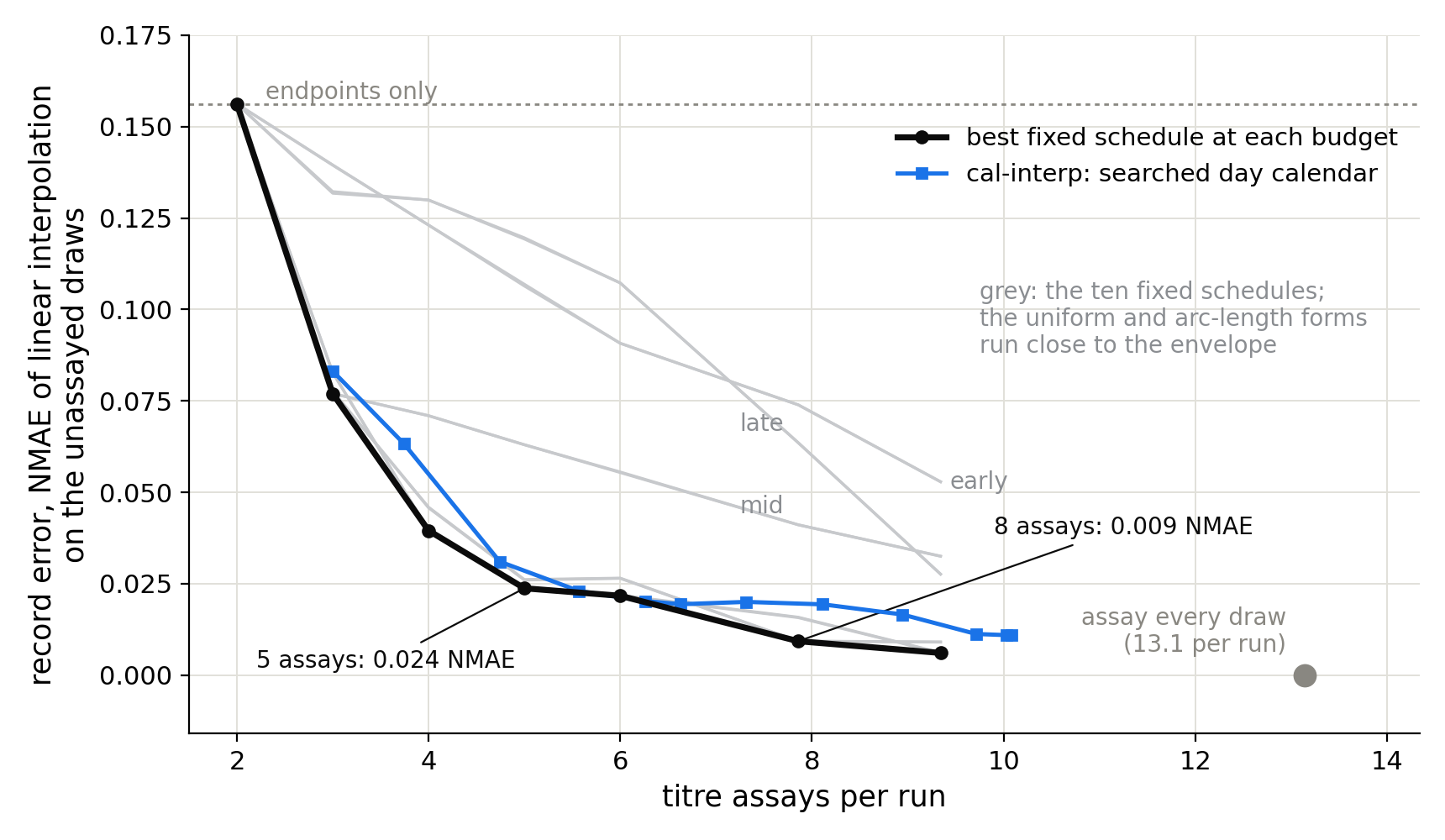}
\caption{The titre record error of Fig.~8, with the searched calendar \textsc{cal-interp} of Section~\ref{sec:recon-patterns} (blue) added to the ten fixed schedules (grey) and their envelope (black).}
\label{fig:titre-plan-full}
\end{figure}

\begin{figure}[!tp]
\centering
\includegraphics[width=\textwidth]{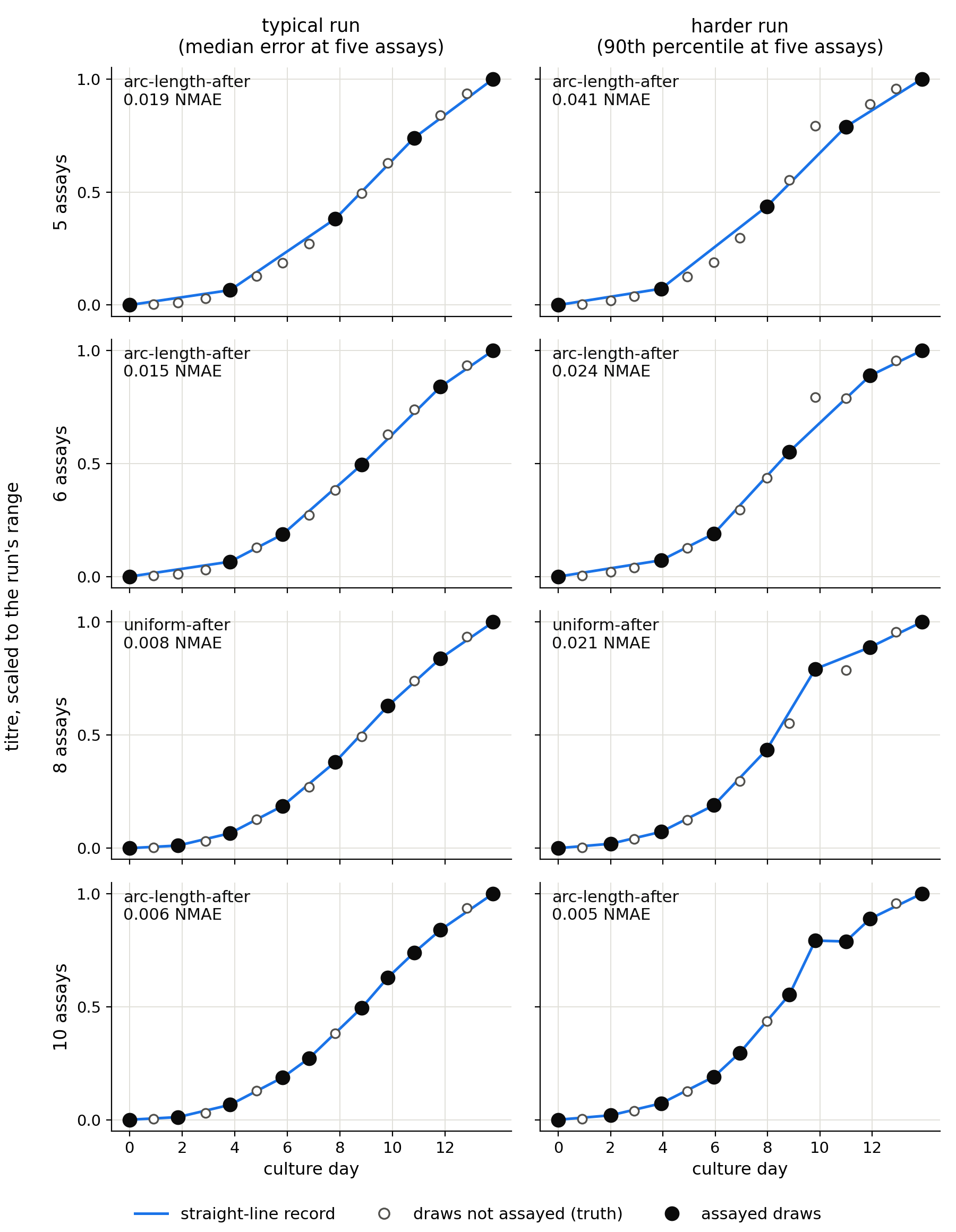}
\caption{The titre record of Fig.~9 reconstructed by linear interpolation from five, six, eight and ten assays (rows), placed by the best fixed schedule at each count. The left column shows the typical run, the one with the median record error at five assays, and the right column the more difficult run, the one closest to the 90th percentile of that error. Filled points are the assayed draws, open points are the draws that were not assayed, and the line is the interpolated record. Each panel gives its schedule and its record error in NMAE. Titre is scaled to the range of each run, as in Fig.~1.}
\label{fig:titre-examples-full}
\end{figure}

Table~\ref{tab:titre-plan-full} and Fig.~\ref{fig:titre-plan-full} extend Table~8 and Fig.~8 with three and ten assays and with the searched reconstruction calendar under interpolation, and Fig.~\ref{fig:titre-examples-full} extends Fig.~9 to six and ten assays.

\begin{table}[!htbp]
\centering
\caption{The titre sampling plan behind Fig.~8 in full: for each assay count, the best fixed schedule under interpolation, the median culture days of its assays, the mean record error in NMAE, and the 90th percentile of the record error over runs. Runs with fewer draws than the count are assayed at every draw and enter at zero error. The searched calendar \textsc{cal-interp} of Section~\ref{sec:recon-patterns} is listed by the days it adds to the two endpoints, with its mean number of assays per run.}
\label{tab:titre-plan-full}
\small
\begin{tabular}{rlcrr}
\toprule
Assays & Placement & Culture days & NMAE & 90th pct.\ NMAE \\
\midrule
2 & endpoints only & 0, 11 & 0.156 & 0.237 \\
3 & \textsc{mid-after} & 0, 5, 11 & 0.077 & 0.118 \\
4 & \textsc{arc-length-before} & 0, 3, 8, 11 & 0.040 & 0.051 \\
5 & \textsc{arc-length-after} & 0, 3, 6, 9, 11 & 0.024 & 0.039 \\
6 & \textsc{arc-length-after} & 0, 3, 4, 7, 9, 11 & 0.022 & 0.037 \\
8 & \textsc{uniform-after} & 0, 1, 3, 4, 6, 8, 10, 11 & 0.009 & 0.019 \\
10 & \textsc{arc-length-after} & 0, 1, 3, 4, 5, 7, 8, 9, 10, 13 & 0.006 & 0.013 \\
\midrule
3.7 & \textsc{cal-interp} (2 days) & ends + 4, 9 & 0.063 & 0.083 \\
4.7 & \textsc{cal-interp} (3 days) & ends + 4, 9, 3 & 0.031 & 0.049 \\
5.6 & \textsc{cal-interp} (4 days) & ends + 4, 9, 3, 6 & 0.023 & 0.038 \\
6.6 & \textsc{cal-interp} (6 days) & ends + 4, 9, 3, 6, 1, 10 & 0.019 & 0.035 \\
8.1 & \textsc{cal-interp} (8 days) & ends + 4, 9, 3, 6, 1, 10, 5, 2 & 0.019 & 0.033 \\
\midrule
13.1 & every draw & all & 0 & 0 \\
\bottomrule
\end{tabular}
\end{table}

\section{Glucose and lactate on shared samples}
\label{sec:shared-samples}

Glucose and lactate are commonly measured together on one metabolite analyser, so a joint protocol needs the union of the draws that the rule selects for the two analytes and not their sum. Because the novelty decision for both analytes is based on the same spectrum, the rule selects almost the same draws for both. At the setting in which every draw is admitted and $f = 0.60$, the rule selects \OvlEveryDGlu{} glucose and \OvlEveryDLac{} lactate assays per run, of which \OvlEveryDShared{} coincide, so a joint protocol needs \OvlEveryDUnion{} samples. Across all settings, a joint protocol needs at most \OvlExtraMax{} more samples per run than the larger of the two. The glucose and lactate savings are therefore largely one saving of samples (Section~7.2).